\newif\ifshowedits
\showeditstrue

\documentclass[onecolumn,aps,pra,superscriptaddress]{revtex4-2}

\PassOptionsToPackage{table}{xcolor}

\usepackage{graphicx}% Include figure files
\newcommand{\paperdiagram}[2]{%
  \IfFileExists{#1}{\includegraphics[width=\linewidth]{#1}}{%
    \PackageWarning{X2C}{Missing diagram: #1}%
    \fbox{\parbox[c][\dimexpr#2-2\fboxsep-2\fboxrule\relax][c]%
      {\dimexpr\linewidth-2\fboxsep-2\fboxrule\relax}{%
        \centering\textbf{Missing figure}\par\texttt{\detokenize{#1}}}}%
  }%
}
\usepackage{subcaption} % Modern package for subfigures
\usepackage{bm}% bold math
\usepackage{braket}
\usepackage{mathtools}
\usepackage{geometry}
\usepackage{url}
\usepackage{quantikz}
\usepackage{amsthm}
\usepackage{comment}
\usepackage{xcolor}
\usepackage{soul}
\usepackage{booktabs}       % Professional lines
\usepackage{threeparttable} % For notes
\usepackage[version=4]{mhchem}
\usepackage{amssymb}
\usepackage{siunitx}
\usepackage{tikz}
\usetikzlibrary{arrows.meta,backgrounds,calc,positioning,fit}
\newcommand{\dg}{\dagger}
\newcommand{\eps}{\epsilon}
\newcommand{\nn}{\nonumber}

\newcommand{\Tr}{\text{Tr}}
\usepackage{relsize}

\newtheorem{theorem}{Theorem}
\newtheorem{lemma}[theorem]{Lemma}

\newtheorem{remark}{Remark}

\newtheorem{claim}{Claim}
\newtheorem{corollary}{Corollary}
\usepackage{array}

\usepackage[normalem]{ulem} % either use this (simple) or

\usepackage{iftex}
\ifPDFTeX
  \usepackage[utf8]{inputenc}
  \usepackage[T1]{fontenc}
  \DeclareUnicodeCharacter{2011}{\mbox{-}}
\fi
\usepackage[colorinlistoftodos, textsize=small, color=orange!50]{todonotes}

\definecolor{rlgreen}{HTML}{1D3C34}       % Riverlane bottle green
\definecolor{rlgreenlight}{HTML}{D3E7DE}
\definecolor{grpA}{HTML}{F6D5D1}          % light red
\definecolor{grpB}{HTML}{FBDFB5}          % light orange
\definecolor{grpC}{HTML}{F7EFB4}          % light yellow

\newcommand{\jn}[1]{\phantomsection\label{jn:#1}}% invisible anchors for John's notes at the end of the appendix

\newcommand{\ceil}[1]{\left\lceil #1 \right\rceil}

\newcommand{\prep}{\textsc{prep}~}
\newcommand{\select}{\textsc{select}~}
\newcommand{\be}{\textsc{Be}}

\newcommand{\real}{\operatorname{Re}}
\newcommand{\imag}{\operatorname{Im}}
\definecolor{drafteditblue}{HTML}{164CB5}
\ifshowedits
  \newcommand{\draftdel}[1]{{\color{red}\hypersetup{allcolors=red}\sout{#1}}}
  \newcommand{\draftedit}[1]{{\color{drafteditblue}\hypersetup{allcolors=drafteditblue}#1}}
\else
  \newcommand{\draftdel}[1]{}
  \newcommand{\draftedit}[1]{{#1}}
\fi
\definecolor{johneditgreen}{HTML}{1B7F3B}
\ifshowedits
  \DeclareRobustCommand{\johndel}[1]{{\color{red}\hypersetup{allcolors=red}\sout{#1}}}
  
\else
  \DeclareRobustCommand{\johndel}[1]{}
  
\fi
\newcommand{\xanaduaddress}{Xanadu, Toronto, ON, M5G 2C8, Canada}
\definecolor{pennylaneblue}{RGB}{14,170,249}
\definecolor{pennylanedarkblue}{RGB}{64,80,187}
\definecolor{X1}{HTML}{4D53C8}
\definecolor{X2}{HTML}{52BD7C}
\definecolor{X3}{HTML}{44ACE8}
\definecolor{X4}{HTML}{D7333B}
\definecolor{X5}{HTML}{FFBE0C}
\definecolor{X6}{HTML}{9467BD}

\usepackage[colorlinks=true, allcolors=pennylaneblue]{hyperref}
\usepackage{orcidlink}
\usepackage[capitalise]{cleveref}

\begin{document}
\preprint{APS/123-QED}

\title{Quantum Simulation of Heavy Element Chemistry with the X2C Hamiltonian}% Force line breaks with \\

\author{Rishabh Bhardwaj\,\orcidlink{0000-0001-7624-4421}}
\affiliation{\xanaduaddress}
\author{Cianan~Conefrey\mbox{-}Shinozaki\,\orcidlink{0009-0005-3061-8906}}
\affiliation{Department of Physics, University of Illinois Urbana-Champaign, Urbana, IL 61801, USA}
\author{Alexander~Kunitsa\,\orcidlink{0000-0002-3640-8548}}
\affiliation{\xanaduaddress}
\author{Diksha~Dhawan\,\orcidlink{0000-0002-1129-3166}}
\affiliation{\xanaduaddress}

\author{Torin~F.~Stetina\,\orcidlink{0000-0002-6279-8455}}
\affiliation{\xanaduaddress}  
\author{John Golden\,\orcidlink{0000-0001-9369-0925}}
\affiliation{Computing, Algorithms, and Inference Division (CAI-3), Los Alamos National Laboratory, Los Alamos, NM 87545, USA}
\affiliation{Center for Quantum Computing (CQC), Los Alamos National Laboratory, Los Alamos, NM 87545, USA}
\hypersetup{pdfauthor={Rishabh Bhardwaj, Cianan Conefrey-Shinozaki, Alexander Kunitsa, Diksha Dhawan, Torin Stetina, John Golden}}


\begin{abstract}
Quantum algorithms for chemistry have mostly targeted the nonrelativistic Coulomb Hamiltonian, which fails for heavy elements, where strong correlation and spin--orbit coupling require a nonperturbative treatment. The exact two-component (X2C) Hamiltonian captures relativistic effects but breaks $S^2$ and $S_z$ symmetry, requires complex-valued algebra, and reduces two-electron integral symmetry from eightfold to fourfold. These changes heavily penalize classical multireference solvers but add no qubits under standard fermion-to-qubit mappings such as Jordan--Wigner. This tilts the balance toward quantum simulation as long as compact representations and efficient simulation techniques keep gate counts in check. To this end, we generalize block-invariant symmetry shifts (BLISS) and double factorization to complex two-electron integrals that need not be positive semi-definite, and we develop signed complex double factorization ($\mathbb{C}$-XDF) for qubitization and complex compressed double factorization ($\mathbb{C}$-CDF) for near-integrable Trotterization ($\mathbb{C}$-PRINT), and adapt fully and partially randomized Pauli evolution with a novel shared phase-gradient register. Each absorbs the reduced symmetry at modest constant-factor cost. We benchmark them on ground-state energy estimation to chemical accuracy for the uranium dimer (\ce{U2}) in a classically demanding $\mathrm{CAS}(12,\,52)$ active space, using the resource-estimation tools in \textsc{pennylane}. We find complementary space--time tradeoffs: qubitization minimizes total gate count ($3.30\times10^{10}$ Toffolis, 355 logical qubits), $\mathbb{C}$-PRINT minimizes qubit count (130 qubits, $1.53\times10^{11}$ Toffolis), and partial randomization minimizes coherent circuit depth (longest circuit $5.02\times10^{8}$ Toffolis, total $1.58\times10^{11}$, 131 qubits). \ce{U2} thus emerges as a classically challenging yet cost-effective benchmark for fault-tolerant quantum computing.
\end{abstract}

\maketitle
\begingroup
\hypersetup{linkcolor=black}
\renewcommand{\draftedit}[1]{#1}
\tableofcontents
\endgroup

\section{Introduction}

Simulating quantum chemistry on quantum computers is a highly anticipated application of fault tolerant quantum computers. However, the vast majority of simulation algorithms, applications, and benchmarks have focused on the many-body electronic structure for the non-relativistic Coulomb Hamiltonian. While the Coulomb Hamiltonian describes a key fundamental model of molecules, materials, and condensed matter in a variety of contexts, it breaks down in accuracy for heavy-elements. Approximately around a nuclear charge of $Z \geq 55$ (Cesium), the core electrons are significantly length contracted due to their non-trivial velocity as a fraction of the speed of light, $c$, and receive strong spin-orbit coupling effects as well, and so cannot be well captured by perturbative approaches~\cite{pyykko2004theoretical}. This means that even computing the very accurate (or even exact) wavefunction of heavy element containing systems using the non-relativistic Coulomb Hamiltonian will be fundamentally inaccurate compared to Nature. This has consequences that qualitatively affect the behavior of macroscopic objects. Some famous examples championed by Pyykk\"{o} and collaborators~\cite{pyykko2012relativistic,ahuja2011relativity} include the fact that a bar of gold would be predicted to look like a bar of silver, and for a car with a lead-acid battery, Schr\"odinger's equation would predict that the car would not start.

To properly model these special relativistic effects in chemistry, we must aim to solve the many-body Dirac equation instead of the Schr\"odinger equation. In the chemistry literature, the well known approaches to solve for relativistic molecular Hamiltonians are the Dirac-Coulomb, or Dirac-Coulomb-Breit Hamiltonians with a so called ``full'' 4-component reference. Here each electronic state is described by a 4-component bispinor containing coupled large and small two-component blocks, while negative-energy solutions are excluded via the no-pair approximation standard in chemistry~\cite{veis2012relativistic}. Alternatively, 2-component methods~\cite{saue2011relativistic,iliavs2007infinite} unitarily decouple the positive- and negative-energy blocks at the single-particle level, folding small-component effects into 2-component electronic spinors and avoiding the classical cost of 4-component small-component integrals. Regardless of the type of method chosen, a fundamental difference from non-relativistic Hamiltonians is that well known symmetries are no longer present. For example, electrons are described by spinors (analogous to orbitals) that can be linear combinations of spin-up and spin-down solutions, allowing for non-collinear spin solutions in the mean-field reference. In chemistry parlance, a mean field Generalized Hartree-Fock (GHF) reference breaks spin collinearity ($S_z$ symmetry) as opposed to restricted HF and unrestricted HF which preserve it. Additionally the relativistic Hamiltonian itself couples the spin degrees of freedom from the Dirac equation and the spinors are allowed to have complex values in the integrals describing the one and two-body interactions.

This loss of symmetry creates a new contrast between classical and quantum resource scaling. Since standard fermion-to-qubit mappings such as Jordan-Wigner already encode both spin orientations separately, an active space of $2N$ two-component spinors requires the same $2N$ occupation qubits as $N$ non-relativistic spatial orbitals. On the classical side, however, spin-orbit coupling (SOC) breaks total-spin ($S^2$) and spin-projection ($S_z$) symmetries, enforces complex-valued algebra, and reduces two-electron integral permutational symmetry from eight-fold to four-fold. Even when classical configuration-interaction and tensor-network based density matrix renormalization group (DMRG) wavefunction solvers exploit surviving time-reversal and double-group symmetries, these losses impose an additional computational cost. At the same time, SOC and complex integrals substantially increase the number of raw Hamiltonian terms, which can inflate quantum gate counts unless compact representations and efficient simulation techniques are developed.

\begin{figure*}[t]
    \captionsetup{
        font=small,
        justification=raggedright,
        singlelinecheck=false
    }
\centering
\paperdiagram{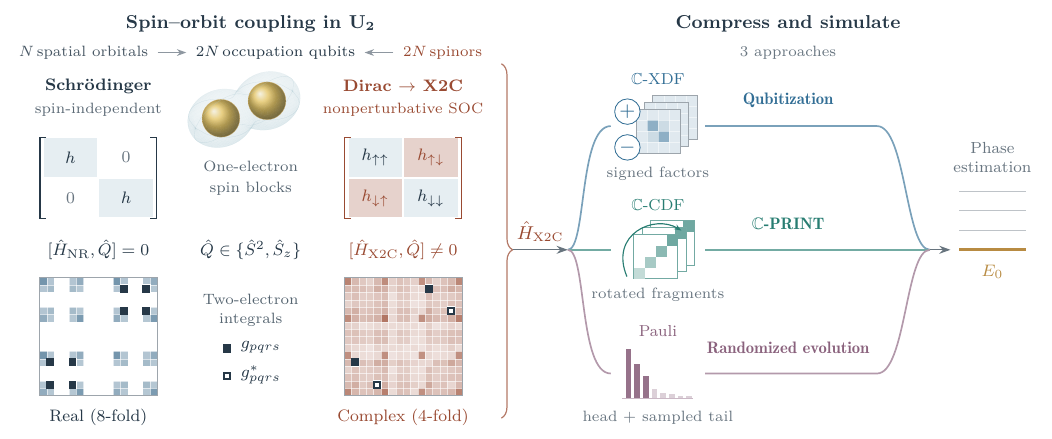}{0.4174\linewidth}

\caption{Quantum simulation of the exact two-component (X2C) Hamiltonian for \ce{U2}. The Jordan–Wigner mapping uses 2$N$ occupation qubits for either $N$ non-relativistic spatial orbitals or 2$N$ spinors. Spin–orbit coupling (SOC) mixes spin projections, so the many-electron X2C Hamiltonian no longer commutes with $\hat{S}^2$ or $\hat{S}_z$. The schematic matrices illustrate the permutation symmetry of the two-electron integrals. For real orbitals, eight index permutations yield the same value $g_{pqrs}$. For complex spinors, two yield $g_{pqrs}$ (filled squares) and two yield its complex conjugate (open squares). To determine the ground-state energy $E_0$ by phase estimation, we consider qubitization with signed complex double factorization ($\mathbb{C}$-XDF), $\mathbb{C}$-PRINT with complex compressed double factorization ($\mathbb{C}$-CDF), and fully or partially randomized Pauli evolution.}
\label{fig:hero}
\end{figure*}

Despite the exact two-component (X2C) relativistic Hamiltonian being a key model in heavy-element chemistry, fault-tolerant simulation algorithms for X2C with SOC have not yet been established. Prior quantum computing studies have instead focused on small proof-of-principle circuits for four-component no-pair Dirac models~\cite{veis2012relativistic}, or simplified scalar-relativistic treatments~\cite{sundar2026decisive}. Here, we bridge this gap by developing norm-optimization, compression, and time-evolution approaches for the complex, four-fold symmetric relativistic Hamiltonian, adopting the X2C formulation to avoid the classical overhead of four-component integrals. Specifically, we generalize block-invariant symmetry shift (BLISS)~\cite{loaiza2023blockinvariantsymmetryshiftpreprocessing} norm reduction, exact double factorization~\cite{Aquilante2011,Berry2019} ($\mathbb{C}$-XDF), and compressed double factorization~\cite{cohn2021quantum,peng2017highly} ($\mathbb{C}$-CDF) to the relativistic complex spinor basis. We then integrate these representations into time evolution algorithms utilizing both fully and partially randomized Pauli product formulas~\cite{Gunther2026,Campbell2019}, a relativistic extension of a near-integrable Trotterization method known as SPRINT~\cite{casaressprint2026}, which we denote $\mathbb{C}$-PRINT (complex-Processed Randomized near-Integrable Trotterization), and qubitization with quantum phase estimation. For partial randomization, we also introduce a shared phase-gradient register that significantly reduces the number of necessary qubits. Fig.~\ref{fig:hero} illustrates how spin-orbit coupling introduced with the X2C Hamiltonian changes the structure of the one- and two-electron integrals and summarizes the aforementioned simulation approaches we benchmark for the uranium dimer, \ce{U2}, in this work. Additionally, we show that these frameworks absorb the reduced integral symmetry with only a modest constant-factor overhead in gate and block-encoding complexity. In strongly correlated regimes where classical costs grow rapidly with active-space size, this classical-to-quantum overhead asymmetry lowers the competitive threshold for fault-tolerant simulation, largely independent of the hardware cost model. Provided trial states with sufficient ground-state overlap can also be prepared, the same asymmetry could make heavy-element systems more accessible early targets for ground-state energy estimation (GSEE).

We benchmark GSEE via quantum phase estimation (QPE) on the $\mathrm{CAS}(12,\,52)$ active space of the \ce{U2} dimer (12 electrons, 52 \emph{spinors}). Given the recent progress by Shayit et al.~\cite{Shayit2025}, who converged an X2C-complete active space configuration interaction (CASCI) ground-state calculation spanning roughly $10^{15}$ complex determinants on around 1000 nodes cluster, this active space, with only about $2\times10^{11}$ determinants, may not seem formidable for classical hardware. However, the compression strategy that enabled their calculation derives its savings from the sparsity of the CI vectors in the systems they studied. Since \ce{U2} is far more strongly correlated than those systems, this sparsity need not carry over. Moreover, in another 2019 study of the bonding in \ce{U2} by Knecht et al.~\cite{Knecht2019}, complete active space self-consistent field (CASSCF) was solved only on smaller active spaces, and to our knowledge no numerically exact spin--orbit X2C-CASCI solution has been reported for it since. More recently, Zhang et al.~\cite{zhang2026hci} studied a larger $\mathrm{CAS}(24,\,64)$ active space with heat-bath CI-guided neural-network quantum states, but obtained an approximate solution with a scalar-relativistic Hamiltonian, which omits the spin--orbit coupling that changes the ground state of \ce{U2}~\cite{Knecht2019}. We therefore present $\mathrm{CAS}(12,\,52)$ as a challenging, strongly correlated CASCI GSEE problem for classical solvers, rather than an intractable one.

Our headline fault-tolerant resource estimates are summarized in Table~\ref{tab:u2_method_comparison} and were obtained using the \textsc{pennylane} resource estimation software \cite{bergholm2018pennylane}. We consider the CASCI problem in this space, a single ground-state calculation in fixed spinors rather than the repeated ones CASSCF requires, and find that a fault-tolerant quantum computer would need only a few hundred logical qubits and $10^{10}$ to $10^{11}$ Toffoli gates to estimate its energy to chemical accuracy. These resource estimates, in particular the gate depths, are likely conservative and further optimizations remain.

\section{Relativistic electronic-structure Hamiltonian}
\label{sec:theoretical_background}

%Even though the difficulty of solving the many-body Schr\"odinger equation remains a uniquely hard challenge, and target for theoretical chemists, the Dirac equation is inherently a better model of Nature due to its unification of quantum mechanics and special relativity. In fact, there are many quantum chemical problems, that if some oracle were to hand you the exact solution to the many-body Schr\"odinger equation for a molecule, it would predict reality incorrectly. Some famous examples championed by Pyykk\"{o}~\cite{pyykko2012relativistic} include the fact that a bar of gold would be predicted to look like a bar of silver, and for a car with a lead-acid battery, Schr\"odinger's equation would predict that the car would not start. On the surface, the reason why this is the case is not intuitive: why does special relativity, typically associated with astrophysics or particle accelerators, impact everyday chemistry? The answer is that the immense nuclear charge in heavy elements accelerates core electrons to a significant fraction of the speed of light, inducing relativistic effects that cascade up to the valence shell and fundamentally alter the molecule's chemical properties.
For the following subsections, we introduce the Dirac-Coulomb Hamiltonian in a 4-component framework, and subsequently the eXact 2-component (X2C) transformed Hamiltonian as our relativistic chemistry Hamiltonian used for the results in this manuscript. For more details on relativistic quantum chemistry we refer readers to Saue's review~\cite{saue2011relativistic}, which we follow closely in notation and presentation.
\subsection{Many body Dirac--Coulomb Hamiltonian}

In this section, we will review key aspects of relativistic electronic structure. We use Hartree atomic units throughout this section, but explicitly retain the electron mass $m$ in the derivation for clarity. We begin with the definition of the one particle Dirac equation in a potential (such as static nuclear charges in a molecule) which is defined as 
\begin{equation}\label{eq:dirac_1p}
    i\frac{\partial}{\partial t} \Psi = \left[ c(\bm{\alpha} \cdot \bm{p}) + \beta' m c^2 + V\right] \Psi 
\end{equation}
where $c$ is the speed of light, $m$ is the particle mass, $t$ is time, $\bm{p}$ is the relativistic kinetic momentum, $V$ is the clamped nuclear potential, $\Psi$ is the relativistic wavefunction solution in a 4-component bi-spinor form, and where
\begin{equation} 
    \bm{\alpha} = \begin{bmatrix}
    0_2 & \bm{\sigma} \\
    \bm{\sigma}  & 0_2 
    \end{bmatrix}, \quad  \beta' = 
    \begin{bmatrix}
    I_2 & 0_2 \\
    0_2 & -I_2 
    \end{bmatrix} - I_4,
\end{equation}
with $\bm{\sigma} = \{\sigma_x, \sigma_y, \sigma_z \}$ as the vector of Pauli matrices. The form of $\Psi$ can then be described by the following ``large'' and ``small'' component blocks of the two coupled wave equations as defined in Eq.~\eqref{eq:dirac_1p}
\begin{equation}
    \Psi = \begin{bmatrix}
    \psi_L \\
    \psi_S
    \end{bmatrix}
\end{equation}
where $\psi_L$ and $\psi_S$ are each two component spinors. Therefore, the one-electron Hamiltonian for the Dirac equation, $h_D$, can be summarized first by the relation
\begin{equation}
    h_D \Psi = E^+ \Psi,
\end{equation}
where $E^{+} = E - mc^2$, aligning the relativistic energy scale with the non-relativistic energy scale, and 
\begin{equation}
    h_D = c(\bm{\alpha} \cdot \bm{p}) + \beta' m c^2 + V = \begin{bmatrix}
    V & c(\bm{\sigma} \cdot \bm{p}) \\
    c(\bm{\sigma} \cdot \bm{p}) & V - 2mc^2 
    \end{bmatrix}.
\end{equation}
For this Hamiltonian we focus on the positive-energy electronic solutions, $E^+$, although negative-energy solutions (corresponding to positronic degrees of freedom under charge conjugation) also exist in the lower-energy block.

\begin{table}[t]
\captionsetup{
    font=small,
    justification=raggedright,
    singlelinecheck=false
}
\centering
\setlength{\tabcolsep}{2.8pt}
\begin{threeparttable}
\caption{\small Fault-tolerant quantum resource estimates for ground-state energy estimation of \ce{U2} in the $\mathrm{CAS}(12,\,52)$ active space to chemical accuracy ($1.6$~mHa), detailed in Sections~\ref{sec:gsee} and~\ref{sec:applications}.
All Toffoli counts include initial-state preparation, and the last column gives the percentage of the total Toffoli count devoted to state preparation.
\textbf{Bold} marks the lowest value in each column.
}
\label{tab:u2_method_comparison}
\small
\renewcommand{\arraystretch}{1.2}
\sisetup{detect-weight=true,table-format=1.2e2}
\begin{tabular*}{\textwidth}{@{\extracolsep{\fill}}lllccccr@{}}
\toprule
& & & & & \multicolumn{2}{c}{Toffoli count} & \\
\cmidrule(l){6-7}
Method & Representation & Readout
    & \multicolumn{1}{c}{\begin{tabular}[b]{@{}c@{}}Logical\\ qubits\end{tabular}}
    & \multicolumn{1}{c}{\begin{tabular}[b]{@{}c@{}}Circuits\\ per run\end{tabular}}
    & \multicolumn{1}{c}{\begin{tabular}[b]{@{}c@{}}Max-length\\ circuit\end{tabular}}
    & \multicolumn{1}{c}{\begin{tabular}[b]{@{}c@{}}Total\\ per run\end{tabular}}
    & \multicolumn{1}{c@{}}{\begin{tabular}[b]{@{}c@{}}State prep.\\ share of total\end{tabular}} \\
\midrule
Qubitization          & BLISS--$\mathbb{C}$-XDF & Coherent QPE & 355 & 1   & \tablenum{3.30e10} & \bfseries\tablenum{3.30e10} & $<1\%$ \\
Partial randomization & BLISS--OO               & Robust PE    & 131\tnote{a} & 776 & \bfseries\tablenum{5.02e8} & \tablenum{1.58e11} & $74\%$ \\
qDRIFT                & BLISS--OO               & Robust PE    & {131\tnote{a}} & 524 & \tablenum{1.35e9} & \tablenum{1.89e11} & $42\%$ \\
$\mathbb{C}$-PRINT    & BLISS--$\mathbb{C}$-CDF & Bitwise IPEA & \bfseries 130 & 1   & \tablenum{1.53e11} & \tablenum{1.53e11} & $<1\%$ \\
\bottomrule
\end{tabular*}
\begin{tablenotes}[flushleft]
\footnotesize
\item[a] Set by state preparation of the orbital-optimized reference; the evolution circuits alone use 127 (partial randomization) and 93 (qDRIFT) logical qubits.
\item Each row is a single GSEE run at the selected operating point of the method, assuming ideal initial-state overlap.
The Hamiltonian representations (Section~\ref{sec:ham_compression}) combine BLISS with complex exact double factorization ($\mathbb{C}$-XDF), compressed complex double factorization ($\mathbb{C}$-CDF), or orbital optimization of the Pauli decomposition (OO).
Readout (Section~\ref{sec:qpe_protocols}) is by coherent quantum phase estimation (QPE), robust phase estimation (PE), or bitwise iterative phase estimation (IPEA).
A run consists of one circuit or of many independent circuits (each with its own state preparation), and the max-length circuit is the longest of these.
State preparation follows the matrix-product-state construction of Ref.~\cite{Fomichev2023} (Appendix~\ref{app:qre_state_prep}), at $1.2$--$1.5\times 10^{8}$ Toffolis per preparation.
\end{tablenotes}
\end{threeparttable}
\end{table}

\jn{iia}While the form of $h_D$ is well defined, for practical numerical implementation, we take the identity,
\begin{equation}
    c(\bm{\sigma} \cdot \bm{p}) \psi_L + (V - 2mc^2) \psi_S = E^+ \psi_S
\end{equation}
and enforce the non-relativistic limit
\begin{equation}
    \lim_{c \rightarrow \infty} c\, \psi_S = \frac{1}{2m} (\bm{\sigma} \cdot \bm{p}) \psi_L 
\end{equation}
on the basis functions, commonly referred to as ``kinetic balance''. By enforcing kinetic balance we are applying a basis transformation to the spinors, 
\begin{equation}
    \begin{bmatrix}
    \psi_L \\
    \psi_S
    \end{bmatrix}
    =
    \begin{bmatrix}
    I_2 & 0_2 \\
    0_2 & \frac{1}{2mc} (\bm{\sigma} \cdot \bm{p})
    \end{bmatrix}
    \begin{bmatrix}
    \psi_L \\
    \phi_L
    \end{bmatrix}
\end{equation}
which introduces $\phi_L$ as the \emph{pseudo} large component spinor that absorbs the momentum dependence of $\psi_S$. Using this basis transform, we can then define the full one electron \emph{modified} Dirac equation compatible with a finite basis implementation as a generalized eigenvalue problem of the following form
\begin{equation} \label{eq:mde}
    \begin{bmatrix}
    V & T \\
    T & W_0 - T
    \end{bmatrix}
    \begin{bmatrix}
    \psi_L \\
    \phi_L
    \end{bmatrix}
    = \begin{bmatrix}
    I_2 & 0_2 \\
    0_2 & \frac{1}{2mc^2} T
    \end{bmatrix}
    \begin{bmatrix}
    \psi_L \\
    \phi_L
    \end{bmatrix} E^+
\end{equation}
where $W_0 = \frac{1}{4m^2c^2} (\bm{\sigma} \cdot \bm{p}) V (\bm{\sigma} \cdot \bm{p})$ and $T = \frac{\bm{p}^2}{2m}$. 

Now, to describe the two-body electron-electron interaction, the following kernel is derived from quantum electrodynamics in a low order expansion, and making the assumption that frequency dependent effects are negligible for chemical applications giving the time-independent form,
\begin{equation}
    \mathcal{K}_B (i,j) = \frac{1}{r_{ij}} - \frac{1}{2 r_{ij}}\left[ \bm{\alpha}_i \cdot \bm{\alpha}_j + \frac{(\bm{\alpha}_i \cdot \bm{r}_{ij}) (\bm{\alpha}_j \cdot \bm{r}_{ij})}{r^2_{ij}} \right]
\end{equation}
known as the Coulomb-Breit kernel, where the Coulomb term is first, and the Breit term is second. The Breit term captures a portion of the magnetic and retardation effects of the two-electron interactions from QED. However, in many chemically relevant cases, we can just use the instantaneous Coulomb kernel,
\begin{equation}
    \mathcal{K}_C (i,j) = \frac{1}{r_{ij}} 
\end{equation}
with the modified Dirac equation to define the many body Dirac-Coulomb Hamiltonian. For the rest of this work, we make the approximation of using the instantaneous Coulomb interaction, as the primary relativistic effects we aim to model are of the one-electron variety.
\subsection{Exact two-component Hamiltonian}
For chemical systems, to reduce the complexity of simulating the full 4-component Dirac Hamiltonian, we would like to reproduce only the positive energy spectrum of the electron in the 4-component modified Dirac equation, using only two components and removing the small (pseudo-large) component of the solution. The form of this decoupling therefore looks like a block diagonalization of the 4-component form of the Hamiltonian
\begin{equation}\label{eq:eig_decouple}
    U^{\dg} 
    \begin{bmatrix}
     h_{LL} & h_{LS} \\
     h_{SL} & h_{SS}
    \end{bmatrix}
    U  = 
    \begin{bmatrix}
     h^{++} & 0 \\
     0 & h^{--}  
    \end{bmatrix}
\end{equation}
where $U$ is some unitary matrix that preserves the spectra of the positive and negative energy blocks of the electronic solution. This task has a long history in physics, originating from Foldy and Wouthuysen in 1950~\cite{foldy1950dirac}. There are a variety of methods that explicitly compute $U$ with various approximations, but a more well-known approach is the eXact 2-Component (X2C) method, developed collectively by various groups in the early 2000's~\cite{dyall2001interfacing,kutzelnigg2005quasirelativistic,iliavs2007infinite,liu2009exact}. We now explain the X2C method in more detail, and use it as our approach for generating a relativistic Hamiltonian for the quantum simulation algorithm and benchmarking in the following sections. 

\jn{iib}Specifically, after orthonormalizing the finite kinetically balanced basis of $N$ spatial functions, which casts the modified Dirac equation in Eq.~\eqref{eq:mde} into the standard eigenvalue form of Eq.~\eqref{eq:eig_decouple} for the matrix representation of $h_D$, the $2N$ positive-energy eigenvectors partition into $2N \times 2N$ large- and small-component coefficient blocks $C_L^+$ and $C_S^+$, with the exact coupling
\begin{equation}
    R = C_S^+ (C_L^+)^{-1}.
\end{equation}
Since we need the decoupling transformation to preserve the spectrum, taking the simple transform $W = \begin{bmatrix}
    I & -R^{\dg} \\ R & I
\end{bmatrix}$ is not enough; it requires proper normalization by taking the inverse square root of its overlap where one gets $W(W^\dg W)^{-1/2}$, providing the proper decoupling unitary
\begin{equation}
    U_{\text{X2C}} = 
    \begin{bmatrix}
    \Omega^+ & -R^{\dg}\Omega^- \\ R\Omega^+ & \Omega^-
    \end{bmatrix},
\end{equation}
where $\Omega^+ = (I + R^\dg R)^{-1/2}$ and $\Omega^- = (I + RR^\dg )^{-1/2}$. Once this is constructed, we apply $U_{\mathrm{X2C}}$ to the orthonormalized matrix representation of $h_D$ to obtain
\begin{equation}
U_{\mathrm{X2C}}^\dagger h_D U_{\mathrm{X2C}}
=
\begin{bmatrix}
h^{\mathrm{X2C}} & 0 \\
0 & h^{--}
\end{bmatrix}
\end{equation}
The upper block of the right-hand matrix is then our X2C one-electron Hamiltonian, containing the positive energy portion of the Dirac Hamiltonian's spectrum. We subsequently discard the $h^{--}$ containing the negative energy portion, and describe our Hamiltonian only with 2-component spinors with $h^{\text{X2C}}$. In practical X2C implementations the decoupling operator $U_{\text{X2C}}$ is obtained from positive-energy solutions of a one-particle 4-component Dirac equation in the presence of electron-nuclear interaction~\cite{iliavs2007infinite}. Once the $h^{\text{X2C}}$ operator is determined it can be used in a self-consistent field procedure to compute molecular 2-component spinors 
\begin{align}
    \psi = \begin{bmatrix}
    \psi^{+1/2}(\mathbf{r}) \\
    \psi^{-1/2}(\mathbf{r})
    \end{bmatrix} 
\end{align}
where $\psi^{\pm1/2}(\mathbf{r})$ are spatial functions of the electron coordinate $\mathbf{r}$,
analogous to non-relativistic molecular orbitals~\cite{szabo_modern_1996} corresponding to spin projections $\pm1/2$. Each spatial function is represented as a linear combination of the atom-centered basis functions $\{\chi_{\mu}\}_1^N$. 

For the actual target second quantized many-body Hamiltonian we want to simulate, we can replace our one-body term with the relativistic $h^{\text{X2C}}$ terms, and choose a two body interaction, such as the instantaneous Coulomb kernel $\mathcal{K}_C$. However, the exact theoretical decoupling of the Hamiltonian would require this procedure to be done in the full many-body basis, which scales prohibitively with many higher order terms. Therefore, X2C is only ``exact'' for one electron. However this doesn't limit the utility of the X2C Hamiltonian, and the final form of the X2C Hamiltonian has a familiar form to non-relativistic chemistry,
\begin{equation}\label{eq:x2c_ham}
    H_{\text{X2C}} = \sum_{p,q}^{2N} h_{pq}^{\text{X2C}} \hat{a}_p^\dg \hat{a}_q + \frac{1}{2} \sum_{p,q,r,s}^{2N} g_{pqrs} \hat{a}_p^\dg \hat{a}_r^\dg \hat{a}_s \hat{a}_q
\end{equation}
where $N$ is again the number of spatial orbitals, and in this spinor basis $\{\psi_q\}_1^{2N}$, $h_{pq}^{\text{X2C}}, g_{pqrs} \in \mathbb{C}$, and index ordering in $g_{pqrs}$ adheres to the chemists' convention. While utilizing the untransformed $g_{pqrs}$ integrals introduces a formal picture-change error relative to the complete Dirac-Coulomb Hamiltonian, this formulation successfully captures infinite-order scalar relativistic and one-body spin-orbit interactions non-perturbatively.
Throughout the rest of this work, we approximated two-electron spin--orbit effects by applying Boettger's screening factor~\cite{boettger2000} to the spin-dependent part of the one-electron X2C Hamiltonian by rescaling corresponding atomic-basis integrals
\begin{align}
   h_{\mu\nu}^{\text{X2C},\xi} \to \bigg(1 - \sqrt{\frac{Q(l_\mu)Q(l_\nu)}{Z_\mu Z_\nu}}\bigg) h_{\mu\nu}^{\text{X2C},\xi},
\end{align}
where $\xi \in \{x,y,z\}$, $\mu$ and $\nu$ refer to the indexes of basis functions $\chi_{\mu}$ and  $\chi_{\nu}$, $Z_\mu$ and $Z_\nu$ are the nuclear charges at the corresponding centers, and $Q(l)$ is the angular momentum ($l$)-dependent factor defined as 
\begin{align}
    Q(l) = \sum_{n = 0}^l 2n^2.
\end{align}

For quantum simulation of relativistic chemistry, this formulation halves the classical atomic-orbital matrix dimension and circumvents the steep classical overhead of evaluating and transforming four-component two-electron integrals. Under the standard no-pair approximation, four-component Dirac-Coulomb and X2C Hamiltonians span the same $2N$ positive-energy spinors and therefore require the same $2N$ system qubits. X2C halves the qubit count only relative to unprojected four-component models retaining explicit negative-energy states.

\section{Hamiltonian representations and compression}
\label{sec:ham_compression}
\begin{figure*}[t]
    \captionsetup{
        font=small,
        justification=raggedright,
        singlelinecheck=false
    }
\centering
% Cached from treefig.tex; render_treefig.tex rebuilds the PDF.
\includegraphics[width=0.90\linewidth]{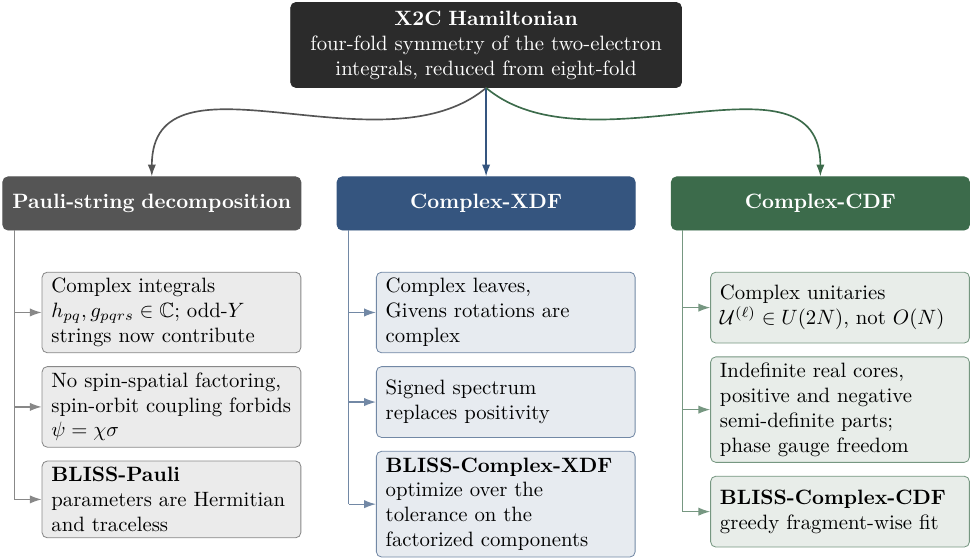}

\caption{Map of the compression and norm-optimization strategies of this
section. The four-fold symmetry of the X2C two-electron integrals,
Eq.~\eqref{eq:four_fold_symmetry}, is exploited along three routes: a direct
Pauli-string decomposition (Section~\ref{sec:pauli-string-decomp}), the complex
exact double factorization $\mathbb{C}$-XDF (Section~\ref{sec:mr_df}), and its
compressed counterpart $\mathbb{C}$-CDF (Section~\ref{sec:mr_cdf}). For each
route the boxes record what departs from the non-relativistic construction,
together with the BLISS realization it carries.}
\label{fig:ham-compression-map}
\end{figure*}

In the X2C Hamiltonian, a combination of scalar-relativistic orbital contraction and expansion, the increased integral density induced by SOC, and the loss of spin-block-diagonal structure in a spinor representation gives the one- and two-electron integrals a nontrivial matrix structure, resulting in a more complicated configuration space. In this section, we therefore describe several compression and norm-optimization strategies for the X2C Hamiltonian introduced in the previous section. Implementing the time-evolution operator $e^{-it\hat H}$ is the central theme of a quantum simulation which will be discussed in this and the following sections in more detail. The cost of doing so is usually dominated by the two-body term $g_{pqrs}$, which naively requires encoding $\mathcal{O}(N^4)$ entries into the quantum circuit, which is demanding in terms of both space and time complexity. In the non-relativistic setting, the eight-fold symmetry of the integrals helps considerably in this regard~\cite{Berry2019,LeeTHC2021,vonBurg2020,cohn2021quantum,Aquilante2011}, since it greatly simplifies the structure of the Hamiltonian. In the Pauli decomposition, for instance, it implies that only Pauli strings with an even number of $Y$ operators contribute. Together with the positive semi-definiteness of the Coulomb repulsion tensor, this structure permits efficient factorizations such as exact double factorization (XDF), compressed double factorization (CDF), and tensor hypercontraction. In relativistic chemical systems, however, spin-orbit coupling lowers the integral symmetry to four-fold and yields complex-valued tensors, while BLISS symmetry shifts and relativistic two-electron terms break positive semi-definiteness, making Hamiltonian compression considerably more challenging. In particular, the integrals of the X2C Hamiltonian are generally complex in the molecular Generalized Hartree-Fock (GHF) basis. The usual eight-fold symmetry is thereby reduced to a four-fold one,
\begin{equation}
    g_{pqrs} = g_{rspq} = (g_{srqp})^{*}= (g_{qpsr})^{*}\label{eq:four_fold_symmetry}
\end{equation}
\jn{spin}which holds in both the spin-full and spin-free sectors. In what follows, we describe various ways of exploiting this symmetry in different settings, namely the Pauli string decomposition, double factorization, and compressed double factorization as summarized in \cref{fig:ham-compression-map}.

\subsection{Pauli-string decomposition}\label{sec:pauli-string-decomp}
A standard approach for quantum simulation is to decompose a given Hamiltonian into a weighted sum of Pauli strings. 
We can form a complete orthonormal basis $\mathcal P$ on the space of complex $2^{2N}\times2^{2N}$ operators by taking $2N$ tensor products of the Pauli matrices $X,Y,Z$ and the $2\times2$ identity matrix $I$. This basis of Pauli strings then furnishes a Pauli expansion of any Hamiltonian 
\begin{align}
    \hat H = \sum_{P \in \mathcal P} h_P \hat P
\end{align} over $2N$ qubits.

Since the molecular electronic structure Hamiltonian is defined with respect to fermionic creation and annihilation operators, we must choose a mapping of fermions to qubits that respects the fermionic exchange statistics. Two common choices are Bravyi-Kitaev and Jordan-Wigner \cite{Bravyi2002,Jordan1928}. In the latter, the map is:
\begin{align}
    \hat a_p \to \frac12 Z_0\otimes Z_1 \otimes...\otimes Z_{p-1}\otimes (X + iY)_p
\end{align}
As a consequence, the number and types of Pauli strings formed from the fermionic products are restricted to a small subset, and we enumerate them in Appendix \ref{app:L-count}.

\begin{figure}[h!]
    \centering
     \captionsetup{
        font=small,
        justification=raggedright,
        singlelinecheck=false
    }
    \includegraphics[width=0.7\linewidth]{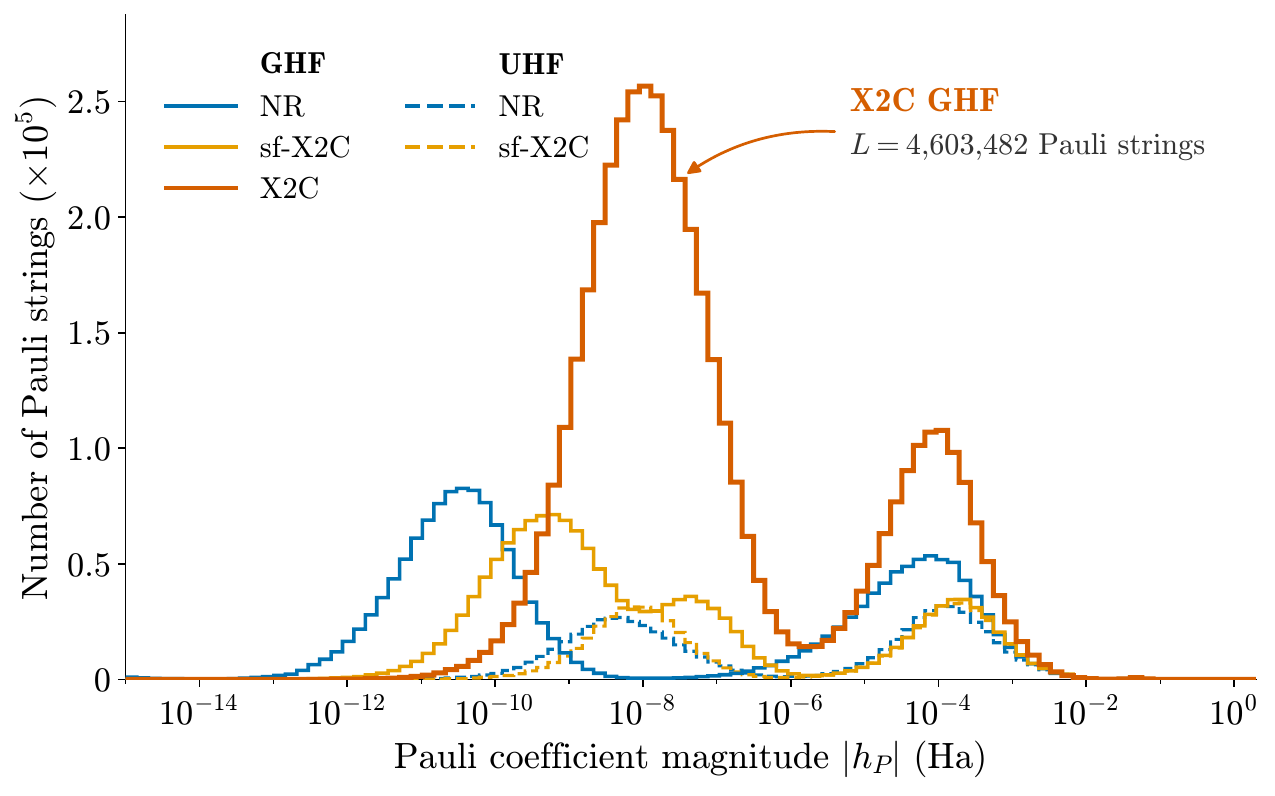}
    \caption{Distribution of Pauli coefficients for the U$_2$ dimer under a variety of relativistic and non-relativistic models using the Jordan--Wigner decomposition. All Hamiltonians are defined in a CAS(12,\,52) active space, where CAS($N_e$,\,$N_{\rm so}$) denotes $N_e$ electrons in $N_{\rm so}$ spinors. Here $|h_P|$ is the magnitude of the coefficient of Pauli string $P$, with the identity term omitted. The spin-free X2C (sf-X2C) model keeps the scalar-relativistic part of the X2C Hamiltonian and drops spin--orbit coupling. The non-relativistic (NR) $L$ bound is saturated by the NR UHF simulation, and the X2C $L$ bound is saturated by the X2C GHF simulation. At $L = 4{,}603{,}482$ Pauli strings, the X2C bound is about 6.9 times the NR bound.} 
    \label{fig:L-growth}
\end{figure}

The number of Pauli strings, $L$, can increase significantly when we compare non-relativistic and relativistic molecular Hamiltonians, and illustrates how the reduction of symmetry in $g_{pqrs}$ and $h_{pq}$ makes quantum simulation more challenging. $L$ can be bounded by simple counting arguments, and this count is saturated in the absence of point-group symmetry (or double-group symmetry in the case of X2C). For the standard spin-free non-relativistic Hamiltonian,
\begin{align}
    L_\text{non-relativistic} \leq 12 \binom{N}{4} + 4\binom{N}{2}^2 + 4(2N-1)\binom{N}{2} + \binom{2N}{2} + 2N \label{eq:non-relativistic-L-count}
\end{align}
whereas for the X2C Hamiltonian we find
\begin{align}
    L_\text{X2C} \leq 16 \binom{2N}{4} + (8N-3)\binom{2N}{2} + 2N. \label{eq:x2c-L-count}
\end{align}
The difference between the number of terms in the relativistic and non-relativistic models can be seen in \cref{fig:L-growth} and can be understood primarily from the breaking of two symmetries: spin-spatial factorization and real coefficients for $h_{pq}$ and $g_{pqrs}$. In the non-relativistic Hamiltonian, the absence of spin-orbit coupling means the spinor $\psi$ can be factored into a spatial wavefunction $\chi$ and spin wavefunction $\sigma$. The one- and two-body integrals are independent of spin as long as paired orbitals match, meaning their data can be compressed to the usual $N$ spatial orbitals. Furthermore, the absence of spin-orbit coupling lets us choose a real basis for the atomic orbitals and consequently express $h_{pq}$ and $g_{pqrs}$ as real tensors, so only Pauli strings with an even number of $Y$ contribute in the non-relativistic case.
\subsection{Double factorization}
\label{sec:double_factorization}
Having considered the direct Pauli-string decomposition of the X2C Hamiltonian via the Jordan--Wigner transformation, we now aim to reduce the representation complexity of the expensive two-body term despite its reduced four-fold symmetry. In non-relativistic quantum chemistry, spin-spatial factorization allows the two-electron integrals to be expressed over $N$ real spatial orbitals ($p, q, r, s \in \{1, \dots, N\}$). Their eight-fold symmetry and positive semi-definiteness admit a Cholesky decomposition $g_{pqrs} = \sum_{\ell=1}^{L} V_{pq}^{(\ell)} V_{rs}^{(\ell)}$ with $V^{(\ell)} \in \mathrm{Sym}_{N}(\mathbb{R})$. Diagonalizing each $V^{(\ell)}$ via its eigendecomposition yields the exact double-factorized (XDF) representation~\cite{Aquilante2011,Motta2018v2,Berry2019,vonBurg2020},
\begin{equation}
g_{pqrs}^{\mathrm{XDF}} = \sum_{\ell=1}^{L} \sum_{a,b=1}^{N} U_{pa}^{(\ell)} U_{qa}^{(\ell)} \, f_{a}^{(\ell)} f_{b}^{(\ell)} \, U_{rb}^{(\ell)} U_{sb}^{(\ell)},
\label{eq:nr_xdf}
\end{equation}
where $U^{(\ell)} \in O(N)$ diagonalizes $V^{(\ell)}$ with real eigenvalues $f_{a}^{(\ell)} \in \mathbb{R}$. Closely related is the compressed double-factorized (CDF) representation~\cite{cohn2021quantum,peng2017highly},
\begin{equation}
g_{pqrs}^{\mathrm{CDF}} = \sum_{\ell=1}^{L} \sum_{a,b=1}^{N} U_{pa}^{(\ell)} U_{qa}^{(\ell)} Z_{ab}^{(\ell)} U_{rb}^{(\ell)} U_{sb}^{(\ell)},
\label{eq:nr_cdf}
\end{equation}
where each product $f_{a}^{(\ell)} f_{b}^{(\ell)}$ in Eq.~\eqref{eq:nr_xdf} is relaxed to a general real symmetric core $Z^{(\ell)} \in \mathrm{Sym}_{N}(\mathbb{R})$. Whereas XDF is obtained deterministically and is exact when untruncated, CDF numerically optimizes $\{U^{(\ell)}, Z^{(\ell)}\}$ to approximate $g_{pqrs}$ with a smaller rank $L$. For the empirically observed scaling $L = \mathcal{O}(N)$, both factorizations compress the two-body tensor from $\mathcal{O}(N^{4})$ entries to $\mathcal{O}(N^{3})$ parameters.

However, neither Eq.~\eqref{eq:nr_xdf} nor Eq.~\eqref{eq:nr_cdf} carries over directly to the relativistic X2C Hamiltonian. Spin-orbit coupling breaks spin-spatial factorization, requiring a basis of $2N$ complex two-component spinors ($p, q, r, s \in \{1, \dots, 2N\}$) rather than $N$ spatial orbitals. Moreover, the complex integrals obey only the four-fold symmetry of Eq.~\eqref{eq:four_fold_symmetry}: individual index-swap symmetry ($p \leftrightarrow q$ or $r \leftrightarrow s$) is lost, and the integrals are no longer guaranteed to be positive semi-definite. In the following two subsections, we exploit this surviving four-fold symmetry to generalize both exact and compressed double factorization to the $2N$-spinor X2C Hamiltonian, beginning with complex exact double factorization ($\mathbb{C}$-XDF).

\subsubsection{Complex exact double factorization ($\mathbb{C}$-XDF)}
\label{sec:mr_df}

We now describe our implementation of a Hamiltonian compression strategy based on a variant of standard exact double factorization. We factorize the two sectors of the two-body tensor separately and label them by $G \in \{\mathrm{SF}, \mathrm{SO}\}$. The spin-free (SF) sector contains the electron-repulsion integrals and the other spin-free two-electron corrections, while the spin-orbit (SO) sector contains the relativistic spin-orbit two-electron integrals. For each sector, we interchange the first two indices of $g^{(G)}$ before reshaping it into a $N_{\rm so}^{2}\times N_{\rm so}^{2}$ supermatrix $\mathcal{G}_{AB} := g_{pqrs}^{(G)}$ with composite indices $A=(q,p)$ and $B=(r,s)$, flattened according to $(i,j)\mapsto N_{\rm so}(i-1)+j$. The four-fold symmetry of Eq.~\eqref{eq:four_fold_symmetry} then guarantees Hermiticity, since $\mathcal{G}_{BA}=g_{srqp}^{(G)}=(\mathcal{G}_{AB})^{*}$. To accommodate the loss of positive semi-definiteness, we use a signed spectral factorization that retains any negative eigenvalues of $\mathcal{G}$. Diagonalizing $\mathcal{G} = M^{\dagger}\Sigma M$, with $M$ unitary and the real eigenvalues $\Sigma^{(G,\alpha)}$ on the diagonal of $\Sigma$, gives
\begin{equation}
g_{pqrs}^{(G)}
= \sum_{\alpha=1}^{R^{(G)}} \mathcal{S}^{(G,\alpha)} \left(L_{qp}^{(G,\alpha)}\right)^{*} L_{rs}^{(G,\alpha)},
\label{eq:cholesky_like_df}
\end{equation}
where $R^{(G)} = \operatorname{rank}(\mathcal{G})$, so that $\alpha$ runs over the non-vanishing eigenvalues, and $\mathcal{S}^{(G,\alpha)} := \operatorname{sgn}\big(\Sigma^{(G,\alpha)}\big) \in \{-1,+1\}$ records their signs. The leaves $L^{(G,\alpha)}$ are $2N\times 2N$ complex matrices obtained by reshaping the rescaled eigenvectors, $L_{pq}^{(G,\alpha)} := \sqrt{|\Sigma^{(G,\alpha)}|}\,M_{\alpha,(p,q)}$. Eq.~\eqref{eq:four_fold_symmetry} also allows a second Hermitian pairing, $A=(p,s)$ and $B=(q,r)$, but it generally has a higher rank (Claim~\ref{claim:moderate_rank_pairing} in Appendix \ref{app:complex_xdf}) and, in practice, a larger one-norm, so we use the canonical pairing \footnote{Alternatively, one may choose the composite indices
$A=(p,q)$ and $B=(r,s)$, in which case the four-fold symmetry
of Eq.~\eqref{eq:four_fold_symmetry} gives rise to a complex
symmetric, but not generally Hermitian, supermatrix. One may
then invoke the Autonne--Takagi factorization to write
\begin{equation}
    \mathcal{G}^{\rm sym}_{AB}
    =
    \sum_{\alpha=1}^{R}
    M_{\alpha A}\sigma_{\alpha}M_{\alpha B},
\end{equation}
where $\boldsymbol{M}$ is unitary and $\sigma_{\alpha}$ are
the non-negative singular values of $\mathcal{G}^{\rm sym}$.
Defining the leaves as
$L_A^{(\alpha)}:=\sqrt{\sigma_{\alpha}}M_{\alpha A}$
then gives
\begin{equation}
    \mathcal{G}^{\rm sym}_{AB}
    =
    \sum_{\alpha=1}^{R}
    L_A^{(\alpha)}L_B^{(\alpha)},
\end{equation}
which more closely resembles the usual Cholesky decomposition
in the non-relativistic setting. Since this supermatrix differs
from the canonical Hermitian supermatrix only by a permutation
of its rows, the two have identical singular values and hence
the same outer factorization rank. For the corresponding choice of leaves, the Autonne--Takagi
factorization offers no further reduction in either the outer
or inner factorization ranks, nor in the resulting LCU one-norm.
Moreover, when the canonical supermatrix $\mathcal{G}$ admits
negative eigenvalues, their signs are absorbed into the
corresponding leaves as factors of $i$, rendering them
anti-Hermitian. Insisting on Hermitian leaves would therefore
come at the expense of generality, restricting us to positive
semidefinite supermatrices. We consequently adopt the signed
Hermitian factorization throughout this work.}. Compared with the non-relativistic Cholesky factorization, Eq.~\eqref{eq:cholesky_like_df} differs in two ways: the leaves are complex rather than real, and each term carries a sign $\mathcal{S}^{(G,\alpha)}$ that records whether its eigenvalue lies in the positive or negative part of the spectrum. 

In operator form, the leaves read
\begin{equation}
   \hat{\boldsymbol{L}}^{(\alpha)}
=
\sum_{pq}
L_{pq}^{(\alpha)}
\hat a_p^\dg \hat a_q . 
\end{equation}
Because the leaves are complex and neither hermitian nor symmetric in the composite pair indices, we first split each of them into hermitian and anti-hermitian parts,
\begin{equation}
    \hat{\boldsymbol{L}}^{(\alpha)}
=
\hat{\boldsymbol{L}}_1^{(\alpha)}
+
i\hat{\boldsymbol{L}}_2^{(\alpha)},
\end{equation}
with $\hat{\boldsymbol{L}}_j^{\dg} = \hat{\boldsymbol{L}}_j$ for $j \in \{1,2\}$ \footnote{For the canonical pairing, four-fold symmetry implies that
each eigenspace of $\mathcal{G}$, upon reshaping its eigenvectors,
is closed under Hermitian conjugation and therefore admits an
orthonormal basis of Hermitian matrices. For a nondegenerate
eigenvalue $\Sigma^{(\alpha)}$, the corresponding leaf is thus
Hermitian up to a global phase, i.e.,
$\boldsymbol{L}^{(\alpha)}
= e^{i\theta_{\alpha}}\boldsymbol{\widetilde{L}}^{(\alpha)}$,
where $(\boldsymbol{\widetilde{L}}^{(\alpha)})^{\dg}
= \boldsymbol{\widetilde{L}}^{(\alpha)}$.
More generally, for an eigenvalue of multiplicity $d$, the corresponding
leaves are related to a set of Hermitian leaves by a unitary
transformation within the degenerate eigenspace,
$\boldsymbol{L}^{(\alpha)}
= \sum_{\beta=1}^{d} C_{\alpha\beta}
\boldsymbol{\widetilde{L}}^{(\beta)}$, with
$\boldsymbol{C}\in U(d)$.
In either case, the signed-Cholesky decomposition of
Eq.~\eqref{eq:cholesky_like_decomp} remains invariant under this
transformation. Our splitting into Hermitian and anti-Hermitian
parts avoids explicitly constructing such a basis and preserves
the outer rank $R$ of the supermatrix. Moreover, the one-norm is also preserved under this splitting.}.

Substituting this into the two-body part of the X2C Hamiltonian in Eq.~\eqref{eq:x2c_ham} and carrying out some algebra, we get the following decomposition:
\begin{equation}
    \hat H^{(2)}_{G}
    =
    \frac{1}{2}
    \sum_{\alpha=1}^{R^{(G)}}
    \mathcal{S}^{(G,\alpha)}
    \sum_{j=1}^{2}
    \left(\hat{\boldsymbol{L}}_{j}^{(G,\alpha)}\right)^2
    -
    \hat H_{\mathrm{corr},G}^{(1)}~,\label{eq:xdf_hermitian_split}
\end{equation}
\jn{hcorr}where the corrected one-body piece, arising from the two-body contraction, is given as follows:
\begin{equation}
    \hat H_{\mathrm{corr},G}^{(1)} = \sum_{pq}\sum_r
\frac{1}{2}\left(g^{(G)}_{prrq}-g^{(G)}_{rrpq}\right)\hat a_p^\dg
\hat a_q~.
\end{equation}
This is proved in Claim~\ref{claim:cholesky_like_signed_decomposition} of Appendix~\ref{app:MR-DF-LCU}. Since $\hat{L}_{j}$ are now Hermitian, they can be further factorized via their eigen-value decomposition as:
\begin{equation}
L_{j,pq}^{(G,\alpha)}
=
\sum^{\Xi^{(G,\alpha,j)}}_{a}\big(U_{j,ap}^{(G,\alpha)}\big)^{*}
f^{(G,\alpha,j)}_{a}
U_{j,aq}^{(G,\alpha)} ,\label{eq:second_spectral_factorization}
\end{equation}
and substituting back into Eq. \eqref{eq:cholesky_like_df} 
we finally arrive at the $\mathbb{C}$-XDF factorization: 
\begin{equation}
g_{pqrs}^{(G),\mathbb{C}\rm -XDF}
    =
    \frac{1}{2}\sum_{\alpha=1}^{R^{(G)}}\mathcal{S}^{(G,\alpha)}
    \sum_{j=1}^{2}
\sum_{ab}\left(U_{j,ap}^{(G,\alpha)}\right)^*U_{j,aq}^{(G,\alpha)}
f^{(G,\alpha,j)}_{a}f^{(G,\alpha,j)}_{b}
\left(U_{j,br}^{(G,\alpha)}\right)^*U_{j,bs}^{(G,\alpha)}~.
\end{equation}
\jn{su}Here $\Xi^{(G,\alpha,j)}$ is the rank of a hermitian leaf component and $\boldsymbol{U}_j^{(G,\alpha)} \in U(2N)$ for all $\alpha$ and $G$. 
For the commonly observed rank scaling $R^{(G)}=\mathcal{O}(N)$, this decomposition
reduces the number of Hamiltonian parameters that must be encoded in the quantum circuit to $\mathcal{O}(N^3)$. Moreover, as shown in Section~\ref{sec:lcu_mr_df}, its structure naturally enables compact block-encoding constructions for the Hamiltonian.

\subsubsection{Complex compressed double factorization ($\mathbb{C}$-CDF)}
\label{sec:mr_cdf}
We now introduce a relativistic generalization of the CDF prescription introduced in Ref. \cite{cohn2021quantum}. The central idea underlying the CDF decomposition remains unchanged: one first rotates the fragments into a diagonal basis using suitable single-particle unitaries, uses these unitaries to diagonalize the corresponding operators in Fock space, rotates back to the original basis, and finally optimizes the unitaries and their associated eigenvalues to obtain the most compact representation. For the relativistic Hamiltonian, however, just as in the $\mathbb{C}$-XDF case, the precise form of the CDF representation and the associated unitaries becomes more restrictive because of the reduced four-fold symmetry and the loss of positivity of the one- and two-electron integrals arising from the new spin-nondiagonal contributions.

We begin by constructing the CDF representation of the one-electron part of the X2C Hamiltonian. The factorization acts on the two-electron part written in terms of products of one-body operators, $\frac{1}{2}\sum_{pqrs}g_{pqrs}\hat{a}_{p}^{\dg}\hat{a}_{q}\hat{a}_{r}^{\dg}\hat{a}_{s}$. Reordering the operators of Eq.~\eqref{eq:x2c_ham} into this form generates an extra one-body term, which we absorb into the modified one-body coefficients $h_{pq} \mapsto h_{pq}-\frac{1}{2}\sum_{r}g_{prrq}$. This matrix is Hermitian, and we diagonalize it as
\begin{equation}
    h_{pq} = \sum_{a=1}^{2N}\left(U^{(0)}_{pa}\right)^{*}Z^{(0)}_{aa}~U^{(0)}_{qa},\label{eq:one_body_cdf}
\end{equation}
where $U^{(0)}$ is a $2N\times 2N$ unitary matrix acting on the single-particle Hilbert space and the $Z^{(0)}_{aa}\in\mathbb{R}$ are the corresponding eigenvalues. Unlike in the non-relativistic case, $\hat{U}^{(0)} \in U(2N)$ is generally complex, whereas its non-relativistic counterpart belongs to the real subspace $O(N)$. Moreover, the eigenvalues $Z_{aa}$ are real but need not be positive. Ultimately, the unitary time-evolution operator is a many-body operator acting on the full Hilbert space. We therefore relate these single-particle transformations to the transformations of the creation and annihilation operators through the corresponding many-body unitaries:
\begin{equation}
    \big(\hat{\boldsymbol{U}}\big)^{\dg}\;\hat{a}^{\dg}_{p}\;\hat{\boldsymbol{U}} = \sum_{q}U_{pq}^{*}\hat{a}^{\dg}_{q}\;~,\qquad\big(\hat{\boldsymbol{U}}\big)^{\dg}\;\hat{a}_{p}\;\hat{\boldsymbol{U}} = \sum_{q}U_{pq}\hat{a}_{q}\label{eq:single_to_many_unitaries}
\end{equation}
This relation follows from the unitary Thouless theorem \cite{Thouless1960,RingSchuck1980,BlaizotRipka1986} (see Claim \ref{claim:thouless_theorem} in Appendix \ref{app:cdf_math_results} for more details) which connects single-particle and many-body unitaries in spin basis, together with the Hadamard lemma \footnote{see Chapter 3, Proposition 3.35 of Ref.~\cite{Hall2015} or Claim \ref{claim:hadamard_lemma} in Appendix \ref{app:cdf_math_results} for a simpler proof}. We now introduce the relativistic generalization of the CDF representation:
\begin{equation}
    g^{(G),\mathbb{C}\rm -CDF}_{pqrs} = \sum_{\ell=1}^{L}g^{(G,\ell)}_{pqrs} := \sum_{\ell=1}^{L}\sum_{a,b=1}^{2N}\left(U^{(G,\ell)}_{pa}\right)^{*}U^{(G,\ell)}_{qa}~Z^{(G,\ell)}_{ab}~\left(U^{(G,\ell)}_{rb}\right)^{*}U^{(G,\ell)}_{sb}\label{eq:cdf_x2c_two_body}
\end{equation}
which we show in Claim \ref{claim:CDF-X2C_representation} of Appendix \ref{app:cdf_math_results} to be the unique representation compatible with the four-fold symmetry in Eq. \eqref{eq:four_fold_symmetry}. The unitaries are parametrized as
\begin{equation}
    U^{(\ell)} = \exp\left(K_{ab}^{(\ell)}\right)
\end{equation}
such that $U^{(\ell)} \in U(2N)$ for $X^{(\ell)}\in \text{GL}(\mathbb{C},2N)$, with $K_{ab}^{(\ell)} = \frac{1}{2}\left(X^{(\ell)}_{ab}-(X^{(\ell)}_{ba})^{*}\right)$ denoting their complex antisymmetrization. The four-fold symmetry forces explicit complex conjugation of the unitaries in Eq.~\eqref{eq:cdf_x2c_two_body} and real symmetric cores, $Z^{(\ell)}\in\text{Sym}(2N,\mathbb{R})$, rather than general Hermitian ones. Each fragment is also invariant under the column-phase transformation $U^{(\ell)}\mapsto U^{(\ell)}D^{(\ell)}$, with $D^{(\ell)}$ diagonal and unitary, so its identifiable parameter space is $\left(U(2N)/U(1)^{2N}\right)\times\text{Sym}(2N,\mathbb{R})$. These redundant phase directions and the denser, complex-valued two-body tensor can make convergence harder, yet CDF still gives substantial resource reductions for Trotter-based simulations (Section~\ref{sec:applications}). Finally, whereas the positive semi-definite non-relativistic two-body tensor allows the cores to be confined to the cone $\mathbb{S}_+^{N}$, here they carry no sign constraint and range over all of $\text{Sym}(2N,\mathbb{R})$. Claim~\ref{claim:CDF-X2C_representation} and Corollary~\ref{cor:cdf_core_indefiniteness} in Appendix~\ref{app:cdf_math_results} give the proofs and show how splitting each core restricts the search to $\mathbb{S}_+^{2N}\cup\mathbb{S}_-^{2N}$.
\\
\subsection{Hamiltonian norm optimization}
We now discuss two key optimization strategies that we use extensively in this work, the block invariant symmetry shift (BLISS) \cite{loaiza2023blockinvariantsymmetryshiftpreprocessing} 
and orbital optimization. We explore three versions of BLISS in this paper. The first is BLISS for Pauli strings, which we denote as BLISS-Pauli. The second applies it to the complex double factorization routine of Section~\ref{sec:mr_df}, which we refer to as BLISS--$\mathbb{C}$-XDF. The third does the same for the complex compressed double factorization of Section~\ref{sec:mr_cdf}, which we call BLISS--$\mathbb{C}$-CDF. All three variants of BLISS differ not only in the cost function they optimize but also in how they optimize it, which is why each is worth expanding on separately.  Finally, we review the orbital optimization strategy of Refs.~\cite{Koridon2021,Gunther2026} for relativistic GHF orbitals, on which we rely heavily alongside BLISS-Pauli for randomized Pauli evolution. We later use these techniques in Sections~\ref{sec:gsee} and~\ref{sec:applications} to carry out the QPE-based resource estimation of the ground-state energy of the \ce{U2} dimer.
\label{sec:bliss_x2c_hamiltonian}
The gate complexity of fault-tolerant quantum simulation typically scales with the Hamiltonian one-norm $\lambda$. Writing the Hamiltonian as a linear combination of normalized (e.g., unitary) fragments,
\begin{equation}\label{eq:lcu_ham}
   \hat{H} = \sum_{\ell=1}^{L} h_\ell \hat{U}^{(\ell)}, \qquad \big\Vert{}\hat{U}^{(\ell)}\big\Vert{} = 1, 
\end{equation}
the associated one-norm is 
\begin{equation}
    \lambda = \sum_{\ell=1}^{L} \vert{} h_{\ell}\vert{}. 
\end{equation}
To reduce $\lambda$ without altering the target spectrum, BLISS~\cite{loaiza2023blockinvariantsymmetryshiftpreprocessing} adds to $\hat{H}$ a symmetry-preserving shift operator that annihilates every eigenstate in the physical symmetry sector. In the positive-energy electronic sector of the X2C Hamiltonian, particle-number conservation survives:
\begin{equation}
     (\hat{N}_e-N_e)|\Psi_0\rangle = 0
\end{equation}
where $\hat{N}_e = \sum_{p}\hat{a}_{p}^{\dg}\hat{a}_{p}$ is the particle number operator and $N_e$ is the number of active electrons in the chemical system. To set up the construction, we write the BLISS relativistic  Hamiltonian as
\begin{align}
     \hat{H}_{\rm BLISS}(\boldsymbol{\eta},\boldsymbol{\nu}) &= \hat{H}-\eta_1(\hat{N}_e-N_e)-\eta_2(\hat{N}_e^2-N_e^2)
     \nn\\
     &~~~~-\sum_{pq}\nu_{pq}\hat{a}_{p}^{\dg}\hat{a}_{q}(\hat{N}_e-N_e)\nn\\
     &\equiv \sum_{pq}\widetilde{h}_{pq}(\boldsymbol{\eta},\boldsymbol{\nu})\hat{a}_{p}^{\dg}\hat{a}_{q}+\frac{1}{2}\sum_{pqrs}\widetilde{g}_{pqrs}(\boldsymbol{\eta},\boldsymbol{\nu})\hat{a}_{p}^{\dg}\hat{a}_{r}^{\dg}\hat{a}_{s}\hat{a}_{q}\label{eq:H_B}
\end{align}
 where $\boldsymbol{\eta}\in \mathbb{R}^{2}$ and $\boldsymbol{\nu}\in \text{Herm}(2N,\mathbb{C})$, 
 since the one- and two-electron integrals are complex and spin non-diagonal. This parameterization carries a gauge freedom: under the shift $\boldsymbol{\eta}\mapsto\boldsymbol{\eta}+\boldsymbol{A}$ with $\boldsymbol{A} \propto \Tr(\boldsymbol{\nu})$, the traceful component of the $\boldsymbol{\nu}$-dependent term is absorbed into the $\boldsymbol{\eta}$ terms, so we take $\boldsymbol{\nu}$ to be traceless. Fixing the gauge this way removes a flat, non-identifiable direction from the optimization and improves its numerical conditioning. We now move on to discussing the various versions of BLISS we implement in this work.
 \\
 \paragraph{1. BLISS-Pauli and Orbital Optimization:} \label{sec:pauli-bliss} With an exact formula for the Pauli Hamiltonian one-norm $\lambda_P$,
 we can minimize it directly as an objective function. A formula like this for the non-relativistic model was first presented in \cite{Koridon2021}, and we derive the relativistic version in Appendix \ref{app:explicit-lambda}. Minimizing only over $\boldsymbol{\eta}$ and $\boldsymbol{\nu}$ defines a linear program with an exact global minimum \cite{Patel2025}.

However, it is clear from Eq.~\eqref{eq:H_B} that the linear program cannot reduce the contribution to $\lambda_P$ from $g_{pqrs} \hat a_p^\dg \hat a_q \hat a_r^\dg \hat a_s$ where the spinor indices $p,q,r,s$ are all pairwise distinct. This acts as a floor for pure BLISS-Pauli optimizations. Furthermore it may be that the molecular orbital basis chosen overly inflates $\lambda_P$. Both problems can be ameliorated by using another symmetry of the Hamiltonian, a global rotation of the spinor basis \cite{Koridon2021,Gunther2026}. The rotation is applied classically to the integrals and the reference state, so it adds no basis-change circuits. Thus our objective function is 
 \begin{align}
F(\boldsymbol{\eta},\boldsymbol{\nu},\boldsymbol{U}_\text{glob}) = \lambda_P(\boldsymbol{\eta},\boldsymbol{\nu}, \boldsymbol{U}_\text{glob})
 \end{align}
 and is optimized through gradient descent. This single global rotation can be seen as the simplest kind of orbital optimization since it does not diagonalize fragments of the Hamiltonian as with double factorization. We refer to the resulting Hamiltonian as BLISS--OO.
\\
 
 \paragraph{2. BLISS--$\mathbb{C}$-XDF:}
 Given an arbitrary compression scheme (XF) parameterized by $\boldsymbol{\mathfrak{X}}$, the BLISS--$\mathbb{C}$-XF decomposition follows from minimizing the cost function
  \begin{equation}
     F_{\rho}(\boldsymbol{\eta},\boldsymbol{\nu},\boldsymbol{\mathfrak{X}}) = \frac{1}{2}\|\widetilde{g}(\boldsymbol{\eta},\boldsymbol{\nu})-\widetilde{g}^{\rm XF}(\boldsymbol{\eta},\boldsymbol{\nu},\boldsymbol{\mathfrak{X}}) \|_F^2+\rho\Lambda_p(\boldsymbol{\eta},\boldsymbol{\nu},\boldsymbol{\mathfrak{X}})\label{eq:bliss_cost_function}
 \end{equation}
For the $\mathbb{C}$-XDF scheme introduced in the previous subsection $\boldsymbol{\mathfrak{X}} = \boldsymbol{\delta}$, where $\boldsymbol{\delta}=(\delta_{\rm rank},\delta_{\rm leaf})$ are the set of tolerances on the nonzero eigenvalues in the outer (cf. Eq. \eqref{eq:cholesky_like_df}) and inner (cf. Eq. \eqref{eq:second_spectral_factorization}) spectral decomposition of $\widetilde{g}$ respectively. $\Lambda_p$ is the $L_p$-norm of the factorized representation. Furthermore, $\|\cdot\|_F$ is the Frobenius norm of a quantity, and $\rho$ is the regularization parameter that sets the weight of the one-norm penalty, and suppresses the one-norm during cost-function minimization \cite{Caesura_2025}.
 \\
 \paragraph{3. BLISS--$\mathbb{C}$-CDF:} We now revisit the greedy fragment-by-fragment optimization prescription of Ref. \cite{fomichev2025} for this modified CDF representation, which differs from the global optimization over all fragments approach previously considered in the literature. \jn{tuples}The non-convex optimization problem is defined by minimizing the cost function in Eq. \eqref{eq:bliss_cost_function} for $\boldsymbol{\mathfrak{X}}= (\boldsymbol{X}, \boldsymbol{Z})$ for $\boldsymbol{X} = (X^{(1)},\cdots,X^{(L)})$ and $\boldsymbol{Z} = (Z^{(1)},\cdots,Z^{(L)})$ are the $L\times 2N\times 2N$ arrays to be optimized. We locally optimize the cost function via a greedy strategy, minimizing the normalized squared Frobenius reconstruction error for each fragment:
\begin{equation}
    F^{(\ell)}_{\rho}(\boldsymbol{\eta},\boldsymbol{\nu},\boldsymbol{X},\boldsymbol{Z}) = \frac{1}{\|R^{(\ell-1)}(\boldsymbol{X},\boldsymbol{Z}) \|_F^2}\left(\|\widetilde{g}^{(\ell)}(\boldsymbol{\eta},\boldsymbol{\nu})-R^{(\ell-1)}(\boldsymbol{\eta},\boldsymbol{\nu},\boldsymbol{X},\boldsymbol{Z}) \|_F^2+\rho\Lambda_p(\boldsymbol{\eta},\boldsymbol{\nu},\boldsymbol{X},\boldsymbol{Z})\right)\label{eq:cdf_greedy_cost_function}
\end{equation}
\jn{resid}while holding all preceding fragments fixed. Here,
\begin{equation}
    R^{(\ell-1)} = g-\sum_{m<\ell}\widetilde{g}^{(m)}~,
\end{equation}
is the residual obtained after accounting for all previously frozen fragments. We terminate the procedure at $\ell = L$ and report the optimal $(\boldsymbol{X},\boldsymbol{Z})$ pair together with the final squared Frobenius-norm residual error. The local greedy approach yields a speedup of $\mathcal{O}(L^2)$ relative to the global optimization. In some cases, however, greedy fitting may require additional fragments because earlier fragments cannot be readjusted, partially offsetting this computational advantage. Once the local-greedy CDF optimization is done, the BLISS parameters are optimized globally with respect to the cost function in Eq. \eqref{eq:bliss_cost_function} for fixed fragments $\boldsymbol{\mathfrak{X}} = (\boldsymbol{X},\boldsymbol{Z})$. This local-global optimization loop continues until both the local and global cost functions are optimized to obtain the optimal parameters $(\boldsymbol{\eta}^*,\boldsymbol{\nu}^*,\boldsymbol{X}^*,\boldsymbol{Z}^*)$. We implement the optimization using the \texttt{Adam} solver and employ the \textsc{jax} library \cite{jax2018github} to accelerate the algorithm and evaluate the gradients.

\section{Quantum simulation algorithms}
\label{sec:quantum_algos}
In this section, we review some of the state-of-the-art qubitization and Trotterization techniques for Hamiltonian simulation, together with their relativistic extensions. We build on the various Hamiltonian representations and compressions considered in the previous section and present their circuit-compatible forms, along with the quantum circuits that encode the corresponding time-evolution or qubitized walk operators. Furthermore, we review the best available optimization routines for Trotter-based simulations. These include fully and partially randomized evolution~\cite{Campbell2019,Gunther2026} for the Pauli-decomposition of Section \ref{sec:pauli-string-decomp} and the Symmetry-Protected Randomized Near-Integrable Trotter product formulas (SPRINT) of Ref. \cite{casaressprint2026} specialized for the relativistic CDF representation of Section \ref{sec:mr_cdf}.
\subsection{Qubitization and block encoding}
\label{sec:qubitization_mr_df}
In this section, we construct the block-encoding circuit and qubitized walk operator for the X2C Hamiltonian. Starting from the $\mathbb{C}$-XDF representation, we first derive an explicit linear combination of unitaries (LCU) decomposition and then compile its block-encoding circuit.

Qubitization provides a direct route from an LCU decomposition to ground-state energy estimation without simulating $e^{-i\hat{H}t}$. Given $\hat{H} = \sum_i \alpha_i \hat{U}_i$ with $\alpha_i > 0$ and self-inverse unitaries $\hat{U}_i$ (absorbing any signs into $\hat{U}_i$), a \textsc{prep} unitary encodes the coefficients into an ancilla state $\text{\textsc{prep}}\lvert 0\rangle = \lvert \mathcal{L}\rangle = \sum_i \sqrt{\alpha_i/\lambda}\,\lvert i\rangle$ with $\lambda = \sum_i \alpha_i$, and a \textsc{select} unitary applies $\hat{U}_i$ controlled on $\lvert i\rangle$. Together, they block-encode $\hat{H}/\lambda$ via $(\langle 0\rvert \text{\textsc{prep}}^\dagger)\,\text{\textsc{select}}\,(\text{\textsc{prep}}\lvert 0\rangle) = \hat{H}/\lambda$. Appending a reflection about $\lvert \mathcal{L}\rangle$ yields the qubitized walk operator
\begin{equation}
\hat{W} = \bigl(2\lvert \mathcal{L}\rangle\langle \mathcal{L}\rvert - I\bigr)\,\text{\textsc{select}}
        = \text{\textsc{prep}}\bigl(2\lvert 0\rangle\langle 0\rvert - I\bigr)\text{\textsc{prep}}^\dagger\,\text{\textsc{select}},
\end{equation}
which acts within an independent two-dimensional subspace for each eigenstate of $\hat{H}$ with eigenvalue $E_k$, giving walk eigenstates $\lvert \psi_k^\pm\rangle$ satisfying
\begin{equation}
\hat{W}\lvert \psi_k^\pm\rangle = e^{\pm i \arccos(E_k/\lambda)}\lvert \psi_k^\pm\rangle.
\end{equation}
Running quantum phase estimation directly on $\hat{W}$ extracts $E_k$ to precision $\eps$ using $\mathcal{O}(\lambda/\eps)$ walk-operator queries. The total cost is therefore governed by $\lambda$ and the gate complexity of a single walk step (\textsc{prep}, $\text{\textsc{prep}}^\dagger$, and \textsc{select}), both of which are set by the Hamiltonian factorization.

\subsubsection{Linear combination of unitaries decomposition}
\label{sec:lcu_mr_df}
We now derive the explicit LCU decomposition for the X2C Hamiltonian in the $\mathbb{C}$-XDF representation described in Section \ref{sec:mr_df}.
Factorizing the Hermitian leaf components in Eq. \eqref{eq:xdf_hermitian_split} in turn yields the LCU decomposition of the Hamiltonian,
\begin{equation}
    \hat{H}_{\mathbb{C}-\rm XDF} = \frac{1}{2}
\sum_{p=1}^{2N}(\hat{\boldsymbol{U}}^{(0)})^\dg
\left(\eps_{p}
\hat \sigma_{z,p}\right)
\hat{\boldsymbol{U}}^{(0)} +
\sum_{G=\rm SF,SO}\sum_{\alpha=1}^{R^{(G)}}\sum_{j=1,2}\big(\hat{\boldsymbol{U}}_j^{(G,\alpha)}\big)^{\dg}
\hat{\mathcal{F}}_j^{(G,\alpha)}
\hat{\boldsymbol{U}}_j^{(G,\alpha)}\label{eq:lcu_x2c_ham}
\end{equation}
where in writing the one-electron contribution, we have absorbed the minus sign into the eigenvalues, and we defined
\begin{equation}
\hat{\mathcal{F}}_j^{(G,\alpha)} = \frac{1}{8}\mathcal{S}^{(G,\alpha)}\left(
\sum_{p=1}^{\Xi^{(G,\alpha,j)}}
f_{p}^{(G,\alpha,j)}
\hat \sigma_{z,p}
\right)^2~.\label{eq:capital_f_eigenvalue}
\end{equation}
Here the unitaries $\hat{\boldsymbol{U}}^{(0)}$ and   $\hat{\boldsymbol{U}}^{(G,\alpha)}_j$ are the Givens rotations that act jointly on all $2N$ spinors rather than separately on two $N$-orbital spin sectors, so the underlying single-particle unitaries belong to $U(2N)$ (twice the dimension of the $N \times N$ spatial unitaries).  The eigenvalues $\eps_p$ and $f_p^{(G,\alpha,j)}$ are those of the contracted one-body integral and of the hermitian leaves, respectively, the former being derived from $h_{pq} = h^{\rm X2C}_{pq}-\frac{1}{2}\left(\sum_{r}g_{prrq}-\sum_{r}g_{rrpq}\right)$. A full derivation of this LCU decomposition is presented in Claim \ref{claim:x2c_df_lcu} of Appendix \ref{app:MR-DF-LCU}. With the decomposition in hand, the $\lambda$ one-norm can be read off directly:
\begin{align}
    \lambda &= \frac{1}{2}
\sum_p
\left|
\eps_p
\right|
+
\frac{1}{16}\sum_{G=\rm{SF,SO}}
\sum_{j=1,2}\sum_{\alpha=1}^{R^{(G)}}
\left(
\sum_{p=1}^{\Xi^{(G,\alpha,j)}}
\left|
f_{p}^{(G,\alpha,j)}
\right|
\right)^2~.
\end{align}
The additional factor of one-half in the two-body piece comes from oblivious amplitude amplification (OAA) via the Chebyshev polynomial technique, used previously in the non-relativistic context in Ref. \cite{LeeTHC2021,vonBurg2020}. The factor of $1/4$ reduction in the two-body one-norm arises simply because $p$ now runs over the spin indices, which are left uncontracted when working in a spinor basis; in the spin-diagonal case, the spin sum inside the square contributes an extra factor of two, which squares to four and recovers the familiar result of Ref. \cite{LeeTHC2021,vonBurg2020}.  As in non-relativistic double factorization, the outer rank can in principle scale quadratically with the orbital count i.e. $R^{(G)} \leq (2N)^2.$ We show in Section \ref{sec:applications}, however, that a suitable cutoff on the eigenvalues keeps $R^{(G)}\sim \mathcal{O}(N)$, just as in the non-relativistic-DF case.
\subsubsection{Block encoding}
\jn{iva2}
\begin{figure}[h!]
 \captionsetup{
        font=small,
        justification=raggedright,
        singlelinecheck=false
    }
  % Cached from circuit.tex; render_select_circuit.tex rebuilds the PDF.
  \centerline{\includegraphics[width=1.0\linewidth]{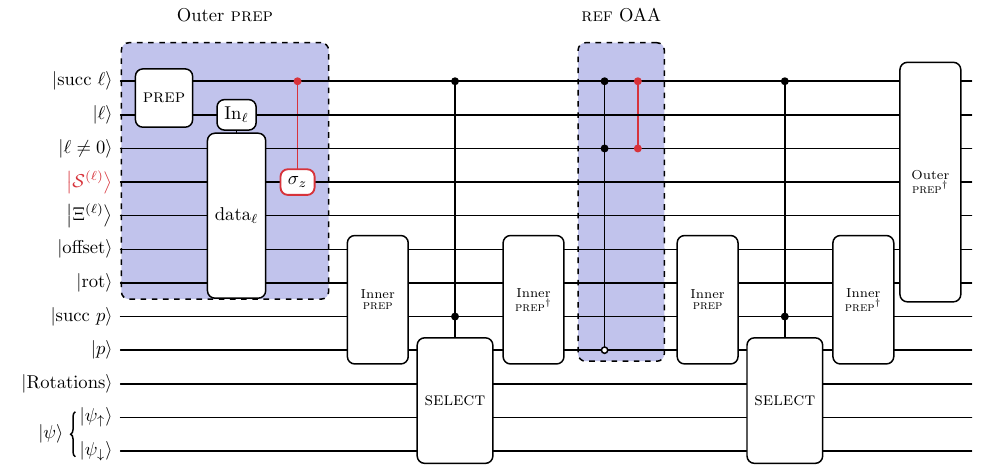}}
  \caption{ High-level overview of the block encoding circuit of
the X2C Hamiltonian in the $\mathbb{C}$-XDF representation, built on the
non-relativistic double-factorization circuit of
Refs.~\cite{vonBurg2020,LeeTHC2021}, to which we refer the reader for
details of the individual blocks. \prep splits into an outer stage and an
inner stage, which load the fragment and leaf data through QRO(A)M, indexed
on the outer label $\ell$ and the inner label $p$ respectively. Three features set the circuit apart from its
non-relativistic counterpart, all discussed in
Section~\ref{sec:qubitization_mr_df}; the first and third are highlighted in
\textcolor{X4}{red}. First, the sign register $\ket{\mathcal{S}^{(\ell)}}$
carries the sign $\mathcal{S}^{(G,\alpha)}$ of each leaf, read out of
data$_\ell$ alongside the rotation data and applied by a Clifford-$Z$
controlled on successful preparation of the $\ell$ register. Second, the spin
qubit is absent, along with the Hadamards and controlled swaps that accompany
it, since the spinor basis mixes spin from the outset. The spin-up and
spin-down wires therefore merge into the single system register $\ket{\psi}$,
and the Givens rotations within \select act on all $2N$ spinors. Third, the reflection in the Chebyshev-based OAA is followed by a CZ gate,
whose $-1$ phase corrects the sign of the reflection used in
Ref.~\cite{LeeTHC2021}. This recovers the second-order Chebyshev polynomial
$T_2$ responsible for the factor of two in $\lambda$, derived in
Corollary~\ref{coro:mr_df_lambda} of Appendix~\ref{app:MR-DF-LCU}. }
  \label{fig:select_circuit}
\end{figure}
Based on the LCU representation of the X2C Hamiltonian in Eq. \eqref{eq:lcu_x2c_ham} we build our block encoding circuit on top of the double factorization circuit previously presented in Refs. \cite{LeeTHC2021,Berry2019,vonBurg2020}; 
 the full block encoding circuit is given in \cref{fig:select_circuit}. The orbital transformation now acts on all $2N$ spinors rather than on $N$ spatial orbitals within a selected spin sector, thus increasing the rotation data and circuit cost. This data consists of the Givens angles that \select loads into $\ket{\rm Rotations}$. Furthermore, as we saw in Section \ref{sec:mr_df}, complex two-electron integrals give real eigenvalues rather than strictly positive ones, so the corresponding sign has to be tracked. We do this with a single qubit $\ket{\mathcal{S}^{(\ell)}}$ onto which the QROM (quantum read only memory) loads those signs, together with a controlled $Z$ gate that applies them, as described in the appendix of Ref. \cite{vonBurg2020}. The effect of adding the sign qubit is that the output width of the $\ell$-indexed offset QROM associated with the $\mathrm{In}_\ell$ and $\mathrm{data}_\ell$ blocks changes as $b_o\mapsto b_o+1$ in the non-relativistic-DF circuit resource formulas. Here, $\mathrm{In}_\ell$ marks the address register $\ket{\ell}$ of this QROM and $\mathrm{data}_\ell$ its output registers. Besides the sign, these hold the two-body flag $\ket{\ell\neq 0}$, the $\ket{\text{offset}}$ of the fragment's entries in the contiguous table, the rank $\ket{\Xi^{(\ell)}}$ and the angle $\ket{\rm rot}$. The last two are used to prepare the inner register $\ket{p}$ in a uniform superposition over the $\Xi^{(\ell)}$ eigenvalues of fragment $\ell$. The qubits $\ket{\text{succ}~\ell}$ and $\ket{\text{succ}~p}$ flag successful preparation of $\ket{\ell}$ and $\ket{p}$.
Table~\ref{tab:xdf_register_costs} of Appendix \ref{app:xdf_block_encoding_cost} lists the description and the logical-qubit cost of each register in \cref{fig:select_circuit}.
Since the orbital transformation acts directly on the spinor register $\ket{\psi}$, we no longer require the spin-selection ancilla of the non-relativistic-DF circuit and its associated controlled swaps and Hadamard gates. In the circuit, $\ell = 0$ corresponds to the one-body term, whereas $\ell = 1,\cdots,L$ runs over the two-body fragments, with $G$ and $j$ absorbed into this single outer label and should therefore be thought of as labeling the fragments with respect to the compound index $(\alpha,G,j)$. Counting both Hermitian components per factor,
\begin{equation}
    L=2\sum_G R^{(G)}, \qquad
    M=\sum_{G,\alpha,j}\Xi^{(G,\alpha,j)} := L\Xi~,\label{eq:qrom_data_size}
\end{equation}
where we have defined $\Xi$ as the average inner rank over the label $\ell$.
The outer and contiguous advanced QROM (QRO(A)M) tables contain $L+1$ and
$M+\Xi^{(0)}$ entries, respectively, where $\Xi^{(0)}\leq2N$
is the retained one-body rank.
When two-body spin-orbit terms are included, the sum runs over both sectors ($G \in \{\text{SF}, \text{SO}\}$); in later sections, we neglect them and retain only $G = \text{SF}$. Taking the size of the Givens rotations into account, the total data has the same linear scaling $\mathcal{O}(NL)$ as in the non-relativistic case, but with an additional constant prefactor of two. It is also worth noting that an important distinction from the XDF circuit of Ref. \cite{LeeTHC2021,vonBurg2020} is how we implement the reflection gate for the Chebyshev polynomial in OAA. In addition to the reflection gate, we also have a CZ gate so that the correct representation of the Chebyshev polynomial is recovered \footnote{For a matrix $M$, the second-order Chebyshev polynomial of the first kind is $T_2(M) = 2M^2-1$. Given a block encoding of $M$,
\begin{equation}
    \be(M) = \begin{pmatrix}
        \frac{M}{\lambda_{M}}&\star\\
        \star&\star
    \end{pmatrix},
\end{equation}
a block encoding of $T_2(M)$ follows from two applications of $\be(M)$ separated by the reflection $\text{REF}$ about the zero state of the block-encoding ancillas,
\begin{equation}
    \be(T_2(M)) = \be(M)\cdot\text{REF}\cdot\be(M)= \begin{pmatrix}
        \frac{M^2}{\frac{1}{2}\lambda^2_{M}}-1&\star\\
        \star&\star
    \end{pmatrix}.
\end{equation}
In the circuit of Ref.~\cite{LeeTHC2021}, however, the reflection is implemented with the opposite sign, $-\text{REF}$, so the same construction yields $-2M^2+1$ instead. This sign issue was first pointed out in Appendix F of Ref.~\cite{Ivanov:2024ufe}, and we correct it with the $-1$ phase supplied by the CZ gate.
}. Finally, the register that produces the contiguous register for the state preparation on the second register $|p\rangle$, along with the internal and external QROM registers, all increase in size as the ranks grow, and the rotation qubits double once again with the size of the Givens rotations. The asymptotic Toffoli gate cost is summarized in Table \ref{tab:xdf_toffoli_costs} of Appendix \ref{app:xdf_block_encoding_cost}.

\subsection{Trotter and randomized simulation}
Product formulas, encompassing both deterministic Trotter--Suzuki decompositions and randomized simulation protocols, provide an alternative to qubitization by directly approximating the time-evolution operator $e^{-i\hat{H}t}$ without block encoding $\hat{H}$. One decomposes the Hamiltonian into a sum of Hermitian fragments,
$\hat{H} = \sum_{\ell=1}^{L} \hat{H}^{(\ell)}$, whose individual exponentials
$e^{-i\hat{H}^{(\ell)}\delta}$ can be implemented directly, and approximates
$e^{-i\hat{H}t}$ as a sequence of these fragment unitaries. For a single step
$\hat{S}_{p}(\delta)$ of a deterministic $p$th-order Trotter--Suzuki product
formula with timestep $\delta = t/r$, the spectral-norm approximation error
over $r$ steps exhibits commutator scaling~\cite{Childs_2021},
\begin{equation}
\left\| e^{-i\hat{H}t} - \bigl[\hat{S}_{p}(t/r)\bigr]^{r} \right\|
= \mathcal{O}\!\left(
    \frac{t^{p+1}}{r^{p}}
    \sum_{\ell_{1},\dots,\ell_{p+1}=1}^{L}
    \left\|
        \bigl[\hat{H}^{(\ell_{p+1})},\dots,
        \bigl[\hat{H}^{(\ell_{2})},\hat{H}^{(\ell_{1})}\bigr]\cdots\bigr]
    \right\|
\right),
\end{equation}
where $\|\cdot\|$ denotes the spectral norm. Both the Pauli-string and $\mathbb{C}$-CDF representations of Section~\ref{sec:ham_compression} yield fragments amenable to this framework. Each fragment can be diagonalized by an efficient basis transformation (a Clifford circuit for Pauli strings, or a Givens-rotation network for $\mathbb{C}$-CDF fragments), so implementing $e^{-i\hat{H}^{(\ell)}\delta}$ requires a basis transformation, a layer of diagonal phase gates, and the inverse transformation. Whereas randomized protocols such as qDRIFT~\cite{Campbell2019} remove explicit dependence on the term count $L$ at the expense of one-norm ($\lambda$) scaling, deterministic Trotterization is governed by both $L$ and the nested commutators among fragments. In the subsections below, we develop two strategies tailored to the X2C Hamiltonian to mitigate these costs: randomization for the Pauli representation and $\mathbb{C}$-PRINT for the $\mathbb{C}$-CDF representation.
\subsubsection{Randomized evolution with Pauli strings}
\label{sec:partial_randomization_Pauli}

After decomposing the Hamiltonian into Pauli strings, the circuit for time-evolution can then be synthesized from these individual Pauli fragments using product formulas. Given the large number of terms seen in Fig. \ref{fig:L-growth} for the \ce{U2} dimer, ordinary deterministic Trotterization is a challenge. As each term in the decomposition may contribute multiple times to the circuit, the error and the required gate count and gate depth thus grow with the number of terms $L$ \cite{Childs_2021}. However, many of these Pauli strings have small weights and so contribute unequally to the time-evolution. In this spirit, randomized product formulas such as qDRIFT build the time-evolution circuit by sampling the Pauli strings by weight stochastically ~\cite{Chen2021,Campbell2019,Childs2019}. Here the Hamiltonian one-norm $\lambda$ becomes the main driver of resource estimations. For Hamiltonians consisting of many terms with small weights and a few terms of large weights, both $L$ and $\lambda$ may be prohibitively large as we find generically with relativistic X2C Hamiltonians. In this work we consider both fully randomized evolution with qDRIFT and the method of partial randomization introduced in \cite{Gunther2026}, which combines deterministic and randomized methods.

For randomized circuits we focus primarily on qDRIFT~\cite{Campbell2019} and Randomized Taylor Expansion (RTE)~\cite{Wan2022}. Specializing to Pauli strings $\hat H^{(\ell)} = h_\ell \hat P_\ell$, these randomized circuits construct the product formula by sampling the weights $|h_\ell|$ probabilistically. With probability $p_\ell = |h_\ell|/\lambda$, the circuit is built up from the unitary rotations $e^{-i\,\mathrm{sgn}(h_\ell)\phi \hat{P}_\ell}$.  In the convention of G\"unther et al.~\cite{Gunther2026}, all $N_{\rm qD}$ qDRIFT steps use the same rotation angle $\phi=\arctan(\lambda t/N_{\rm qD})$, whereas in RTE only the leading-order rotations use this angle. As a result, the number of rotations required to accurately approximate the target unitary evolution is not fixed, and depends quadratically on both $\lambda$ and time $t$. In phase estimation, RTE only attenuates the measured signal, while qDRIFT also biases its phase by an energy-dependent amount; however, qDRIFT requires about half as many rotations as RTE to achieve the same level of accuracy~\cite{Gunther2026}. For fully randomized evolution we therefore apply qDRIFT to the entire Hamiltonian, so that $\lambda$ is the full Pauli one-norm $\lambda_P = \sum_{\ell=1}^{L}|h_\ell|$, and account for its phase bias in the energy estimate (Appendix~\ref{sec:u2_pauli_resources}).

We now review the recipe for partial randomization. Given a list of $L$ Pauli strings $\hat P_\ell$ ordered by decreasing coefficient weights $|h_\ell|$, partition the list into a deterministic and randomized arm. The deterministic arm is defined by the $L_D \ll L$ Pauli strings with the largest weight, and the rest are assigned to the randomized arm. For systems with an uneven distribution of weights, $L_D$ can be chosen so that the combined weight of the randomized arm, $\lambda_R = \sum_{\ell>L_D}|h_\ell|$, is well below the total one-norm $\lambda_P$. Thus we have

\begin{align}
    \hat{H} = \sum_{\ell=1}^{L_D} h_\ell \hat{P}_\ell + \hat{H}_R~, \qquad \hat{H}_R = \sum_{\ell=L_D+1}^{L} h_\ell \hat{P}_\ell~.
\end{align}

The deterministic arm is then simulated using ordinary deterministic $p$-th order Trotterization. We will focus on even-order Trotterization, in particular $p=2$. The corresponding circuit is then symmetric in that the Trotterized terms sandwich the randomized circuit. For one Trotter step, we have
\begin{align}
    e^{-i\delta H} \approx \underbrace{e^{-i\frac\delta2 h_1P_1}...e^{-i\frac\delta2 h_{L_D}P_{L_D}}}_\text{First half of deterministic} \;e^{-i\delta H_R} \underbrace{e^{-i\frac\delta2 h_{L_D}P_{L_D}}...e^{-i\frac\delta2 h_1P_1}}_\text{Second half}
\end{align}
Then the randomized arm is simulated using RTE rather than qDRIFT, following Ref.~\cite{Gunther2026}. The randomized arm then only attenuates the signal, and the energy bias comes entirely from the Trotter error of the product formula above. The number of sampled rotations then scales with $\lambda_R^2$ rather than $\lambda_P^2$. These considerations are explored further in Section \ref{sec:Pauli_error_compilation}.

Following G\"unther et al.~\cite{Gunther2026}, we expand the deterministic rotation angles in binary. At each bit position, we group commuting, independent Pauli strings and apply their equal-angle contributions by Hamming-weight phasing. To reduce the number of ancilla qubits, we use the shifted additions described by Sanders et al.~\cite{Sanders2020} to share one phase-gradient register across all bit positions in the deterministic arm, which reduces the logical-qubit count of the evolution circuit for \ce{U2} from 227 to 127. See Appendix~\ref{app:pauli_circuit_optimizations} for the implementation of these grouped rotations in the double-sided Hadamard test.

\subsubsection{Processed Randomized near-Integrable Trotterization with $\mathbb{C}$-CDF}
\label{sec:mr_cdf_sprint}
\paragraph{Relativistic CDF Hamiltonian:}  We now derive the CDF-X2C Hamiltonian within this framework and discuss how it differs from its non-relativistic counterpart considered previously in Refs. \cite{fomichev2025,casaressprint2026}. 

In order to derive the CDF X2C Hamiltonian we substitute the relativistic CDF ansatz of Eq. \eqref{eq:cdf_x2c_two_body}, together with the one-body representation in Eq. \eqref{eq:one_body_cdf} and the transformations in Eq. \eqref{eq:single_to_many_unitaries}, into the X2C Hamiltonian in Eq. \eqref{eq:x2c_ham} which yields
\begin{align}
    \hat{H}_{\mathbb{C}\rm -CDF} &= E_{\rm core}+\sum_{G=\rm SF,SO}\sum_{\ell=1}^L\big(\hat{\boldsymbol{U}}^{(G,\ell)}\big)^{\dg}\Bigg[\frac{1}{8}\sum_{p\neq q}^{2N}Z^{(G,\ell)}_{pq}\hat{\sigma}_{z,p}\hat{\sigma}_{z,q}
    -\frac{1}{4}\sum_{p,q=1}^{2N}Z^{(G,\ell)}_{pq}\hat{\sigma}_{z,q}\Bigg] \hat{\boldsymbol{U}}^{(G,\ell)}\nn\\
    &\qquad\qquad\qquad\qquad\qquad\qquad-\frac{1}{2}\big(\hat{\boldsymbol{U}}^{(0)}\big)^{\dg}\Bigg[\sum_{p=1}^{2N}Z^{(0)}_{pp}\hat{\sigma}_{z,p}\Bigg]\hat{\boldsymbol{U}}^{(0)}\label{eq:cdf_x2c_hamiltonian}
\end{align}
where
\begin{equation}
    E_{\rm core} = \frac{1}{2}\sum_{p=1}^{2N}Z^{(0)}_{pp}+\sum_{G=\rm SF,SO}\Bigg[\frac{1}{8}\sum_{\ell=1}^{L}\sum_{p\neq q}^{2N}Z_{pq}^{(G,\ell)}+\frac{1}{4}\sum_{\ell}\sum_{p=1}^{2N}Z_{pp}^{(G,\ell)}\Bigg]
\end{equation}
is the frozen-core energy contribution. A complete derivation of Eq. \eqref{eq:cdf_x2c_hamiltonian}, together with that of the expression above, is presented in Appendix \ref{app:MR-CDF}.

\begin{figure}[!ht]
\captionsetup{
        font=small,
        justification=raggedright,
        singlelinecheck=false
    }
\centering
% Cached from cdf_circuits.tex; render_cdf_circuits.tex rebuilds the PDF.
\includegraphics[width=0.6\linewidth]{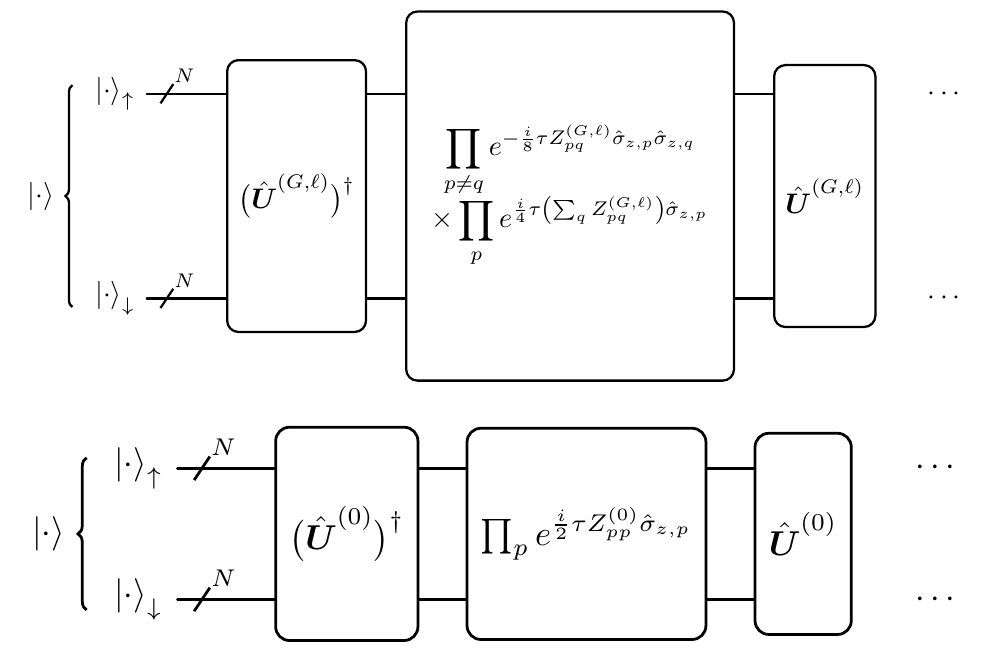}
\caption{
Circuits for the one-body ($\ell=0$, bottom) and $\ell$-th two-body (top)
fragments of Eq.~\eqref{eq:cdf_x2c_hamiltonian}, where 
$\hat{\boldsymbol{U}}^{(\ell)}$ is the many-body unitary of
Eq.~\eqref{eq:single_to_many_unitaries}, realized as a network of Givens rotations. The $G= \rm SF, SO$ index flags the spin-free (including the non-relativistic Coulomb term) and spin-orbit two-body terms respectively.
The trailing wires denote the fragments that follow in the product formula. In
contrast to Figure~4 of Ref.~\cite{fomichev2025}, where the basis rotation is block
diagonal over the spin sectors and acts separately on the spin-up and spin-down wire
groups, here every gate spans both registers. This is indicated by the brace on the
left, which collects the spin-up and spin-down wires $\left|\cdot\right\rangle_{\uparrow}$
and $\left|\cdot\right\rangle_{\downarrow}$ into the single spinor register
$\left|\cdot\right\rangle$ on which each fragment acts as a whole.}
\label{fig:x2c_cdf_circuits}
\end{figure}
 At first sight, the form of the CDF Hamiltonian in Eq. \eqref{eq:cdf_x2c_hamiltonian} closely resembles that considered in Refs. \cite{fomichev2025,casaressprint2026}, nevertheless, several noteworthy differences arise. First, the spin degrees of freedom are entirely encoded in the composite spinor indices $p = (p_{\rm spat},\gamma)$. Because the cores $Z^{(\ell)}$ themselves carry these spinful indices, they can no longer be decoupled from the Pauli-$Z$ operators $\hat{\sigma}_{z}\otimes\hat{\sigma}_{z}$. Consequently, additional factors of $1/2$ appear in $E_{\rm core}$ that would otherwise cancel under the spin summation. Second, the unitaries appearing on the right are Hermitian conjugated rather than transposed, as in the non-relativistic case. Third, like in the qubitization case in the previous section, the unitaries act on the full spin Hilbert space. The individual spin components $\hat{\boldsymbol{U}} = \hat{\boldsymbol{U}}_{\downarrow}\otimes\hat{\boldsymbol{U}}_{\uparrow}$ therefore no longer act independently on the spin-down and spin-up sectors of the Hilbert space, instead, their action mixes the two spin sectors. Finally, we introduce an additional index $G$ that flags whether a given contribution to the X2C Hamiltonian is spin-free or spin-orbit in character. This index is switched on in the same way as the CDF fragment index $\ell$, and both are stored in the same register that controls the rotation unitaries. As a consequence of the third point, we can no longer employ the spin-factorized decomposition of the many-body unitary transformation operator $\hat{\boldsymbol{U}} = (\hat{\boldsymbol{U}}_{\downarrow}\otimes \boldsymbol{1})(\boldsymbol{1}\otimes\hat{\boldsymbol{U}}_{\uparrow})$ that was assumed in Refs. \cite{fomichev2025,casaressprint2026}. This fundamental change in how the unitary acts on the CDF fragments in a spin-non-diagonal way is summarized in the circuit shown in \cref{fig:x2c_cdf_circuits}. It should be further noted that, as in Refs. \cite{casaressprint2026,fomichev2025}, we combine the consecutive Givens rotations $\big[U^{(\ell)}\big]^{\dg}U^{(\ell+1)}$ for $\ell \neq 0$ into a single object called $V^{(\ell)}$, which reduces the gate cost associated with these by a factor of $1/3$. This can be done due to the group closure property of $U(2N)$ under multiplication.
 
As CDF decomposition is often noisier than its uncompressed counterpart, it is a more secure strategy to add back the residual two-electron tensor left behind by the rank-$L$ CDF decomposition, thereby recovering the exact two-body tensor:
\begin{equation}
    g_{pqrs} =  g^{\mathbb{C}\rm -CDF}_{pqrs}+R_{pqrs}~.\label{eq:residuals}
\end{equation}
Following the Jordan-Wigner transformation of the creation and annihilation operators, the contribution of this residual to the Hamiltonian admits the Pauli-string decomposition
\begin{equation}
\sum_{pqrs}R_{pqrs}\hat{a}^{\dg}_{p}\hat{a}_{q}\hat{a}^{\dg}_{r}\hat{a}_{s} = \sum_{g}c_{g} \hat P_g
\end{equation}
which yields the full X2C Hamiltonian in the form
\begin{equation}
    \hat{H}_{\rm X2C} = \hat{H}_{\mathbb{C}\rm -CDF}+\sum_{g}c_g \hat P_g~,
\end{equation}
which is generally applicable even in the presence of BLISS shifts.
 Finally, it is worth noting that adding the residual term might seem to put us back to encoding all $16N^4$ entries, which is not the case. We show later that this residual can be encoded using a less costly strategy such as qDRIFT, already discussed in Section \ref{sec:partial_randomization_Pauli}. Since the residual norm is kept to a minimum, the error associated with the qDRIFT approximation remains well controlled. 

\paragraph{$\mathbb{C}$-PRINT optimizations:}
\begin{figure*}[h!]
\captionsetup{
        font=small,
        justification=raggedright,
        singlelinecheck=false
    }
\centering
% Cached from opt_hierarchy.tex; render_opt_hierarchy.tex rebuilds the PDF.
\includegraphics[width=0.85\linewidth]{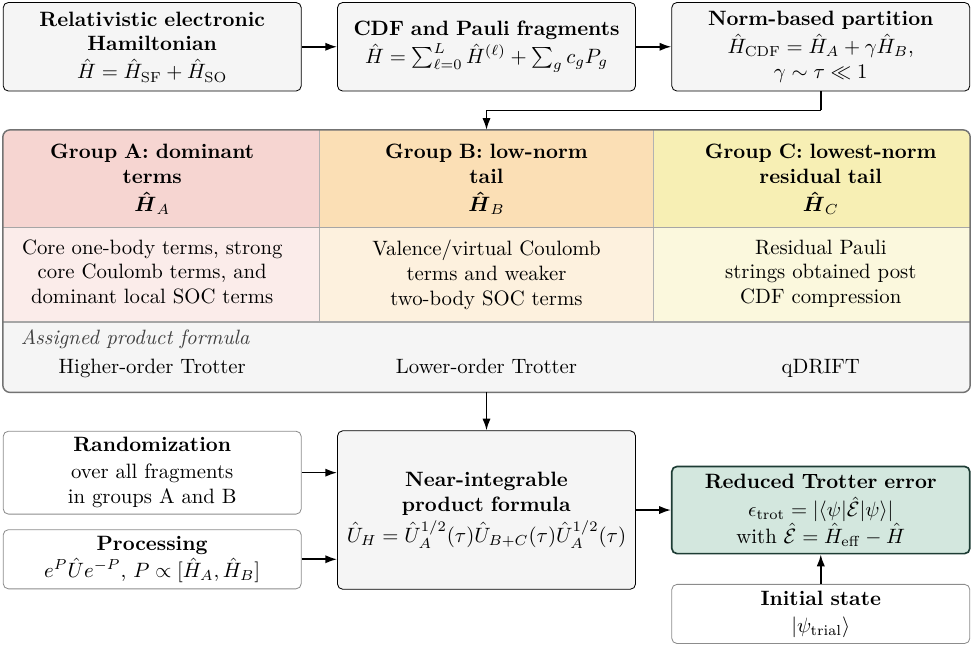}

\caption{Optimization hierarchy for relativistic
         electronic-structure simulation. The Hamiltonian is rewritten in the
         compressed double-factorized and Pauli-fragment form and partitioned by
         fragment norm (top), each group is assigned a product formula matched to its
         norm (middle), the resulting near-integrable product formula, together
         with randomization and similarity-transform processing, yields a reduced
         Trotter error, evaluated with respect to a classical initial state (bottom). }
\label{fig:sprint-opt-hierarchy}
\end{figure*}
$\mathbb{C}$-PRINT borrows a subset of techniques from the SPRINT method recently introduced in Ref. \cite{casaressprint2026}. The latter is best understood as a hierarchy of approximations layered on top of a product formula, each of which buys accuracy without paying the gate cost that accuracy would ordinarily demand. The starting observation is that the CDF and Pauli fragments of a relativistic Hamiltonian span a wide range of norms. We therefore sort them into a group $A$ of large fragments, a group $B$ whose norms are smaller by a factor of $\gamma$, and a group $C$ collecting the residual tail of Eq. \eqref{eq:residuals}. Nested commutators built from the smaller fragments are suppressed by powers of $\gamma$, so each group can be evolved with a formula matched to its own norm rather than with a single formula matched to the worst case. Concretely, we use a fourth-order near-integrable formula, 
\begin{equation}
    \hat V_{4,2}(\delta) = \hat S_{4,A}(\delta/2)\times \hat V_{2,B+C}(\delta)\times \hat S_{4,A}(\delta/2)~,
\end{equation}
in which the $B+C$ block is itself handled at second order,
\begin{equation}
   \hat V_{2,B+C}(\delta) = \hat S_{1,B}(\delta/2)\hat S_{\rm qDRIFT,C}(\delta)\hat S^{\dg}_{1,B}(-\delta/2)~.
\end{equation}
Because group $A$ is small and group $C$ is evolved with qDRIFT, the dominant cost is that of a second-order Trotter-Suzuki formula while the accuracy remains fourth-order. We also use four additional methods from  Ref.~\cite{casaressprint2026}: processing, randomization, direct computation of the Trotter error from a trial state, and QROM-based data compilation.

Processing conjugates the time evolution by a similarity transformation $e^{\hat{P}}$ chosen to suppress the leading-order nested commutators. Since $e^{\hat{P}}$ is applied only once before and once after the full evolution, its cost is sub-leading. Randomizing the fragment ordering at every Trotter step causes nested commutators to cancel on average whenever their innermost pair of fragments appears nowhere else in the nesting. This introduces no additional resource overhead and, in the non-relativistic case, reduces the Toffoli count by a factor of $1.4$~\cite{casaressprint2026}. We also replace the commonly used spectral-norm commutator bound~\cite{Berry_2006,Childs_2021}, which can substantially overestimate the Trotter error, with the effective-Hamiltonian error estimate of Ref.~\cite{Maxwell_2026}. By working in a grouped Hall basis, this estimate reduces the number of commutators that must be evaluated at fourth order from $\mathcal{O}(n^5)$ to $\mathcal{O}(n^2)$, where $n$ is the total number of fragments in the Hamiltonian.

The diagonal rotation blocks are compiled by loading cumulative phases through QROM instead of synthesizing individual $\sigma_z\otimes\sigma_z$ rotations, combined with the double-phase trick of Ref.~\cite{fomichev2025}, which halves the bit precision required. The one SPRINT ingredient we leave aside is symmetry protection, since we do not implement GRADE (a factorization scheme that smoothly interpolates between tensor hyper-contraction and CDF cf. Section II.A of Ref. \cite{casaressprint2026}) for relativistic Hamiltonians here. The big picture map of the strategy we adopt is summarized pictorially in \cref{fig:sprint-opt-hierarchy}. See Appendices~\ref{app:trotter_sprint_optimizations} and~\ref{app:trotter_qrom_optimizations} for details of the explicit group assignments, QROM based compilation, near-integrability product formulas and their applications.

\section{Ground-state energy estimation and resource analysis}
\label{sec:gsee}

We now connect the relativistic Hamiltonian representations of Section~\ref{sec:ham_compression} and the simulation algorithms of Section~\ref{sec:quantum_algos} to ground-state energy estimation (GSEE) within chemical accuracy, defined throughout as $\eps_{\rm target} = 1.6$~mHa. Because each simulation method pairs with a distinct phase-estimation readout and error-mitigation pipeline, we first establish the shared phase-estimation, state-preparation, and error-budget framework (Section~\ref{sec:qpe_protocols}) before detailing the resource-optimization levers for qubitization (Section~\ref{sec:qubitization_error_compilation}), randomized Pauli evolution (Section~\ref{sec:Pauli_error_compilation}), and $\mathbb{C}$-PRINT (Section~\ref{sec:sprint_error_compilation}). Detailed QPE circuit reviews and numerical search protocols are deferred to Appendices~\ref{app:quantum_phase_estimation} and~\ref{app:qre_details}, respectively. We apply these strategies to the \ce{U2} dimer in Section~\ref{sec:applications}.

\subsection{Phase estimation, state preparation, and error-budget conventions}
\label{sec:qpe_protocols}

Each simulation algorithm is paired with the quantum phase estimation (QPE) protocol that best matches its space--time profile. Table~\ref{tab:qpe_summary} summarizes the three quantum protocols and their resource trade-offs, with full circuit descriptions in Appendix~\ref{app:quantum_phase_estimation}.

\begin{table}[h!]
\captionsetup{
    font=small,
    justification=raggedright,
    singlelinecheck=false
}
\centering
\setlength{\tabcolsep}{6pt}
\begin{threeparttable}
\caption{\small Summary of the phase-estimation protocols, readout ancilla overheads, and state-preparation multiplicities, paired with each simulation strategy.}
\label{tab:qpe_summary}
\small
\renewcommand{\arraystretch}{1.15}
\begin{tabular*}{\textwidth}{@{\extracolsep{\fill}}llll@{}}
\toprule
Simulation method & QPE protocol & QPE ancillas & State preps / run  \\
\midrule
Qubitization (BLISS--$\mathbb{C}$-XDF) & Coherent QPE~\cite{LeeTHC2021} & $\ceil{\log_2 \mathcal{I}}$ & $1$ \\
Randomized Pauli evolution (BLISS--OO) & Robust PE (RPE)~\cite{Gunther2026,Kimmel2015RobustPhaseEstimation} & $1$ & $N_{\rm tests}$  \\
$\mathbb{C}$-PRINT (BLISS--$\mathbb{C}$-CDF) & Bitwise IPEA~\cite{AspuruGuzik2005MolecularEnergies,Dobsicek2007IterativeQPE} & $1$ & $1$ \\
\bottomrule
\end{tabular*}
\end{threeparttable}
\end{table}

\begin{itemize}
    \item \textbf{Coherent QPE (Qubitization):} Applied directly to the qubitized walk operator $\hat{W}$ of Section~\ref{sec:qubitization_mr_df}, whose eigenphases $\theta_k = \pm \arccos(E_k / \lambda)$ encode the spectrum of $\hat{H}$. Recovering an eigenvalue $E_k = \lambda \cos\theta_k$ to target phase-estimation error $\eps_{\rm QPE}$ via optimal (cosine-windowed) QPE~\cite{LeeTHC2021} requires
    \begin{equation}
        \mathcal{I} = \ceil{\frac{\pi\lambda}{2\eps_{\rm QPE}}}
        \label{eq:circuit_depth}
    \end{equation}
    controlled walk-operator queries and $\ceil{\log_2 \mathcal{I}}$ readout ancilla qubits (see Chapter 5 of Ref. \cite{lin2022lecturenotesquantumalgorithms} or Chapter 5 of Ref. \cite{nielsen2010quantum} for further details).

    \item \textbf{Robust phase estimation (Randomized Pauli evolution):} Uses single-ancilla Hadamard tests on controlled time evolutions over a doubling schedule $t_m = 2^m \delta$ ($m = 0,\ldots,M$) to estimate both quadratures of $\langle\psi|e^{-i\hat{H}t_m}|\psi\rangle$ (Appendix~\ref{app:pauli_rpe}). Because RPE tolerates constant additive noise in individual circuits, accuracy is governed by the accumulated evolution time and statistical averaging rather than driving every circuit segment below $\eps_{\rm target}$, enabling a root-mean-square (quadrature) error budget.

    \item \textbf{Iterative phase estimation ($\mathbb{C}$-PRINT):} Uses the bitwise semiclassical iterative phase estimation algorithm (IPEA)~\cite{AspuruGuzik2005MolecularEnergies,Dobsicek2007IterativeQPE} to extract an $m$-bit phase sequentially from least to most significant bit on a single reused ancilla via mid-circuit measurements and classical phase-feedback rotations (Appendix~\ref{app:iterative_qpe}). Dropping the multi-qubit quantum Fourier transform register used in coherent QPE eliminates the additional readout ancilla overhead at the cost of serial measurement and feedforward rounds while preserving the coherent nature of the textbook QPE.
\end{itemize}

\paragraph*{Initial state preparation and overlap convention.}
All three protocols initialize the $N_{\rm so}=2N$ system qubits in a classically obtained matrix product state (MPS) from DMRG using the sequential canonical-MPS compilation of Ref.~\cite{Fomichev2023}. Unlike non-relativistic spatial-orbital encodings (local dimension $d=4$), each relativistic site encodes the occupation of a single complex spinor ($d=2$). Crucially, the gate-synthesis error $D_{\rm synth}$ incurred while loading the MPS enters the success-probability budget rather than the additive energy-error budget: if the ideal classical MPS has squared overlap $p_{\chi} = |\langle \Psi_0 | \Psi_{\rm MPS}\rangle|^2$ with the target ground-state subspace, the synthesized state retains overlap $p_{\rm true} \ge p_{\chi} - D_{\rm synth}$ (Appendix~\ref{app:qre_state_prep}). \jn{pzero}Throughout Section~\ref{sec:applications}, we report single-run resource estimates under the idealized assumption $p_{\rm true}=1$, excluding the $\mathcal{O}(1/p_{\rm true})$ repetition factor needed to compensate for imperfect ground-state overlap. Even within a single run, however, state-preparation costs enter asymmetrically: coherent QPE and bitwise IPEA load the trial state once, whereas RPE requires a fresh state preparation for every Hadamard test ($N_{\rm tests}$ times in total).

\paragraph*{Resource metrics.}
To compare the methods across different fault-tolerant hardware regimes, Section~\ref{sec:applications} evaluates four metrics per GSEE run: total logical qubits, the number of circuits, the Toffoli count of the longest single circuit (governing coherent depth), and the total Toffoli count, with the additional cost of state preparation included throughout.

\subsection{Method-specific error budgets and resource optimization}
\label{sec:method_optimization}

\subsubsection{Qubitization (BLISS--$\mathbb{C}$-XDF)}
\label{sec:qubitization_error_compilation}

For $\mathbb{C}$-XDF qubitization, all systematic and readout errors are bounded linearly:
\begin{equation}
    \eps_{\rm QPE} + \eps_{\mathbb{C}\rm -XDF} + \eps_{\rm QROM} \le \eps_{\rm target}~,
    \label{eq:xdf_qpe_budget}
\end{equation}
where $\eps_{\mathbb{C}\rm -XDF}$ is the ground-state energy error introduced by truncating the outer supermatrix eigenvalues $\delta_{\rm rank}$ (cf. Eq.~\eqref{eq:cholesky_like_df}) and inner Hermitian leaf eigenvalues $\delta_{\rm leaf}$ (cf. Eq.~\eqref{eq:second_spectral_factorization}), and $\eps_{\rm QROM}$ bounds the finite-precision errors from loading Givens rotation angles ($\beth$-bit precision) and alias-sampling coefficients ($\aleph$-bit precision).

To minimize the walk-operator cost and one-norm $\lambda$ simultaneously, we replace joint optimization of the BLISS objective $F_{\rho}(\boldsymbol{\eta},\boldsymbol{\nu},\boldsymbol{\delta})$ [Eq.~\eqref{eq:bliss_cost_function}] with a bilevel optimization. At each candidate truncation tolerance $\boldsymbol{\delta} = (\delta_{\rm rank},\delta_{\rm leaf})$, we first optimize the symmetry-shift parameters $(\boldsymbol{\eta}^*(\boldsymbol{\delta}),\boldsymbol{\nu}^*(\boldsymbol{\delta}))$ classically, then estimate $\eps_{\mathbb{C}\rm -XDF}(\boldsymbol{\delta}) = |E - E^{\mathbb{C}\rm -XDF}(\boldsymbol{\delta})|$ using classically tractable proxy energies (DMRG). Retaining only tolerances well below $\eps_{\rm target}$, we assign the remaining budget to $\eps_{\rm QPE}$ and $\eps_{\rm QROM}$ (setting $\beth$ and $\aleph$ via the spinor-adjusted precision bounds of Appendix~\ref{app:qre_details}) and select the operating point that minimizes logical qubits subject to a ceiling $T_{\max}$ on total Toffoli gates.

Because block encoding is typically space-limited, we apply two circuit-level space--time trade-offs to the QRO(A)M subroutines in \cref{fig:select_circuit}:
\begin{enumerate}
    \item \textbf{Givens-angle batching~\cite{Caesura_2025}:} Loading all $N_{\rm so} = 2N$ spinor rotation angles of precision $\beth$ simultaneously requires an $N_{\rm so}\beth$-qubit temporary register. Loading them sequentially in $n_b$ batches shrinks this register to $\ceil{N_{\rm so}/n_b}\beth$ qubits at the cost of $n_b$ QRO(A)M lookups per Givens layer.
    \item \textbf{Select--swap QRO(A)M~\cite{Low2018,Berry2019}:} Trading idle workspace qubits and controlled SWAPs against lookup Toffolis across the six data-loading tables in \prep and \select (parameterized by a tuple $\boldsymbol{k}$; Appendix~\ref{app:qre_details}).
\end{enumerate}
Together, bilevel BLISS--$\mathbb{C}$-XDF, batching, and select--swap optimization allow continuous navigation of the qubit--Toffoli Pareto frontier without altering the asymptotic $\mathcal{O}(N_{\rm so}\lambda/\eps_{\rm QPE})$ scaling (Appendix~\ref{app:qre_details}).

\subsubsection{Randomized evolution with Pauli strings (BLISS--OO)}
\label{sec:Pauli_error_compilation}

In the Pauli representation, no integral factorization error is incurred, and RPE allows the deterministic Trotter bias $\eps_{\rm Trot}$ and statistical phase-estimation error $\eps_{\rm QPE}$ to combine in quadrature:
\begin{equation}
    \eps_{\rm Trot}^2 + \eps_{\rm QPE}^2 = \eps_{\rm target}^2~,
    \qquad
    x := \frac{\eps_{\rm Trot}}{\eps_{\rm target}} \in (0, 1)~.
    \label{eq:pauli_error_budget}
\end{equation}
After reducing the Pauli one-norm $\lambda_P$ via BLISS-Pauli and orbital optimization (Section~\ref{sec:bliss_x2c_hamiltonian}), the optimization for partial randomization searches over three coupled parameters: the error fraction $x$, the deterministic cutoff $L_D \ll L$ partitioning the sorted Pauli strings into the deterministic arm and the randomized arm $\hat{H}_R$ (one-norm $\lambda_R$), and the number of bits $n_{\max}$ kept in the full-step deterministic angles. Fully randomized evolution has no Trotter bias, so the entire budget is assigned to $\eps_{\rm QPE}$.

For the symmetric second-order product formula of Section~\ref{sec:partial_randomization_Pauli}, the leading ground-state energy bias scales quadratically with timestep $\delta$,
\begin{equation}
    \epsilon_\text{Trot} = \big|E_0(\delta)-E_0\big| \mathrel{\le} C_{\rm gs}\delta^2 + \mathcal{O}(\delta^4)~,
    \label{eq:pauli_ground_state_bias}
\end{equation}
and we set $\delta = \sqrt{x\eps_{\rm target}/C_{\rm gs}}$ once $C_{\rm gs}$ is estimated classically (Appendix~\ref{sec:u2_pauli_resources}). The randomized arm $\hat{H}_R$ is evolved with RTE (Section~\ref{sec:partial_randomization_Pauli}) using a single leading-order rotation angle $\phi = \pi/2^{J_R}$. Because RTE produces unbiased energy estimates with predictable signal attenuation $A_m$ at each evolution time $t_m = 2^m \delta$, the number of Hadamard tests per round scales as $\mathcal{O}(1/A_m^2)$ and is tuned to meet the target RMS error (Appendix~\ref{sec:u2_pauli_resources}). For fully randomized evolution, qDRIFT is applied over the full expansion $\lambda_P$ at the same evolution times, with the number of Hadamard tests per round set using a signal model that also includes the phase bias (Appendix~\ref{sec:u2_pauli_resources}).

To minimize both gate and qubit overhead, deterministic angles are expanded in binary bit planes and commuting, independent Pauli strings sharing a bit position are executed jointly via Hamming-weight phasing~\cite{Gunther2026}. Crucially, instead of allocating a separate phase-gradient catalyst register for each active bit plane, we apply shifted additions~\cite{Sanders2020} into a single shared $J$-qubit catalyst state $\ket{G_J}$ (Appendix~\ref{app:pauli_circuit_optimizations}). A bit at full-step level $j$ (half-step angle $\theta_j = \pi/2^{j+1}$) adds the shifted Hamming weight $2^{J-j-1}w$ into the top $j+1$ qubits of $\ket{G_J}$ and restores the register after each group, cutting the deterministic catalyst footprint from $\sum_j (j+1)$ qubits down to $J$ qubits. Combined with two $J_R$-qubit catalysts for forward and backward double-sided evolution of $\hat{H}_R$ (Appendix~\ref{app:pauli_circuit_optimizations}), the total logical-qubit count remains compact. Conversely, the total Toffoli count is the sum of all controlled evolutions across both quadratures and rounds plus $N_{\rm tests} T_{\rm state-prep}$, making repeated reference-state preparation the primary Toffoli bottleneck whenever $N_{\rm tests}$ is large.

\subsubsection{$\mathbb{C}$-PRINT (BLISS--$\mathbb{C}$-CDF)}
\label{sec:sprint_error_compilation}

$\mathbb{C}$-PRINT combines five error sources in a linear additive budget:
\begin{equation}
    \eps_{\rm QPE} + \eps_{\rm Trot} + \eps_{\rm QROM} + \eps_{\rm qD} + \eps_{\rm syn} = \eps_{\rm target}~,
    \label{eq:sprint_error_budget}
\end{equation}
accounting respectively for IPEA readout, near-integrable Trotterization, QROM phase-loading precision, qDRIFT simulation of the retained CDF residual, and rotation synthesis of the Givens networks. To control factorization error from the rank-$L$ BLISS--$\mathbb{C}$-CDF approximation, we restore all residual two-body tensor entries satisfying $\lvert R_{pqrs}\rvert \ge \Delta$ as Pauli strings in group~$C$ (Section~\ref{sec:mr_cdf_sprint}). The screening threshold $\Delta$ is chosen so that the ground-state truncation error $\eps_{\mathbb{C}\rm -CDF}(\Delta)$ is negligible compared to $\eps_{\rm target}$, while the qDRIFT Toffoli cost of evolving the retained residual remains sub-leading (Appendix~\ref{sec:u2_sprint_resources}).

Rather than relying on loose spectral-norm commutator bounds, we extract the ground-state Trotter error directly from the third- and fifth-order Baker--Campbell--Hausdorff (BCH) expansion of the processed fourth-order near-integrable formula of Section~\ref{sec:mr_cdf_sprint}. Following Ref.~\cite{Maxwell_2026}, we importance-sample the leading $K$ nested commutators in a grouped Hall basis, evaluate their expectation values in the DMRG ground state $\ket{\Psi_0}$, and average over randomized fragment permutations to capture statistical commutator cancellation (see Appendix \ref{app:trotter_error_optimizations} and Appendix~\ref{app:qre_details} for more details). This yields effective quadratic and quartic error coefficients $C_{2,\rm eff}$ and $C_{4,\rm eff}$ governing the ground-state energy error,
\begin{equation}
    \eps_{\rm Trot} = C_{2,\rm eff}\tau_{\rm QRE}^2 + C_{4,\rm eff}\tau_{\rm QRE}^4~,
    \label{eq:sprint_effective_error}
\end{equation}
which is solved directly for the production Trotter timestep $\tau_{\rm QRE}$ for any allocated $\eps_{\rm Trot}$.

\jn{rounds}Given $\tau_{\rm QRE}$ and $\eps_{\rm QPE}$, each IPEA round $j \in \{1,\ldots,m\}$ requires $\nu_j$ composite Trotter segments, reduced by double-phase compilation (Appendix~\ref{app:trotter_qrom_optimizations}) to $r_{\rm phys} = \sum_{j=1}^{m} \ceil{\nu_j / 2}$ physical composite steps across the full IPEA run. The residual Pauli strings in group~$C$ are pre-sampled classically according to the channel-error budget $\eps_{\rm qD}$. Loading the Givens rotation for $\mathbb{C}$-CDF and the qDRIFT rotations gates with the QROM sampler costs $b$ Toffolis, where the shared bit precision $b$ is chosen as the smallest integer satisfying both the $\eps_{\rm QROM}$ and $\eps_{\rm syn}$ constraints (Appendix~\ref{sec:u2_sprint_resources}). The total Toffoli count for one complete IPEA execution is then
\begin{equation}
    T_{\rm total} = m T_{\rm fixed} + r_{\rm phys} T_{\rm marginal} + T_{\rm qDRIFT} + T_{\rm state-prep}~,
    \label{eq:total_toffoli_count_sprint}
\end{equation}
where $T_{\rm fixed}$ is the per-round boundary Givens and one-body overhead, $T_{\rm marginal}$ is the cost of one physical composite $\mathbb{C}$-CDF Trotter step (fused Givens rotations plus QROM-compiled diagonal blocks), $T_{\rm qDRIFT}$ is the classically sampled residual cost, and $T_{\rm state-prep}$ is paid once. Jointly optimizing the error allocation $(\eps_{\rm QPE},\eps_{\rm Trot},\eps_{\rm QROM},\eps_{\rm qD})$ while keeping $\eps_{\rm syn}$ fixed minimizes $T_{\rm total}$. Because bitwise IPEA uses a single control qubit and QROM phase loading acts sequentially on small qubit blocks of size $n$ (Appendix~\ref{app:trotter_qrom_optimizations}), $\mathbb{C}$-PRINT requires only the $N_{\rm so}$ system qubits, one IPEA ancilla, a $b$-qubit phase-gradient register, and modest QROM workspace, giving the lowest logical-qubit footprint of the methods considered.

\section{Application to the \ce{U2} dimer}
\label{sec:applications}
\label{sec:u2_mol}
\label{sec:u2_qre}

We now apply the Hamiltonian representations of Section~\ref{sec:ham_compression}, the simulation algorithms of Section~\ref{sec:quantum_algos}, and the error-budgeting framework of Section~\ref{sec:gsee} to ground-state energy estimation (GSEE) of the uranium dimer (\ce{U2}) to chemical accuracy ($1.6$~mHa). The \ce{U2} molecule is a prototypical benchmark of strong electron correlation and relativistic heavy-element chemistry, sitting at the center of an active debate over whether its ground state exhibits a quintuple bond~\cite{gagliardi} or a quadruple bond~\cite{Knecht2019}. In particular, Ref.~\cite{Knecht2019} used the X2C Hamiltonian to incorporate spin–orbit coupling nonperturbatively and identified a quadruple bond, but could not perform a CASSCF calculation in the desired 12-electron, 52-spinor active space, $\mathrm{CAS}(12,\,52)$, owing to the steep classical cost of broken spin symmetries ($S^2$, $S_z$) and complex-valued algebra. Under the Jordan–Wigner mapping, however, this same $\mathrm{CAS}(12,\,52)$ benchmark requires only 52 system qubits. We construct the Boettger-screened X2C Hamiltonian at a bond length of $2.55~\text{\AA}$ in the ANO-RCC-VTZP basis~\cite{roos2005actinides} using a modified implementation of \textsc{pyscf}~\cite{pyscf} following benchmarks from \textsc{chronus quantum}~\cite{chronus}. In our quantum algorithms, we do not exploit the spatial symmetries of the dimer (inversion and rotation about the bond axis), since our aim is to develop a framework applicable to general X2C Hamiltonians without assuming any nontrivial molecular point-group symmetry. We also do not constrain our molecular spinors to form Kramers pairs. Enforcing and exploiting time-reversal symmetry could further reduce the resource costs reported here, a possibility we leave for future work. The full electronic-structure, DMRG, and numerical optimization details are deferred to Appendix~\ref{app:qre_details}. Throughout this section, all resource counts correspond to a single phase-estimation run assuming unit ground-state overlap ($p_{\rm true} = 1$) and exclude the $\mathcal{O}(1/p_{\rm true})$ repetition factor required for imperfect trial-state overlap (Section~\ref{sec:qpe_protocols} and Appendix~\ref{app:qre_state_prep}). Furthermore, the $\mathbb{C}$-PRINT, qubitization, and state-preparation resource estimates have been carried out using various modules in version 0.45.1 of the \textsc{pennylane} package \cite{bergholm2018pennylane}. The partial randomization and qDRIFT evolution costs were computed with our own implementation following the cost model of G\"unther et al.~\cite{Gunther2026} (Appendices~\ref{app:pauli_circuit_optimizations} and~\ref{sec:u2_pauli_resources}).

For BLISS--$\mathbb{C}$-XDF qubitization, we examine a sequence of 12-electron active spaces from $N_{\rm so} = 12$ to $52$ spinors using the bilevel tolerance selection of Section~\ref{sec:qubitization_error_compilation} (Appendix~\ref{app:qre_details}). Despite the loss of eight-fold integral symmetry and positivity, both the BLISS-shifted one-norm $\lambda^{\rm BLISS}$ and the retained outer factorization rank $R$ grow smoothly and nearly linearly with active-space size, from $R = 95$ at $N_{\rm so} = 12$ to $R = 284$ at $N_{\rm so} = 52$, confirming the $\mathcal{O}(N)$ rank scaling anticipated in Section~\ref{sec:lcu_mr_df}. At the target $N_{\rm so} = 52$ active space, combining bilevel BLISS--$\mathbb{C}$-XDF with Givens-angle batching and select--swap QRO(A)M optimization (Section~\ref{sec:qroam_optimization}) yields 355 logical qubits and $3.30\times 10^{10}$ Toffoli gates per QPE run (Table~\ref{tab:u2_method_comparison}). Loading the $\chi_{\max}=500$ DMRG reference state once via sequential canonical-MPS preparation~\cite{Fomichev2023} adds $1.23\times 10^{8}$ Toffoli gates ($0.37\%$ of the total). Moreover, the angle-batching parameter provides a smooth space--time tradeoff along the qubit--Toffoli Pareto frontier: relaxing the footprint from 355 to 445 logical qubits cuts the total Toffoli count roughly in half to $1.70\times 10^{10}$, and allowing 805 logical qubits reduces it further to $6.44\times 10^{9}$ (Appendix~\ref{app:qre_details}), though we focus on the lower logical qubit resource estimation comparing to the other methods in this section. 

For randomized Pauli evolution on the $\mathrm{CAS}(12,\,52)$ Hamiltonian (Section~\ref{sec:Pauli_error_compilation}), BLISS-Pauli with orbital optimization reduces the Pauli one-norm before partial randomization then partitions the $4.60\times 10^{6}$ terms into $L_D = 63{,}096$ deterministic Pauli strings and a randomized arm. Sharing a single 17-qubit phase-gradient catalyst across all active deterministic bit planes saves 100 logical qubits relative to separate per-plane catalysts (Appendix~\ref{app:pauli_circuit_optimizations}), bringing the evolution circuit down to 127 logical qubits. The qubit count is therefore set by state preparation, which needs 131 logical qubits (Appendix~\ref{app:qre_state_prep}). Time evolution across the robust phase estimation schedule requires $4.13\times 10^{10}$ Toffoli gates, roughly $2.7\times$ fewer evolution gates than qDRIFT on the same Hamiltonian (Appendix~\ref{sec:u2_pauli_resources}) and only $27\%$ of the $\mathbb{C}$-PRINT evolution cost. Another notable result is its maximum circuit depth: the longest single circuit costs just $5.02\times 10^{8}$ Toffoli gates, including one state preparation. Since each of the 776 Hadamard tests requires a fresh preparation of the orbital-optimized DMRG reference ($1.51\times 10^{8}$ Toffolis per copy), state preparation accounts for $74\%$ of the $1.58\times 10^{11}$ total Toffoli count. Consequently, improvements in state-preparation compilation would translate directly into total Toffoli cost savings.

For fully randomized evolution, we apply qDRIFT to the same Pauli Hamiltonian at the same eleven evolution times (Appendix~\ref{sec:u2_pauli_resources}). Its evolution circuit uses only 93 logical qubits, so preparation of the reference state again determines the qubit count (131). The qDRIFT schedule requires 524 state preparations and $1.10\times10^{11}$ Toffoli gates for evolution, with a longest single circuit of $1.35\times10^{9}$ Toffolis including preparation. Including state preparation gives $1.89\times10^{11}$ Toffoli gates, about $19\%$ more than partial randomization despite the smaller number of preparations.

For $\mathbb{C}$-PRINT (Section~\ref{sec:sprint_error_compilation}), we compress the BLISS-shifted $\mathrm{CAS}(12,\,52)$ tensor into $L = 312$ $\mathbb{C}$-CDF fragments, placing the one-body operator and dominant core in group~$A$ and the remaining 311 cores in group~$B$ to exploit the strong fragment-norm hierarchy (Appendix~\ref{app:qre_details}). Restoring the screened residual tail via classically pre-sampled qDRIFT controls factorization bias while contributing less than $0.1\%$ of the evolution Toffoli count (see Table \ref{tab:u2_sprint_residual_sensitivity} in Appendix \ref{sec:u2_sprint_resources}). With bitwise iterative phase estimation the $\mathbb{C}$-PRINT approach achieves the smallest logical-qubit footprint of all methods at 130 logical qubits, with a total cost of $1.53\times 10^{11}$ Toffoli gates. Since iterative phase estimation loads the DMRG initial state only once, state preparation costs represent just $0.08\%$ to the total. Relative to qubitization, $\mathbb{C}$-PRINT trades a factor of $\sim 4.6$ in total Toffoli count for a $\sim 2.7\times$ reduction in logical qubits. Relative to partial randomization, it uses one fewer logical qubit and achieves a comparable total Toffoli count, though at the cost of a substantially deeper maximum length unitary circuit ($1.53\times 10^{11}$ Toffolis). 

\begin{figure}[t]
\centering
\includegraphics[width=0.65\linewidth]{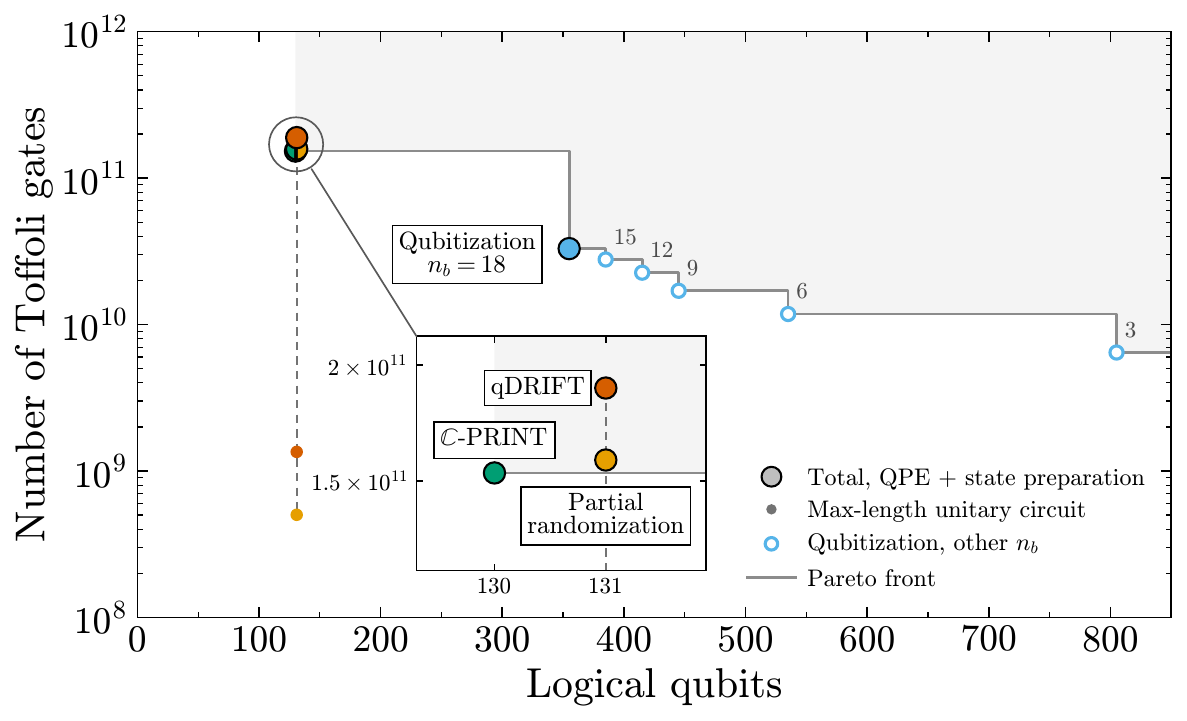}
\captionsetup{
        font=small,
        justification=raggedright,
        singlelinecheck=false
    }
\caption{Logical-qubit and Toffoli counts for ground-state energy estimation of the $N_{\rm so}=52$ \ce{U2} active space with a target accuracy of $1.6$~mHa. The bigger markers give the total Toffoli count of a single QPE run, including state preparation. We compare qubitization with BLISS--$\mathbb{C}$-XDF, $\mathbb{C}$-PRINT with BLISS--$\mathbb{C}$-CDF, and partial randomization and qDRIFT with the BLISS--OO Pauli Hamiltonian. Partial randomization and qDRIFT run phase estimation as many separate Hadamard-test circuits. For these two methods, small markers joined by dashed lines give the Toffoli count of the max-length unitary circuit.  Qubitization and $\mathbb{C}$-PRINT prepare the reference state once and run phase estimation as a single circuit, so their max-length unitary circuit coincides with the total. Open circles show qubitization with other numbers of angle batches $n_b$ (see Table~\ref{tab:u2_n52_batch_resources} in Appendix~\ref{sec:u2_qubitization_resources}). The gray staircase is the Pareto front of the total Toffoli count against logical qubits, taken over all methods and values of $n_b$. Each point in the shaded region needs at least as many qubits and Toffoli gates as a point on the front.}
\label{fig:u2_resource_pareto}
\end{figure}

Taken together, the resource counts summarized in Table~\ref{tab:u2_method_comparison} and plotted in Fig.~\ref{fig:u2_resource_pareto} indicate that ground-state energy estimation of a classically challenging relativistic actinide benchmark is within the regime targeted by near-term fault-tolerant quantum computers. Interestingly, the reduced symmetry of the complex X2C integrals does not significantly inflate the logical qubit count required for simulation. $\mathbb{C}$-PRINT (130 logical qubits), qDRIFT (131 logical qubits), and partial randomization (131 logical qubits) require only about $2.5\times$ the 52 system qubits, and even heavily compressed qubitization fits within 355 logical qubits. Rather than a single universally optimal method, our constructions span complementary hardware constraints: $\mathbb{C}$-PRINT minimizes logical-qubit count; partial randomization minimizes the maximum coherent circuit depth, with a longest circuit ($5.02\times 10^{8}$ Toffolis) roughly $66\times$ shorter than qubitization and more than $300\times$ shorter than $\mathbb{C}$-PRINT; and BLISS--$\mathbb{C}$-XDF qubitization minimizes total gate count. qDRIFT falls in between, with the same 131 logical qubits as partial randomization and a longest circuit over $100\times$ shorter than that of $\mathbb{C}$-PRINT. On a fault-tolerant quantum computer operating at a 1~MHz logical clock rate for Toffoli gates, assuming Clifford gates are free, a single BLISS--$\mathbb{C}$-XDF qubitization run at $3.30\times 10^{10}$ Toffolis would complete in roughly $9.2$ hours. These resource estimates establish that the reduced symmetry of the X2C Hamiltonian can be accommodated with modest fault-tolerant overhead, albeit under the idealized assumption of unit overlap ($p_{\rm true} = 1$). Advancing toward practical end-to-end ground-state energy estimation will require both further algorithmic reductions in total gate cost and dedicated progress on initial state preparation, including lowering state-loading costs and certifying sufficient ground-state overlap~\cite{BerryMPS2025,Li_2025}.

\section{Conclusions}
In this work, we developed three fault-tolerant quantum simulation approaches for the relativistic X2C Hamiltonian, where complex two-electron integrals retain only four-fold symmetry, lose positive semi-definiteness, and introduce spin-orbit coupling non-perturbatively. Each approach pairs a relativistic Hamiltonian representation with a tailored BLISS norm-reduction scheme and also a phase-estimation readout for ground state energy estimation, though the techniques presented can be applied to more general relativistic electron dynamics. For qubitization, we generalized exact double factorization to complex spinors ($\mathbb{C}$-XDF), accommodating negative two-body eigenvalues and spin-mixing orbital rotations with minimal modifications to standard non-relativistic block encodings. For near-integrable Trotter-Suzuki time evolution formulas, we similarly extended compressed double factorization ($\mathbb{C}$-CDF), relaxing core positivity and spin-block structure to enable low-qubit simulation via $\mathbb{C}$-PRINT. In the Pauli representation, we combined BLISS-Pauli with orbital optimization to reduce the Hamiltonian one-norm for fully and partially randomized evolution, and saved 100 logical qubits for \ce{U2} under partial randomization by sharing a single phase-gradient register across all deterministic bit planes. Across all three approaches, accommodating the reduced symmetry and complex structure of the X2C Hamiltonian requires only modest constant-factor quantum circuit overhead at fixed qubit count, whereas broken $S^2$ and $S_z$ symmetries and complex-valued algebra impose substantial computational overhead for classical electronic-structure solvers. However, the Hamiltonian compression generalizations we developed in this work for X2C are not exclusive to quantum computation, and can be used for classical simulation techniques as well.

    Benchmarked on the $\mathrm{CAS}(12,\,52)$ active space of \ce{U2} to chemical accuracy ($1.6$~mHa), no single method dominates every metric in Table~\ref{tab:u2_method_comparison}: BLISS--$\mathbb{C}$-XDF qubitization achieves the lowest total gate count ($3.30\times 10^{10}$ Toffolis on 355 logical qubits, corresponding to roughly $9.2$~hours at a $1$~MHz logical Toffoli clock rate assuming free Clifford gates); $\mathbb{C}$-PRINT minimizes the logical footprint (130 logical qubits); and partial randomization achieves by far the shallowest coherent circuits, with a max-length unitary circuit ($5.02\times 10^{8}$ Toffolis, including state preparation) roughly $66\times$ shorter than qubitization and more than $300\times$ shorter than $\mathbb{C}$-PRINT. Although our benchmark evaluates a fixed-spinor CASCI problem rather than full CASSCF~\cite{Knecht2019} optimization, computing the relativistic $\mathrm{CAS}(12,\,52)$ ground-state energy remains demanding for state-of-the-art classical methods \cite{Shayit2025}. This makes it a compelling, strongly correlated benchmark in heavy-element chemistry for fault tolerant quantum computing, while larger active spaces are natural targets for investigating a possible quantum advantage.

Looking toward end-to-end ground-state energy estimation, several clear opportunities exist to reduce resources further. Since our resource estimates assume unit ground-state overlap, certifying and maximizing trial-state overlap for strongly correlated actinide wavefunctions remains an important next step. For partial randomization and qDRIFT, where repeated reference-state preparation accounts for $74\%$ and $42\%$ of the total Toffoli count, respectively, faster state-preparation methods~\cite{BerryMPS2025,Li_2025} would yield immediate improvements. The Trotter error coefficient we use for partial randomization is conservative, as it adds the magnitudes of two contributions that have opposite signs for \ce{U2} (Appendix~\ref{sec:u2_pauli_resources}). Improving this estimate could also reduce resource estimates, and is left to future work.

Further algorithmic reductions are also within reach across the factorized representations: extending the GRADE factorization~\cite{casaressprint2026} to relativistic spinors could substantially lower $\mathbb{C}$-PRINT gate counts, while qubitization could benefit from relativistic generalizations of tensor hypercontraction~\cite{LeeTHC2021}.

Finally, although our \ce{U2} benchmark approximates two-electron spin-orbit effects through Boettger screening in the one-electron sector, our $\mathbb{C}$-XDF and $\mathbb{C}$-CDF constructions directly accommodate arbitrary four-fold symmetric complex two-body tensors. Since four-component no-pair Dirac-Coulomb and Dirac-Coulomb-Breit Hamiltonians share this same $2N$-spinor, four-fold symmetric structure once their integrals are constructed classically, our simulation frameworks apply directly to explicit two-electron spin-orbit terms as well as four-component no-pair models without requiring additional system qubits or structural circuit changes. Quantifying how these more physically accurate two-electron contributions affect factorization ranks, one-norms, and overall gate counts remains an important direction for future work. Extending these ground-state simulation primitives to compare competing low-lying electronic states and map potential-energy surfaces could open a direct route to resolving open actinide-bonding questions such as those in \ce{U2}, while also enabling fault-tolerant quantum simulation studies of other spin-orbit driven phenomena, including magnetic anisotropy in $f$-element single-molecule magnets~\cite{rinehart2011exploiting}. Altogether, our results show that nonperturbative relativistic effects can be built into fault-tolerant quantum chemistry algorithms with modest overhead, positioning heavy-element electronic structure as a compelling target for early fault-tolerant quantum computers.

\begin{acknowledgments}
We thank Ping Yang, Stephan Eidenbenz, Travis Jones, William Maxwell, Ignacio Loaiza, Soran Jahangiri, and Juan Miguel Arrazola for many helpful discussions.
C.C.S.\ acknowledges support from the 2026 Quantum Computing Summer School at Los Alamos National Laboratory (LANL).
J.G.\ was supported by LANL's Laboratory Directed Research and Development (LDRD) program under Project No.~20270254ER.
This research used resources provided by the Los Alamos National Laboratory Institutional Computing Program.
This research used resources of the National Energy Research Scientific Computing Center (NERSC), a Department of Energy User Facility (project m4383-2026).
Los Alamos National Laboratory is operated by Triad National Security, LLC, for the National Nuclear Security Administration of the U.S. Department of Energy under Contract No.~89233218CNA000001.
\end{acknowledgments}

\section*{AI Use Disclosure}

We used ChatGPT (Sol 5.6, Astra 6.2, and 6.3), Claude Opus 5.5, and Gemini Carbon4 to help draft and revise the manuscript text, write code for figures and circuit diagrams, and verify proofs in the appendix. The authors take full responsibility for the content of this article.
% REVTeX puts the only citation of this work in a bibliography footnote.
\nocite{Ivanov:2024ufe}
\bibliography{bib}
\onecolumngrid
\clearpage
\appendix
\section{Computing \texorpdfstring{$L$}{L} and \texorpdfstring{$\lambda$}{lambda} in the Pauli basis}
\label{app:L-count}
\subsection{Growth of \texorpdfstring{$L$}{L} in X2C}
After compiling the second-quantized form of the molecular Hamiltonian into Pauli strings $H = \sum_{P\in \mathcal P} h_P P$, the number of strings $L$ and the absolute sum of their coefficients $\lambda = \sum_P |h_P|$ drive the resource cost of quantum simulation for randomized methods in the Pauli representation. Note that this Pauli basis is not quite the Pauli group since we do not include complex phases $\pm i$ and $-1$ in the basis. Signs are carried by the real coefficients $h_P$, whereas Ref.~\cite{Campbell2019} assumes the coefficients are positive. It is natural that $L$ will increase when comparing the resource estimations for a spin-mixing X2C calculation versus a non-relativistic RHF, UHF or GHF calculation: whereas the non-relativistic, one-electron Hamiltonian $h_{pq}$ can be expanded in a spin-blocked representation in the atomic-orbital basis as $h_\text{NR} = I_\text{spin} \otimes h_\text{spatial}$, the corresponding X2C one-electron term has a spin-scattered form
\begin{align}
    h^{X2C} = I \otimes h_0 + \sum_i \sigma_i \otimes h_i.
\end{align}
The two-electron operator $g$ remains the instantaneous Coulomb interaction in one-electron X2C; however, its representation $g_{pqrs}$ depends on the X2C molecular orbitals, which change due to spin-orbit coupling.

\subsubsection{X2C bound}
The Jordan-Wigner transformation maps the fermionic operators in Eq.~\eqref{eq:x2c_ham} by
\begin{align*}
\hat a_p \to \frac12 \vec Z (X+iY)_p := \frac12 Z_0\otimes...\otimes Z_{p-1}\otimes (X+iY)_p
\end{align*}
For $p < q$, there are two distinct hermitian bilinears with two Pauli strings each:
\begin{align*}
    A_{pq} &:= \hat a_p^\dagger \hat a_q - \hat a_p\hat a_q^\dagger = \frac12( X_p\vec Z X_q + Y_p \vec Z Y_q)\\
    B_{pq} &:= i(\hat a_p^\dagger \hat a_q + \hat a_p\hat a_q^\dagger) =\frac12(Y_p\vec Z X_q - X_p \vec Z Y_q).
\end{align*}
Let $h_{pq} = u_{pq} + i v_{pq}$, where the indices count the spinors from $1$ to $2N$, the size of the active space we consider. Then we see that since the X2C one-electron term is hermitian but not real, it furnishes all four strings for all $p < q$:
\begin{align}
    \sum_{p\not=q} h_{pq} \hat a_p^\dagger \hat a_q &= \sum_{p<q} h_{pq} \hat a_p^\dagger \hat a_q - h_{pq}^*\hat a_p\hat a_q^\dagger = \sum_{p<q} u_{pq} A_{pq} + v_{pq} B_{pq} \label{eq:h1_decomp}
\end{align}

When $p=q$, we instead get $\hat a_p^\dagger \hat a_p = \hat n_p = \frac12 (I - Z)_p$. We discard the identity string, and so find that the one-electron term contributes $4\binom{2N}{2} + 2N$ Pauli strings generically.

For the two-electron term, we split $g_{pqrs} = u_{pqrs} + iv_{pqrs}$. The complex two-electron integrals have a well known four-fold symmetry. The swap symmetry $g_{pqrs} = g_{rspq}$ means we can build $u$ and $v$ out of products of $A$ and $B$, and the conjugation symmetry $g_{pqrs} = g_{qpsr}^*$ means we contract $u_{pqrs}$ with $A_{pq}A_{rs} - B_{pq}B_{rs}$, and $v_{pqrs}$ with $A_{pq}B_{rs} + B_{pq}A_{rs}$ (when none of the indices collide). Although we have not fixed an ordering, one can see that a different ordering does not produce more distinct Pauli strings, thus the terms where none of the indices are equal furnish $16 \binom{2N}{4}$ strings.

Because we have two annihilation and two creation operators next to each other in Eq.~\eqref{eq:x2c_ham}, the terms where $p = r$ or $q = s$ vanish. Thus the only terms with nonvanishing collisions look like $g_{pqss} \hat a_p^\dagger \hat a_q \hat n_s$ and $g_{ppss} \hat n_p \hat n_s$ where $p\not=q\not=s$. The terms like $g_{pqss} \hat a_p^\dagger \hat a_q \hat n_s$ furnish $4\binom{2N}{2}(2N-2)$ Pauli strings which look like the $4\binom{2N}{2}$ terms from the one-electron Hamiltonian but with $Z_s$ toggled. The terms like $g_{ppss} \hat n_p \hat n_s$ furnish $\binom{2N}{2}$ $Z_p Z_s$ terms. With these counting arguments we recover Eq.~\eqref{eq:x2c-L-count}:
\begin{align*}
    L \leq 16 \binom{2N}{4} + (8N-3)\binom{2N}{2} + 2N.
\end{align*}

\subsubsection{GHF bound}
Here we consider a system where the spinors mix the two spin components and so still cannot be factored into separate spatial and spin wavefunctions, however the Hamiltonian is non-relativistic. The one- and two-electron integrals can be computed using a generalized Hartree-Fock (GHF) calculation. The increased symmetry caused by having real orbitals reduces $L$. 

For the one-body term, since $h_{pq}$ is real, we only get the $u_{pq}A_{pq}$ Pauli strings. Since $u_{pq}$ only contributes two strings for $p<q$ and one string for $p = q$ we get a total of $2\binom{2N}{2} + 2N$.

Things are more interesting for the two-electron term: When no indices collide, not only do the terms contracted to $v_{pqrs}$ vanish (since $v_{pqrs} = 0$), but the additional symmetry generated by $g_{pqrs} = g_{qprs}$ also eliminates the $B_{pq}B_{rs}$ terms contracted with $u_{pqrs}$ (since $B_{pq}$ is antisymmetric). However, here we need to be a bit more careful about ordering: when $p < q < r < s$ (and all other orderings related by the eightfold symmetry), the product $A_{pq}A_{rs}$ factors nicely into the four Pauli strings $(X_p\vec Z X_q + Y_p \vec Z Y_q)(X_r \vec Z X_s + Y_r \vec Z Y_s)$. However for $p < r < q < s$ (and related orderings) we can reach the additional two Pauli strings $X_p\vec Z Y_q Y_r \vec Z X_s$ and $Y_p \vec Z X_q X_r \vec Z Y_s$. Thus these terms furnish $6\binom{2N}{4}$ strings. The story is the same when indices collide, handing us $2\binom{2N}{2}(2N-2)$ Pauli strings for terms like $g_{pqss} \hat a_p^\dagger \hat a_q \hat n_s$ and $\binom{2N}{2}$ for terms like $g_{ppss}\hat n_p \hat n_s$. Thus we find
\begin{align*}
    L \leq 6\binom{2N}{4} + (4N-1)\binom{2N}{2} + 2N
\end{align*}

\subsubsection{RHF and UHF bound}
For non-relativistic Hamiltonians it is common to use restricted or unrestricted Hartree-Fock (RHF or UHF) orbitals, so that each spinor factors into separate spatial and spin wavefunctions. Each orbital index now runs over $N$ spatial orbitals rather than $2N$ spinors, and the spin is accounted for separately. The counting below only uses that the integrals are real and spin-conserving, so it works the same for both RHF and UHF.

For the one-body term, we only choose over $N$ orbitals rather than $2N$. The spins of the orbitals must agree and there are two choices, so it contributes $2\times 2\binom{N}{2} + 2N$.

For the two-body term where all indices are distinct, when all the spins align we recover the same $6$ Pauli strings as before, so this contributes $12 \binom{N}{4}$. When just two pairs of spins align, we only get $A_{pq}A_{rs}$ type contributions for four strings, so this type contributes $4 \binom{N}{2}\times \binom{N}{2}$ strings. When just two indices collide, the $g_{pqss} \hat a_{p\sigma}^\dagger \hat a_{q\sigma} \hat n_{s\tau}$ terms contribute $2\binom{N}{2} \times 2(2N-2)$ strings by the same toggling argument as before. When all four indices have collisions, we get the same $\binom{2N}{2}$ count. This recovers Eq.~\eqref{eq:non-relativistic-L-count}:
\begin{align*}
        L \leq 12 \binom{N}{4} + 4\binom{N}{2}^2 + 4(2N-1)\binom{N}{2} + \binom{2N}{2} + 2N
\end{align*}

\subsection{Explicit form of $\lambda$ in terms of molecular integrals}
\label{app:explicit-lambda}
In order to efficiently perform BLISS and orbital optimization, it is desirable to have an exact equation for $\lambda$ in terms of the molecular integral tensors $h$ and $g$. Thus we need to compute what Pauli strings and coefficients emerge from the molecular Hamiltonian after the Jordan-Wigner transformation, taking into account cancellations that may occur. We first factor the Hamiltonian by operator content:
\begin{align}\nonumber
    \sum_{p,q} h_{pq} \hat a_p^\dagger \hat a_q &= \sum_p h_{pp} \hat n_p + \sum_{pq|\not=} h_{pq} \hat a_p^\dagger \hat a_q\\
    \sum_{p,q,r,s} g_{pqrs} \hat a_p^\dagger \hat a_r^\dagger \hat a_s \hat a_q &= \sum_{pr|\not=} (g_{pprr} - g_{prrp}) \hat n_p \hat n_r + 2\sum_{pqr|\not=} (g_{pqrr} - g_{prrq}) \hat a_p^\dagger \hat a_q \hat n_r +\sum_{pqrs|\not=} g_{pqrs}\hat a_p^\dagger \hat a_q \hat a_r^\dagger \hat a_s \label{eq:C2}
\end{align}
where the $\not=$ subscript indicates none of the indices are equal. Excluding the term proportional to the identity $\hat I$ and the last term of Eq.~\eqref{eq:C2} composed of $\hat a_p^\dagger \hat a_q \hat a_r^\dagger \hat a_s$, we can use the identity in Eq.~\eqref{eq:h1_decomp} and the identity $\hat n_p = \frac12(I - Z_p)$ to uniquely specify the Pauli strings in terms of $A_{pq}, B_{pq}$, and $Z_p$:
\begin{align*} \begin{split}
    H &\supset -\frac12\sum_p\left[h_{pp} + \frac12 \sum_r(g_{pprr} - g_{prrp})\right] Z_p + \frac14\sum_{p < r}(g_{pprr} - g_{prrp})Z_pZ_r\\
    &+\sum_{p<q}\left\{\real\left[h_{pq} + \frac12 \sum_r (g_{pqrr} - g_{prrq})\right] A_{pq} + \imag\left[h_{pq} + \frac12 \sum_r (g_{pqrr} - g_{prrq})\right] B_{pq}\right\}\\
    &-\frac12\sum_{p<q}\sum_{r\not=p,q}\bigg[\real(g_{pqrr} - g_{prrq}) A_{pq} + \imag(g_{pqrr} - g_{prrq}) B_{pq}\bigg] Z_r \end{split}
\end{align*}
Because of the ordering and factoring of terms, we are assured that each product of $A_{pq},B_{pq}$ and $Z_r$ contributes a distinct Pauli string. Let $\lambda_{pqr}$ be the contribution to $\lambda$ from these terms (i.e. not the last term of Eq.~\eqref{eq:C2}), and let 
\begin{align*}
    g_{pqr}' := \frac12 (g_{pqrr} - g_{prrq}) \quad \text{and} \quad h_{pq}' := h_{pq} + \sum_r g_{pqr}'
\end{align*}
Then
\begin{align}
    \lambda_{pqr} = \frac12 \sum_p |h_{pp}'| + \frac12 \sum_{p<r}|g_{ppr}'| + \sum_{p<q}\left\{|\real(h_{pq}')| + |\imag(h_{pq}')| + \sum_{r\not=p,q} |\real(g_{pqr}')| + |\imag(g_{pqr}')|\right\} \label{eq:lambda-pqr}
\end{align}
For the last term, it is useful to formulate the molecular Hamiltonian in terms of Majorana operators
\begin{align*}
    \gamma^0_p = \hat a_p + \hat a_p^\dagger, \quad \gamma^1_p = -i(\hat a_p - \hat a_p^\dagger)\\
    \{\gamma^i_p,\gamma^j_q\} = 2\delta_{ij}\delta_{pq}, \quad \left(\gamma^i_p\right)^\dagger = \gamma^i_p
\end{align*}
since they define unique Pauli strings:
\begin{align*}
    \gamma^0_p \to \vec Z X_p, \quad \gamma^1_p \to \vec Z Y_p
\end{align*}
Likewise we can rewrite the operators $A_{pq}$ and $B_{pq}$ as
\begin{align*}
    A_{pq} = \frac i2\left(\gamma_p^0\gamma_q^1 -\gamma_p^1\gamma_q^0\right), \quad B_{pq} = \frac i2\left(\gamma_p^0\gamma_q^0 + \gamma_p^1\gamma_q^1\right)
\end{align*}
We will define the multi-index gamma tensor $\Gamma^{\pm ijkl}_{pqrs}:= \gamma^i_p\gamma^j_q\gamma^k_r\gamma^l_s \pm\gamma^{(1-i)}_p\gamma^{(1-j)}_q\gamma^{(1-k)}_r\gamma^{(1-l)}_s$. Let $g_{pqrs} = u_{pqrs} + iv_{pqrs}$ and recall the symmetry $g_{pqrs} = g_{qpsr}^* = g_{rspq} = g_{srqp}^*$. Then the last contribution to $\lambda$ comes from
\begin{align}\nonumber 
    \sum_{\not=} g_{pqrs} \hat a_p^\dagger \hat a_q \hat a_r^\dagger \hat a_s &= \left(\sum_{p<q\wedge r<s} + \sum_{q<p\wedge r<s} + \sum_{p<q\wedge s<r} + \sum_{q<p\wedge s<r} \right)g_{pqrs} \hat a_p^\dagger \hat a_q \hat a_r^\dagger \hat a_s\\ \nonumber
    &= \sum_{p<q \wedge r <s} g_{pqrs} \hat a_p^\dagger \hat a_q \hat a_r^\dagger \hat a_s - g_{qprs} \hat a_p\hat a_q^\dagger \hat a_r^\dagger \hat a_s - g_{pqsr} \hat a_p^\dagger \hat a_q \hat a_r \hat a_s^\dagger + g_{qpsr}\hat a_p\hat a_q^\dagger \hat a_r\hat a_s^\dagger\\ \nonumber
    \begin{split}
    &= \frac12\sum_{p<q\wedge r<s} u_{pqrs}(A_{pq}A_{rs} - B_{pq}B_{rs}) + u_{qprs}(A_{pq}A_{rs} + B_{pq}B_{rs})\\
    &\hspace{4em}\; + v_{pqrs}(A_{pq}B_{rs} + B_{pq}A_{rs}) + v_{qprs}(A_{pq}B_{rs} - B_{pq}A_{rs})
    \end{split}\\ \nonumber
    \begin{split}&= \left(\sum_{p<q<r<s} + \sum_{p<r<q<s} + \sum_{p<r<s<q}\right)(u_{pqrs} + u_{qprs})A_{pq}A_{rs} - (u_{pqrs} - u_{qprs})B_{pq}B_{rs}\\
    &\hspace{13.3em}+(v_{pqrs} + v_{qprs})A_{pq}B_{rs} + (v_{pqrs} - v_{qprs}) B_{pq}A_{rs}
    \end{split}\\
    &= -\frac{1}{4}\sum_{p<q<r<s} (u_{qprs}-u_{pqrs}+u_{prqs}-u_{rpqs}+u_{spqr}-u_{psqr})\Gamma^{+0000}_{pqrs} \label{eq:big-start}\\
 &\hspace{5em}+(u_{qprs}-u_{pqrs}-u_{prqs}-u_{rpqs}+u_{spqr}+u_{psqr})
   \Gamma^{+0011}_{pqrs}\\
 &\hspace{5em}+(u_{qprs}+u_{pqrs}+u_{prqs}-u_{rpqs}-u_{spqr}-u_{psqr})\Gamma^{+0101}_{pqrs}\\
 &\hspace{5em}-(u_{qprs}+u_{pqrs}-u_{prqs}-u_{rpqs}-u_{spqr}+u_{psqr})\Gamma^{+0110}_{pqrs}\\
 &\hspace{5em}+(v_{pqrs}-v_{qprs}-v_{prqs}+v_{rpqs}+v_{psqr}+v_{spqr})\Gamma^{-0001}_{pqrs}\\
 &\hspace{5em}-(v_{pqrs}-v_{qprs}+v_{prqs}+v_{rpqs}-v_{psqr}+v_{spqr})\Gamma^{-0010}_{pqrs}\\
 &\hspace{5em}+(v_{pqrs}+v_{qprs}+v_{prqs}-v_{rpqs}-v_{psqr}+v_{spqr})\Gamma^{-0100}_{pqrs}\\
 &\hspace{5em}-(v_{pqrs}+v_{qprs}-v_{prqs}-v_{rpqs}+v_{psqr}+v_{spqr})\Gamma^{-1000}_{pqrs}\label{eq:big-end}
\end{align}
This expression looks complicated but because the ordering is fixed to $p<q<r<s$ and the operators match the ordering, all the Pauli strings are uniquely determined. One might wonder why this expression is so much larger than the non-relativistic form in \cite{Koridon2021}. Observe that in the non-relativistic case, all the terms with $B$ vanish and so things greatly simplify. Back in our case, each $\Gamma$ is a sum of two distinct Pauli strings, and Eq.~\eqref{eq:x2c_ham} has a factor of $\frac12$ in front of the two-electron term, so the $\frac14$ in Eq.~\eqref{eq:big-start} becomes $\frac14\cdot 2\cdot\frac12 = \frac14$. Thus the contribution to the Hamiltonian one-norm is
\begin{align}
    \lambda_{\not=} = \frac14 \sum_{p<q<r<s} \sum_k |C_k[u,v]|\label{eq:lambda-not-equal}
\end{align}
where $C_1...C_8$ are the expressions of $u$ and $v$ from Eq.~\eqref{eq:big-start} to Eq.~\eqref{eq:big-end}. Thus for the relativistic molecular Hamiltonian, $\lambda = \lambda_{pqr} + \lambda_{\not=}$ from Eqs.~\eqref{eq:lambda-pqr},\eqref{eq:lambda-not-equal}.

\section{Exact double factorization ($\mathbb{C}$-XDF) of the X2C Hamiltonian}
\label{app:complex_xdf}
As already discussed in Section~\ref{sec:mr_df}, the complex exact double factorization of the X2C Hamiltonian is enabled by the eigendecomposition of the complex two-body tensor. In doing so we first reshape the rank-four two-body tensor into a rank-two tensor, which we referred to as the supermatrix, by grouping the orbital indices into composite ones. This grouping is not arbitrary but is constrained by the Hermiticity of the resulting tensor, which a unitary eigendecomposition with real eigenvalues requires. However, for the rank-four two-body tensor there are two \textit{a priori} indistinguishable choices of composite indices that lead to Hermitian supermatrices:
\begin{equation}
    \mathcal{G}_{AB} = g_{pqrs}~,\qquad~\text{for}~A=(q,p)~\text{and}~B=(r,s)~,
    \label{eq:canonical_choice}
\end{equation}
which might seem like the most natural way to build the supermatrix. There is, however, a second and less obvious choice:
\begin{equation}
    \widetilde{\mathcal{G}}_{AB} = g_{pqrs}~,\qquad~\text{for}~A=(p,s)~\text{and}~B=(q,r)~,\label{eq:non_canonical_choice}
\end{equation}
where $A$ and $B$ are composite indices. Both supermatrices are Hermitian by virtue of the four-fold symmetry of the two-body tensor. As we show in the claim below, the non-canonical choice given in Eq.~\eqref{eq:non_canonical_choice} more often than not leads to a double-factorization decomposition with a higher internal rank, as well as more amplified one-norms for the two choices.
\begin{claim}
[Rank structure of the ordered pairing]
\label{claim:moderate_rank_pairing}
Suppose that $g_{pqrs}$ admits a
signed-Cholesky decomposition of the form
\begin{equation}
\label{eq:cholesky_like_decomp}
    g_{pqrs}
    =
    \sum_{P=1}^{R}
    S^{(P)}
    \left(V^{(P)}_{qp}\right)^{*}
    V^{(P)}_{rs},
\end{equation}
where $S^{(P)}\in\{+1,-1\}$ accounts for the possible indefiniteness of
the Hermitian pair-index matrix. For the ordered pairing
\begin{equation*}
    A=(q,p),
    \qquad
    B=(r,s),
\end{equation*}
the corresponding matrix has the rank
\begin{equation}
    \operatorname{rank}(\mathcal{G})
    \leq R.
\end{equation}
For the alternative Hermitian pairing
\begin{equation}
    \widetilde A=(p,s),
    \qquad
    \widetilde B=(q,r),
\end{equation}
the same decomposition is realigned into a sum of Kronecker-product
matrices. Consequently,
\begin{equation}
    \operatorname{rank}(\widetilde{\mathcal{G}})
    \leq
    \sum_{P=1}^{R}
    \left[
    \operatorname{rank}\!\left(V^{(P)}\right)
    \right]^{2}.
\end{equation}
Thus, when the matrices $V^{(P)}$ have nontrivial matrix rank, the pairing
$A=(q,p)$ and $B=(r,s)$ may expose a substantially lower
outer factorization rank than the realigned pairing.
\end{claim}

\begin{proof}
For the ordered pairing
\begin{equation*}
    A=(q,p),
    \qquad
    B=(r,s),
\end{equation*}
define
\begin{equation*}
    v^{(P)}_{A}
    =
    \left(V^{(P)}_{pq}\right)^{*}.
\end{equation*}
Equation~\eqref{eq:cholesky_like_decomp} then becomes
\begin{equation*}
    \mathcal{G}_{AB}
    =
    \sum_{P=1}^{R}
    S^{(P)}
    v^{(P)}_{A}
    \left(v^{(P)}_{B}\right)^{*}.
\end{equation*}
Therefore,
\begin{equation*}
    \boldsymbol{{\mathcal{G}}}
    =
    \sum_{P=1}^{R}
    S^{(P)}
    \mathbf{v}^{(P)}
    \mathbf{v}^{(P)\dagger}.
\end{equation*}
Each summand has rank one whenever $\mathbf{v}^{(P)}\neq 0$. It follows
that
\begin{equation*}
    \operatorname{rank}(\boldsymbol{\mathcal{G}})
    \leq R.
\end{equation*}
More precisely, writing
\begin{equation*}
    W=
    \begin{pmatrix}
        \mathbf{v}^{(1)} &
        \cdots &
        \mathbf{v}^{(R)}
    \end{pmatrix},
    \qquad
    S=
    \operatorname{diag}
    \left(
        S^{(1)},\ldots,S^{(R)}
    \right),
\end{equation*}
we have
\begin{equation*}
    \mathcal{G}=WSW^{\dagger}.
\end{equation*}
Since $S$ is nonsingular on the retained factor space,
\begin{equation*}
    \operatorname{rank}(\mathcal{G})
    =
    \operatorname{rank}(W)
    =
    \dim\operatorname{span}
    \left\{
        \mathbf{v}^{(1)},\ldots,\mathbf{v}^{(R)}
    \right\}.
\end{equation*}
Hence $\operatorname{rank}(\mathcal{G})=R$ whenever the retained vectors are
linearly independent.
\\

Now consider the alternative pairing
\begin{equation*}
    \widetilde A=(p,s),
    \qquad
    \widetilde B=(q,r).
\end{equation*}
The corresponding matrix elements are
\begin{equation*}
    \widetilde{\mathcal{G}}_{(p,s),(q,r)}
    =
    \sum_{P=1}^{R}
    S^{(P)}
    \left(V^{(P)}_{pq}\right)^{*}
    V^{(P)}_{rs}.
\end{equation*}
Up to fixed permutations and transpositions of the composite row and
column indices, each term is a Kronecker product of
$V^{(P)*}$ and $V^{(P)T}$. Since permutations and transpositions do not
change matrix rank,
\begin{equation*}
    \operatorname{rank}
    \left(
        \widetilde{\mathcal{G}}^{(P)}
    \right)
    =
    \operatorname{rank}
    \left(
        V^{(P)*}\otimes V^{(P)T}
    \right).
\end{equation*}
Using the multiplicativity of rank under a Kronecker product,
\begin{equation*}
    \operatorname{rank}
    \left(
        \widetilde{\mathcal{G}}^{(P)}
    \right)
    =
    \left[
        \operatorname{rank}
        \left(
            V^{(P)}
        \right)
    \right]^{2}.
\end{equation*}
Finally, subadditivity of matrix rank gives
\begin{equation*}
    \operatorname{rank}(\widetilde{\mathcal{G}})
    \leq
    \sum_{P=1}^{R}
    \left[
        \operatorname{rank}
        \left(
            V^{(P)}
        \right)
    \right]^{2}.
\end{equation*}
The inequality may be strict because different Kronecker-product terms
can have overlapping column spaces or can partially cancel. Therefore the
right-hand side is an upper bound rather than a general equality.
\end{proof}
Although it is not guaranteed, we have checked numerically that the sum of squares of the ranks of the individual vector spaces is often far larger than the size of the vector space formed out of the eigendecomposition. It is in this regard that the canonical choice in Eq.~\eqref{eq:canonical_choice} turns out to be more favourable. The reason is that the two arrangements are not independent of one another. The non-canonical choice in Eq.~\eqref{eq:non_canonical_choice} is the realignment of the canonical one, taken with respect to the splitting of each composite index into its two orbital labels:
$
    \widetilde{\mathcal{G}}_{(pq),(rs)} = \mathcal{G}_{(ps),(rq)} \equiv \left(\mathcal{G}^{\Gamma}\right)_{(pq),(rs)}~,
$
where $\Gamma$ denotes transposition of the second orbital label of the row and column indices alone. Partial transposition commutes with Hermitian conjugation, so $\widetilde{\mathcal{G}}$ is Hermitian whenever $\mathcal{G}$ is, which is the structural reason both arrangements qualify as supermatrices in the first place. It also merely permutes the entries of $g$, and therefore leaves every entry-wise norm untouched. In particular the two arrangements share a Frobenius norm,
$
    \sum_{\gamma} w_{\gamma}^2 = \sum_{\gamma} \widetilde{w}_{\gamma}^{\,2} = \sum_{pqrs}\left|g_{pqrs}\right|^2~,
$
where $w_{\gamma}$ and $\widetilde{w}_{\gamma}$ are the eigenvalues of $\mathcal{G}$ and $\widetilde{\mathcal{G}}$ respectively. The realignment does not preserve the spectrum itself, and the rank comparison above is sensitive to exactly that. Since the sum of squares in the Frobenius norm is fixed, spreading that weight over a larger number of non-zero eigenvalues raises the rank of the supermatrix and, by Cauchy--Schwarz, permits a larger one-norm. The eigenvectors are rearranged along with the eigenvalues, so the internal ranks  of the resulting fragments shift as well. Read directly on the integrals, this reshuffling of rows and columns destroys the sparsity pattern of $g$: blocks that were highly sparse become denser, and minors that previously vanished no longer do. The non-relativistic case is the degenerate end of the same statement, since there the eight-fold symmetry leaves $\mathcal{G}$ invariant under partial transposition and the two arrangements collapse onto one another.
\\

We now move on to deriving the signed-Cholesky decomposition. For an eight-fold symmetric, positive semi-definite, non-relativistic two-body tensor the following decomposition is permissible:
\begin{equation}
    g_{pqrs} = \sum_{\ell=1}^{L}\big(\big[V^{(\ell)}\big]^T\big)_{pq}V^{(\ell)}_{rs}
\end{equation}
This often goes by the name of the Cholesky decomposition and is a standard scaling trick in computational quantum chemistry (see Ref.~\cite{Aquilante2011}). It has also been used extensively in the quantum computing literature \cite{Berry2019,LeeTHC2021,McArdle_2020}. However, as noted above, the complex relativistic $g$ is not positive semi-definite and generically carries negative eigenvalues, so the decomposition above cannot be applied. We therefore construct a closely related compressed representation that remains applicable to the X2C Hamiltonian, and state it in the claim below.  
\begin{claim}[Signed-Cholesky decomposition]
Because the pair-index matrix $\mathcal{G}$ is Hermitian, it admits a spectral
decomposition with real eigenvalues. Absorbing the absolute value of each
eigenvalue into its eigenvector gives
\begin{equation}
    \mathcal{G}_{AB}
    =
    \sum_{\alpha=1}^{R}
    \mathcal{S}^{(\alpha)}
    \left(L_{A}^{(\alpha)}\right)^{*}
    L_{B}^{(\alpha)},
    \qquad
    \mathcal{S}^{(\alpha)}
    =
    (-1)^{b_{\alpha}},
    \qquad
    b_{\alpha}\in\{0,1\},
\end{equation}
where $R=\operatorname{rank}(\mathcal{G})$. The sign bit $b_{\alpha}$ records whether
the corresponding eigenvalue is positive or negative.

Upon decomposing each complex one-body factor into its Hermitian real and
imaginary parts, the associated two-electron operator can be written as a
signed sum of squares,
\begin{equation}
    \hat H^{(2)}
    =
    \frac{1}{2}
    \sum_{\alpha=1}^{R}
    \mathcal{S}^{(\alpha)}
    \sum_{j=1}^{2}
    \left(\hat{\boldsymbol{L}}_{j}^{(\alpha)}\right)^2
    -
    \hat H_{\mathrm{corr}}^{(1)}.\label{eq:cholesky_like_signed_decomposition}
\end{equation}
Here $\hat{\boldsymbol{L}}_{1}^{(\alpha)}$ and $\hat{\boldsymbol{L}}_{2}^{(\alpha)}$ are Hermitian
one-body operators obtained from  $L^{(\alpha)}$ and complex conjugate, while
$\hat H_{\mathrm{corr}}^{(1)}$ is the one-body correction generated by
normal ordering, given as:
\begin{equation}
    \hat H_{\mathrm{corr}}^{(1)} = \sum_{pq}\sum_r
\frac{1}{2}\left[g_{prrq}-g_{rrpq}\right]\hat a_p^\dagger
\hat a_q~.
\end{equation}
\label{claim:cholesky_like_signed_decomposition}
\end{claim}
\begin{proof}
    Let us start by rewriting $\mathcal{G}$ as $\mathcal{G}_{AB}$ such that $(\mathcal{G}_{AB})^* = \mathcal{G}_{BA}$.
Its spectral decomposition is
\begin{equation*}
\mathcal{G}_{AB}
=
\sum_\alpha
M_{\alpha A}^{*}
\Sigma^{(\alpha)}
M_{\alpha B}.
\end{equation*}
Defining
\begin{equation*}
L_A^{(\alpha)}
=
M_{\alpha A}
\sqrt{\left|\Sigma^{(\alpha)}\right|},
\qquad
\mathcal S^{(\alpha)}
=
\operatorname{sgn}\!\left(\Sigma^{(\alpha)}\right),
\end{equation*}
gives
\begin{equation*}
\mathcal{G}_{AB}
=
\sum_\alpha
\mathcal S^{(\alpha)}
(L^{(\alpha)\dagger})_A
L_B^{(\alpha)} .
\end{equation*}
Thus the quartic two--electron tensor is reduced to a sum of products of
one--body factors. The associated one--body operator is
\begin{equation*}
\hat{\boldsymbol{L}}^{(\alpha)}
=
\sum_{pq}
L_{pq}^{(\alpha)}
\hat a_p^\dagger \hat a_q .
\end{equation*}
Since $L^{(\alpha)}$ need not be Hermitian, it is decomposed as
\begin{equation*}
L^{(\alpha)}
=
L_1^{(\alpha)}
+
iL_2^{(\alpha)},
\end{equation*}
where
\begin{equation*}
L_j^{(\alpha)}
=
\frac{
L^{(\alpha)}
+
(-1)^{j-1}L^{(\alpha)\dagger}
}{
2i^{j-1}
},
\qquad
L_j^{(\alpha)\dagger}
=
L_j^{(\alpha)},
\qquad
j=1,2 .
\end{equation*}
At the operator level,
\begin{equation*}
\hat{\boldsymbol{L}}^{(\alpha)}
=
\sum_{j=1,2}
i^{j-1}
\hat{\boldsymbol{L}}_j^{(\alpha)},
\qquad
\hat{\boldsymbol{L}}_j^{(\alpha)}
=
\sum_{pq}
(L_j^{(\alpha)})_{pq}
\hat a_p^\dagger \hat a_q .
\end{equation*}
Substitution into
\begin{equation*}
\hat H^{(2)}
=
\frac{1}{4}
\sum_\alpha
\mathcal S^{(\alpha)}
\left[
\hat{\boldsymbol{L}}^{(\alpha)\dagger}
\hat{\boldsymbol{L}}^{(\alpha)}
+
\hat{\boldsymbol{L}}^{(\alpha)}
\hat{\boldsymbol{L}}^{(\alpha)\dagger}
\right].
\end{equation*}
Equivalently, after separating into Hermitian components,
\begin{equation*}
\hat H^{(2)}
=
\frac{1}{2}\sum_\alpha
\mathcal S^{(\alpha)}
\sum_{j=1,2}
\left(
\hat{\boldsymbol{L}}_j^{(\alpha)}
\right)^2
+
\hat H_{\mathrm{corr}}^{(1)},
\end{equation*}
where $\hat H_{\mathrm{corr}}^{(1)}$ is the one--electron contribution
generated by normal ordering.
\\
The contraction follows from the same fermionic anticommutation relation for
both spin-free and spin--orbit tensors,
\begin{equation*}
 \hat a_r^\dagger\hat a_q
=
-
\hat a_q
\hat a_r^\dagger
+
\delta_{qr}.
\end{equation*}
Normal ordering the quartic operator gives a two--body normal-ordered term and a
one--body contraction,
\begin{equation*}
\hat H^{(2)}
=
\frac{1}{2}\left[\sum_{pqrs}
\mathcal{G}_{pqrs}
\hat a_p^\dagger
\hat a_q
\hat a_r^\dagger
\hat a_s
-
\sum_{ps}
\left(
\sum_r
\mathcal{G}_{prrs}
\right)
\hat a_p^\dagger
\hat a_s \right].
\end{equation*}
Therefore the induced one--electron operator is
\begin{equation*}
\hat H_{\mathrm{corr}}^{(1)}
=
\sum_{pq}
C_{pq}[\mathcal{G}]\,
\hat a_p^\dagger
\hat a_q ,
\qquad
C_{pq}[\mathcal{G}]
=
\sum_r
\mathcal{G}_{prrq}.
\end{equation*}
This contraction is common to both the spin-free and spin--orbit decompositions; only
the tensor $K$ changes.
\\
Equivalently, an additional contraction comes from the cross terms in the expansion $(1-\hat \sigma_{z,p})^2$ which leads to terms like
\begin{equation*}
\hat H_{\mathrm{contr}}^{(1)}[\mathcal{G}]
=
\frac{1}{4}
\sum_\alpha
\mathcal S^{(\alpha)}
\sum_{j=1,2}
\left[
\mathcal I_j^{(\alpha)}
\hat{\boldsymbol{L}}_j^{(\alpha)}
+
\hat{\boldsymbol{L}}_j^{(\alpha)}
\mathcal I_j^{(\alpha)}
\right],
\end{equation*}
where
\begin{equation*}
\mathcal I_j^{(\alpha)}
=
\operatorname{Tr}
\left(
\hat{\boldsymbol{L}}_j^{(\alpha)}
\right).
\end{equation*}
which leads to:
\begin{equation*}
\tilde{C}_{pq}[\mathcal{G}] = C_{pq}[\mathcal{G}]-\sum_{r}\mathcal{G}_{rrpq}
\end{equation*}
where as a consequence of loss of spin-diagonalisability, unlike the spatial basis nonrelativistic setting, we do not have a factor of two multiplying the traced two body term.
\end{proof}
A few features of this result are worth highlighting. First, the only structural difference from the non-relativistic case is the sign $\mathcal{S}^{(\alpha)}$, and this costs us nothing on the quantum side. The bits $b_{\alpha}$ are determined classically once and for all, and are absorbed into the state preparation step, so an indefinite $K$ demands no additional circuit architecture beyond the usual LCU machinery. Second, the number of fragments is still $R=\operatorname{rank}(K)$, and allowing negative eigenvalues might increase it by a constant factor but does not inflate it. The genuine relativistic overhead sits instead in the $j=1,2$ sum, since each complex $L^{(\alpha)}$ splits into two Hermitian pieces and we therefore carry $2R$ squares rather than $R$. Furthermore, as we will see the normal-ordering correction $\hat H_{\mathrm{corr}}^{(1)}$ is purely one-body, so it is absorbed into the effective one-body term rather than contributing a fragment of its own.
\subsection{Derivation of LCU decomposition}
Every term in Eq.~\eqref{eq:cholesky_like_signed_decomposition} is the square of a one-body operator, and this is what the rest of our construction rests on. By Thouless's theorem each such square is diagonalized by a single Givens rotation, which is precisely what takes us to the LCU form in our next claim. 
\label{app:MR-DF-LCU}
\begin{claim} The X2C Hamiltonian defined in Eq.~\eqref{eq:x2c_ham} of Section~\ref{sec:theoretical_background} admits the following decomposition into a linear combination of unitaries:
    \begin{equation}
    \hat{H}_{\mathbb{C}-\rm XDF} = \frac{1}{2}
\sum_{p=1}^{2N}(\hat{\boldsymbol{U}}^{(0)})^\dagger
\left(\widetilde{\eps}_{p}
\hat \sigma_{z,p}\right)
\hat{\boldsymbol{U}}^{(0)} +
\sum_{G=\rm SF,SO}\sum_{\alpha=1}^{R^{(G)}}\sum_{j=1,2}\big(\hat{\boldsymbol{U}}_j^{(G,\alpha)}\big)^{\dagger}
\hat{\mathcal{F}}_j^{(G,\alpha)}
\hat{\boldsymbol{U}}_j^{(G,\alpha)}
\end{equation}
where
\begin{equation}
   \hat{\mathcal{F}}_j^{(G,\alpha)} = \frac{1}{8}\mathcal{S}^{(G,\alpha)}\left(
\sum_{p=1}^{\Xi^{(G,\alpha,j)}}
f_{p}^{(G,\alpha,j)}
\hat \sigma_{z,p}
\right)^2~.\label{eq:app_capital_f_eigenvalue}
\end{equation}
Here $\hat{\boldsymbol{U}}^{(\ell)} \in SU(2^{2N})$ for $\ell=\{0,\alpha\}$ are the many-body representations of the unitary Givens rotations that diagonalize the one- and two-body sectors of the many-body Hilbert space. The factor $\mathcal{S}^{(\alpha)}$ has the same meaning as in Claim~\ref{claim:cholesky_like_signed_decomposition}, and the $\hat{\sigma}_{z,p}$ are the $2^{2N}\times 2^{2N}$ encodings of the Pauli-$Z$ matrix for each spinor-orbital $p$. Finally, $\Xi^{(G,\alpha,j)}$ is the internal rank of the corresponding two-electron factor, that is, the number of non-zero eigenvalues $f^{(G,\alpha,j)}_{p}$.
\label{claim:x2c_df_lcu}
\end{claim}
\begin{proof}
Recall that we can decompose the Hamiltonian as follows:
\begin{equation}
    \hat{H} = \hat{H}^{(1)}+\sum_{G=\rm SF,SO}\hat{H}^{(2)}_{G}+\hat{H}^{(1)}_{\rm corr}
\end{equation}
where, as defined in Eq.~\eqref{eq:cholesky_like_signed_decomposition} of Claim~\ref{claim:cholesky_like_signed_decomposition},
\begin{equation*}
    \hat{H}^{(2)}_{G} = \frac{1}{2}
    \sum_{\alpha=1}^{R^{(G)}}
    \mathcal{S}^{(G,\alpha)}
    \sum_{j=1}^{2}
    \left(\hat{\boldsymbol{L}}_{j}^{(G,\alpha)}\right)^2
\end{equation*}
with $G=\rm SF,SO$ as previously defined, and notice that the rank now has a dependence on $G$ as well.
We now define the unified one-electron operator by combining the one-electron X2C Hamiltonian with the contraction correction:
\begin{align*}
\hat H_{\mathrm{eff}}^{(1)} &\equiv \hat{H}^{(1)}+\hat{H}^{(1)}_{\rm corr}\\
&=
\left(\hat{\boldsymbol{U}}^{(0)}\right)^\dagger
\left[
\sum_p
\widetilde{\eps}_p
\hat n_p
\right]
\hat{\boldsymbol{U}}^{(0)}
\end{align*}
where we have diagonalized the effective one-body term $h^{\rm X2C}_{pq}-\frac{1}{2}\sum_r
\left[g_{prrq}-g_{rrpq}\right]$ and used Thouless's theorem to write:
\begin{equation*}
    \hat{\boldsymbol{U}}^{(0)}a_{p}\big(\hat{\boldsymbol{U}}^{(0)}\big)^{\dg} = \sum_{q}a_{q}\big(U^{(0)}_{qp}\big)^{*}~.
\end{equation*}
Further, upon substituting
\begin{equation*}
\hat n_p
=
\frac{1-\hat \sigma_{z,p}}{2}~,
\end{equation*}
this becomes:
\begin{equation}
    \hat H_{\mathrm{eff}}^{(1)}=\frac{1}{2}\sum_{p}\widetilde{\eps}_{p}-\frac{1}{2}\left(\hat{\boldsymbol{U}}^{(0)}\right)^\dagger
\left[
\sum_p
\widetilde{\eps}_p
\hat \sigma_{z,p}
\right]
\hat{\boldsymbol{U}}^{(0)}~,\label{eq:one_body_lcu}
\end{equation}
In writing the claim we absorb the minus sign into the eigenvalues as $\widetilde{\eps}_{p}\mapsto -\widetilde{\eps}_{p}$. We also drop the constant term, which contributes to $E_{\rm core}$; it is not an intrinsic part of the LCU decomposition and only shifts the total energy.
The remaining two-electron signed-Cholesky factors defined in Claim~\ref{claim:cholesky_like_signed_decomposition} are Hermitian, and can therefore be diagonalized as
\begin{equation*}
L_j^{(G,\alpha)}
=
\boldsymbol{U}_j^{(G,\alpha)\dagger}
f^{(G,\alpha,j)}
\boldsymbol{U}_j^{(G,\alpha)} ,
\end{equation*}
so that
\begin{align*}
\hat{L}_j^{(G,\alpha)}
&=
\big(\hat{\boldsymbol{U}}_j^{(G,\alpha)}\big)^{\dagger}
\left[
\sum_p
(f^{(G,\alpha,j)})_p
\hat n_p
\right]
\hat{\boldsymbol{U}}_j^{(G,\alpha)} \\
&= \big(\hat{\boldsymbol{U}}_j^{(G,\alpha)}\big)^{\dagger}
\left[
\sum_p
f_p^{(G,\alpha,j)}
\hat n_p
\right]
\hat{\boldsymbol{U}}_j^{(G,\alpha)}
\end{align*}
Thus each squared factor contributes
\begin{equation*}
\left(
\hat{L}_j^{(G,\alpha)}
\right)^2
=
\frac{1}{4}
\big(\hat{\boldsymbol{U}}_j^{(G,\alpha)}\big)^{\dagger}
\left[
\sum_p
f_{p}^{(G,\alpha,j)}
\left(
1-\hat \sigma_{z,p}
\right)
\right]^2
\hat{\boldsymbol{U}}_j^{(G,\alpha)} .
\end{equation*}
The cross terms between the identity and the Pauli-$Z$ matrices have already been absorbed into $\hat{H}_{\rm corr}$, as discussed in Claim~\ref{claim:cholesky_like_signed_decomposition}. We may therefore drop the identity contribution, which leaves:
\begin{equation}
    \hat{H}^{(2)}_{G} = 
\sum_{\alpha=1}^{R^{(G)}}\sum_{j=1,2}\big(\hat{\boldsymbol{U}}_j^{(G,\alpha)}\big)^{\dagger}
\left[\frac{1}{8}\mathcal{S}^{(G,\alpha)}
\left(\sum_p
f_{p}^{(G,\alpha,j)}
\hat \sigma_{z,p}\right)^2
\right]
\hat{\boldsymbol{U}}_j^{(G,\alpha)} .
\end{equation}
This can then be massaged into the form of the claimed result by combining it with Eq.~\eqref{eq:one_body_lcu} and redefining the square-bracketed term as $\hat{\mathcal{F}}^{(G,\alpha)}_j$.
\end{proof}
The content of Claim~\ref{claim:x2c_df_lcu} is that the X2C Hamiltonian is brought into the standard qubitization format, in which a diagonal polynomial of Pauli-$Z$ matrices is sandwiched between a Givens rotation and its inverse. Every fragment carries this same structure, so a single \select circuit suffices and the fragment label $(G,\alpha,j)$ is simply the index that the rotations are controlled on. Counting them, we are left with one one-body fragment and $2\sum_G R^{(G)}$ two-body fragments. What governs the query complexity of qubitization, however, is not this count but the one-norm of the decomposition, which the claim allows us to read off directly from the eigenvalues $\widetilde{\eps}_{p}$ and $f_{p}^{(G,\alpha,j)}$.
\begin{corollary}As a consequence of Claim~\ref{claim:x2c_df_lcu}, the one-norm of the corresponding LCU decomposition is
\label{coro:mr_df_lambda}
\begin{align}
    \lambda &= \frac{1}{2}
\sum_p
\left|
\widetilde{\eps}_p
\right|
+
\frac{1}{16}\sum_{G=\rm{SF,SO}}
\sum_{j=1,2}\sum_{\alpha=1}^{R}
\left(
\sum_{p=1}^{\Xi^{(G,\alpha,j)}}
\left|
f_{p}^{(G,\alpha,j)}
\right|
\right)^2~.
\end{align}
\begin{proof}
    This follows straightforwardly from the definition of the $L_1$-norm of a Hamiltonian in its LCU representation $\hat{H} = \sum_{i}\alpha_i\hat{U}_i$, namely $\lambda = \sum_{i}|\alpha_i|$. The additional factor of $1/2$ in the two-body expression comes from oblivious amplitude amplification, which allows us to write the two-body term as a second-order Chebyshev polynomial $T_2$ via quantum signal processing. The true two-body Hamiltonian is related to $\hat{T}_2$ as $\frac{2\hat{H}^{(2)}_{G}}{\lambda^{(2)}_{G}}-1$ for each $G$, so quantum signal processing prepares this operator rather than $\frac{\hat{H}^{(2)}_{G}}{\lambda^{(2)}_{G}}$, which halves the one-norm.
\end{proof}
\end{corollary}

\subsection{Block-encoding cost}
Tables \ref{tab:xdf_register_costs} and \ref{tab:xdf_toffoli_costs} summarize the logical-qubit and Toffoli costs of the block encoding presented in \cref{fig:select_circuit}. Among the registers, only $\ket{\psi}$ and $\ket{\rm Rotations}$ grow linearly with $N_{\rm so}=2N$, while the registers that index the factorization grow only logarithmically in $L$, $M$, and $N_{\rm so}$.
The width of $\ket{\rm Rotations}$ is set by the batched angle loading of Section~\ref{sec:qroam_optimization}, which divides the register by $n_b$ but multiplies the number of angle lookups by the same factor.
The select--swap workspaces of the other QRO(A)M lookups reuse the qubits of $\ket{\rm Rotations}$, which is idle outside \select\unskip, so as long as they fit within it, only $k_{\rm rot}$ affects the qubit count.
Apart from the doubled rotation register, the relativistic modifications barely change the width: the sign register adds one qubit, and the spin-selection qubit of the non-relativistic circuit is no longer needed.

\label{app:xdf_block_encoding_cost}
\begin{table}[h!]
\captionsetup{
    font=small,
    justification=raggedright,
    singlelinecheck=false
}
\centering
\caption[Logical-qubit cost of the block-encoding registers]{Logical-qubit cost of the registers in the $\mathbb{C}$-XDF block encoding of \cref{fig:select_circuit}.
Here $N_{\rm so}$ is the number of spinors, $L$ is the number of two-body fragments, $M$ is the total inner rank, and $\Xi^{(\ell)}$ the per fragment inner rank.
The rotation precision $\beth=\mathcal{O}(\log(N_{\rm so}\lambda/\eps_{\rm QROM}))$ is given in Eq.~\eqref{eq:qrom_precision_formulas} of Appendix \ref{sec:u2_qubitization_resources}.
The angle in $\ket{\rm rot}$ has a fixed precision of $b_r$ bits, $n_b$ is the number of angle batches, and $k_{\rm rot}$ is the QRO(A)M parameter of the rotation step.}
\label{tab:xdf_register_costs}
\small
\renewcommand{\arraystretch}{1.15}
\setlength{\tabcolsep}{4pt}
\newcommand*{\regpurpose}[1]{\parbox[t]{0.6\textwidth}{\raggedright\strut#1\strut}}
\begin{tabular}{|c|l|c|}
\hline
Register & Purpose & Logical qubits \\
\hline\hline
$\ket{\text{succ}~\ell}$ & \regpurpose{Flags successful outer \prep} & $1$ \\ \hline
$\ket{\ell}$ & \regpurpose{Outer label: the one-body term ($\ell=0$) or a two-body fragment} & $\mathcal{O}(\log L)$ \\ \hline
$\ket{\ell\neq 0}$ & \regpurpose{Flags the two-body fragments} & $1$ \\ \hline
$\ket{\mathcal{S}^{(\ell)}}$ & \regpurpose{Loads the sign $\mathcal{S}^{(G,\alpha)}$ of the leaf (absent in the non-relativistic case)} & $1$ \\ \hline
$\ket{\Xi^{(\ell)}}$ & \regpurpose{Rank of fragment $\ell$} & $\mathcal{O}(\log N_{\rm so})$ \\ \hline
$\ket{\text{offset}}$ & \regpurpose{Start of fragment $\ell$ in the inner QRO(A)M table} & $\mathcal{O}(\log(M+N_{\rm so}))$ \\ \hline
$\ket{\rm rot}$ & \regpurpose{Rotation angle for the uniform superposition over $p$} & $b_r=\mathcal{O}(1)$ \\ \hline
$\ket{\text{succ}~p}$ & \regpurpose{Flags successful inner \prep} & $1$ \\ \hline
$\ket{p}$ & \regpurpose{Inner label: eigenvalue index within fragment $\ell$} & $\mathcal{O}(\log N_{\rm so})$ \\ \hline
$\ket{\rm Rotations}$ & \regpurpose{Givens angles of one batch, in $k_{\rm rot}$ select--swap copies, loaded for \select} & $\mathcal{O}(k_{\rm rot}N_{\rm so}\beth/n_b)$ \\ \hline
$\ket{\psi}$ & \regpurpose{System register of $N_{\rm so}$ spinors, with no separate spin qubit} & $\mathcal{O}(N_{\rm so})$ \\ \hline
\end{tabular}
\end{table}
The Toffoli cost is instead dominated by the QRO(A)M lookups over the $M+\Xi^{(0)}$ entries of the inner table, and above all by the angle loading in \select\unskip, which is repeated for each of the $n_b$ batches. Of the relativistic modifications, the sign is essentially free: it adds one output bit to the data$_\ell$ lookup and is applied with a Clifford gate.
The larger change is that the Givens rotations act on all $2N$ spinors, which doubles the angle data relative to the non-relativistic circuit.
\begin{table}[ht!]
\captionsetup{
    font=small,
    justification=raggedright,
    singlelinecheck=false
}
\centering
\caption[Leading Toffoli cost of the block-encoding components]{Leading Toffoli cost per walk step of the components of the $\mathbb{C}$-XDF block encoding in \cref{fig:select_circuit}, with $N_{\rm so}$, $L$, $M$, $n_b$, and $\beth$ as in \cref{tab:xdf_register_costs}.
The keep precision of the alias sampling is $\aleph=\mathcal{O}(\log(\lambda/\eps_{\rm QROM}))$, from Eq.~\eqref{eq:qrom_precision_formulas}.
The parameters $k_{\rm prep}$, $k_{\rm off}$, $k_{\rm alias}$, $k_{\rm rot}$, $k_{\rm coef}$, and $k_{\rm keep}$ are the QRO(A)M parameters of the prepare, offset, alias, rotation, coefficient, and keep steps of Section~\ref{sec:qroam_optimization}.
The costs include both applications of the inner \prep and \select in the walk step.
The total Toffoli count multiplies the cost per walk step by the number of walk steps in QPE, which scales as $\mathcal{I}$ in Eq.~\eqref{eq:circuit_depth}.}
\label{tab:xdf_toffoli_costs}
\small
\renewcommand{\arraystretch}{1.15}
\setlength{\tabcolsep}{4pt}
\newcommand*{\costdesc}[1]{\parbox[t]{0.38\textwidth}{\raggedright\strut#1\strut}}
\begin{tabular}{|c|l|c|}
\hline
Component & Description & Leading Toffoli cost \\
\hline\hline
Outer \prep & \costdesc{Alias sampling over the $L+1$ labels: lookup of the alternate label and keep value, inequality test, and controlled swap} & $\mathcal{O}\big(\tfrac{L}{k_{\rm prep}}+k_{\rm prep}(\log L+\aleph)\big)$ \\ \hline
$\text{In}_\ell\rightarrow\text{data}_\ell$ & \costdesc{Lookup of the two-body flag, sign, rank, offset, and rotation angle of fragment $\ell$} & $\mathcal{O}\big(\tfrac{L}{k_{\rm off}}+k_{\rm off}\log(M+N_{\rm so})\big)$ \\ \hline
$\sigma_z$ on $\ket{\mathcal{S}^{(\ell)}}$ & \costdesc{Applies the leaf sign with a Clifford-$Z$} & $0$ \\ \hline
Inner \prep & \costdesc{Uniform superposition over $p$, then alias sampling over the $M+\Xi^{(0)}$ inner entries} & $\mathcal{O}\big(\tfrac{M+N_{\rm so}}{k_{\rm keep}}+k_{\rm keep}(\log N_{\rm so}+\aleph)\big)$ \\ \hline
\select\unskip: angles & \costdesc{Lookup of the $2N$ Givens angles of each $(\ell,p)$ into $\ket{\rm Rotations}$, in $n_b$ batches} & $\mathcal{O}\big(\tfrac{n_b(M+N_{\rm so})}{k_{\rm rot}}+k_{\rm rot}N_{\rm so}\beth\big)$ \\ \hline
\select\unskip: rotations & \costdesc{Givens rotations of the $2N$ spinors into the leaf eigenbasis and back, by phase-gradient addition} & $\mathcal{O}(N_{\rm so}\beth)$ \\ \hline
\textsc{ref} OAA & \costdesc{Reflection about the inner-\prep ancillas, including the CZ} & $\mathcal{O}(\log N_{\rm so}+\aleph)$ \\ \hline
\prep\unskip$^\dagger$ & \costdesc{Measurement-based uncomputation of the outer and inner lookups} & $\mathcal{O}\big(\tfrac{L}{k_{\rm alias}}+\tfrac{M+N_{\rm so}}{k_{\rm coef}}+k_{\rm alias}+k_{\rm coef}\big)$ \\ \hline
\end{tabular}
\end{table}

\section{Compressed double factorization ($\mathbb{C}$-CDF) of the X2C Hamiltonian}
\subsection{Important mathematical results}
We now collect the mathematical results used throughout this work, particularly in Sections~\ref{sec:mr_cdf} and~\ref{sec:mr_cdf_sprint}. The first three, namely the unitary Thouless theorem, the Hadamard lemma, and the Givens rotation identity, are standard in the many-body physics and quantum chemistry literature but may be less familiar to the broader quantum simulation and quantum information community, so we review them here for completeness. We then use them to establish the complex CDF representation of Claim~\ref{claim:CDF-X2C_representation}.
\label{app:cdf_math_results}
\begin{claim}[Unitary Thouless's theorem]
    \label{claim:thouless_theorem}
    Let $U\in U(2N)$ be a single-particle unitary acting on the $2N$ spinor orbitals. Then the many-body unitary $\hat{\boldsymbol{U}}\in SU(2^{2N})$ that implements this rotation on the full Fock space is the exponential of a one-body generator:
   \begin{equation}
        \hat{\boldsymbol{U}} = \exp\left(\frac{1}{2}\sum_{pq}\left([\log U]_{pq}\hat{a}_p^{\dg}\hat{a}_q-[\log{\;U}]^{*}_{pq}\hat{a}_q^{\dg}\hat{a}_p\right) \right)
   \end{equation}
   where $\log U$ is the principal matrix logarithm, which is anti-Hermitian whenever $U$ is unitary. The generator remains quadratic in the creation and annihilation operators, so an exponentially large many-body rotation is fixed entirely by the $2N\times 2N$ single-particle ones.
\end{claim}
\begin{proof}
    The exponential parametrization was established by Thouless in section~2 of Ref.~\cite{Thouless1960}, particularly in Eq.~(2) and the product-to-exponential construction following Eq.~(9). Here, we employ its unitary second-quantized form, which lifts a general one-particle unitary transformation to Fock space and is discussed in Refs.~\cite{RingSchuck1980,BlaizotRipka1986}.
\end{proof}
Having written the many-body unitary as an exponential of single-particle unitaries, to prove the Givens rotation identity in Eq.~\eqref{eq:single_to_many_unitaries} we still need to know how it acts by conjugation on the ladder operators. That is supplied by the Hadamard lemma, which replaces the conjugation by a series of nested commutators with the generator. The lemma is standard (see Chapter 3, Proposition 3.35 of Ref.~\cite{Hall2015}), although the contour-integral route we take to the expansion coefficients, in place of the usual direct differentiation, is not one we have come across in the standard references and therefore we realize it is worth presenting here.
\begin{claim}[Hadamard lemma]
    \label{claim:hadamard_lemma}
    Let $\mathcal{H}$ be a Hilbert space and let $B(\mathcal{H})$ denote the algebra of bounded operators on it, equipped with the usual addition and multiplication. Then for any $\hat{P},\hat{K}\in B(\mathcal{H})$, the conjugation of $\hat{K}$ by $e^{\hat{P}}$ is generated by the repeated action of $\hat{P}$ on $\hat{K}$:
    \begin{equation}
        e^{\hat{P}}\;\hat{K}\;e^{-\hat{P}} = \sum_{n=0}^{\infty}\frac{1}{n!}[\hat{P},\cdots[\hat{P},\hat{K}]\cdots]^{(n)}
    \end{equation}
    where $[\cdot]^{(n)}$ is an $n$-nested commutator defined as:
    \begin{align}
        [\hat{P},\cdots[\hat{P},\hat{K}]\cdots]^{(0)} &= K\nn\\
        [\hat{P},\cdots[\hat{P},\hat{K}]\cdots]^{(1)} &= [\hat{P},\hat{K}]\nn\\
        [\hat{P},\cdots[\hat{P},\hat{K}]\cdots]^{(2)} &= [\hat{P},[\hat{P},\hat{K}]]\nn\\
        [\hat{P},\cdots[\hat{P},\hat{K}]\cdots]^{(3)} &= [\hat{P},[\hat{P},[\hat{P},\hat{K}]]]
    \end{align}
    and so on, with each term following from the previous one by a further commutator with $P$.
\end{claim}
\begin{proof}
    We define the operator-valued holomorphic function $\hat{f}:\mathbb{C}-\to B(\mathcal{H})$ as:
    \begin{equation}
        \hat{f}(z) =  e^{z\hat{P}}\;\hat{K}\;e^{-z\hat{P}}
    \end{equation}
    Since $\hat{f}\in C^{\infty}(\mathbb{C},B(\mathcal{H}))$, its Taylor expansion about the origin gives:
    \begin{equation}
        \hat{f}(z) = \sum_{n=0}^{\infty}\frac{z^n}{n!}\hat{f}^{(n)}(0)\label{eq:laurent_expansion}
    \end{equation}
    The derivatives at the origin then follow from Cauchy's integral formula:
    \begin{align}
        \hat{f}^{(n)}(0) &= \frac{n!}{2\pi i}\oint_{\gamma} dz\;\frac{e^{z\hat{P}}\;\hat{K}\;e^{-z\hat{P}}}{z^{n+1}} \nn\\
        &= -\frac{(n-1)!}{2\pi i}\oint_{\gamma} dz\;e^{z\hat{P}}\;\hat{K}\;e^{-z\hat{P}}\partial_zz^{-n}\nn\\
        &= \frac{(n-1)!}{2\pi i}\oint_{\gamma} dz\;\partial_z\big(e^{z\hat{P}}\;\hat{K}\;e^{-z\hat{P}}\big)z^{-n}\nn\\
        &= \frac{(n-1)!}{2\pi i}\oint_{\gamma} dz\;\big(e^{z\hat{P}}\;[\hat{P},\hat{K}]\;e^{-z\hat{P}}\big)z^{-n}\label{eq:cauchy_by_parts}
    \end{align}
In the third step we used the integration-by-parts identity for contour integrals, $\oint dz\;\hat{v}(z)\partial_{z}\hat{u}(z) = -\oint dz\;(\partial_{z}\hat{v}(z))\hat{u}(z)$, which holds for any operators in $C^{1}(\mathbb{C},B(\mathcal{H}))$. After $r$ steps of repeated integration by parts we get:
    \begin{equation}
        \hat{f}^{(n)}(0) = \frac{(n-r)!}{2\pi i}\oint_{\gamma} dz\;\big(e^{z\hat{P}}\;[P,\cdots[\hat{P},\hat{K}]\cdots]^{(r)}\;e^{-z\hat{P}}\big)z^{-n+r-1}
    \end{equation}
    This can be proven by induction. The base case $r=0$ holds trivially and $r=1$ is Eq.~\eqref{eq:cauchy_by_parts}; assuming the result for $r=k$, the case $r=k+1$ follows from one further round of integration by parts. Finally, after $r=n$ rounds we get:
    \begin{align}
        \hat{f}^{(n)}(0) &= \frac{0!}{2\pi i}\oint_{\gamma} dz\;\frac{e^{z\hat{P}}\;[\hat{P},\cdots[\hat{P},\hat{K}]\cdots]^{(n)}\;e^{-z\hat{P}}}{z}\nn\\
        &= [\hat{P},\cdots[\hat{P},\hat{K}]\cdots]^{(n)}
    \end{align}
    where in the last step we have localized the integral using Cauchy's residue theorem. Plugging this into the Laurent expansion in Eq.~\eqref{eq:laurent_expansion} we get:
    \begin{equation}
        \hat{f}(z) = \sum_{n=0}^{\infty}\frac{z^n}{n!}[\hat{P},\cdots[\hat{P},\hat{K}]\cdots]^{(n)}
    \end{equation}
    and setting $z=1$ gives the desired result.
\end{proof}
Thouless's theorem supplies the generator and the Hadamard lemma supplies the expansion, so we can now put the two together. What makes the combination useful is that nested commutators of $\hat{E}_{pq} = \hat{a}_{p}^{\dg}\hat{a}_{q}$ never leave the single-particle space, so the series collapses from an operator expansion on the $2^{2N}$-dimensional Fock space down to a matrix exponential of size $2N\times 2N$.
\begin{claim}[Givens rotation identity]
    \label{claim:givens_rotation_identity}
    Let $\hat{\boldsymbol{U}}$ be the many-body unitary of Claim~\ref{claim:thouless_theorem} associated with the single-particle rotation $U$. Then conjugating an annihilation operator by $\hat{\boldsymbol{U}}$ returns a linear combination of annihilation operators on the same orbitals:
    \begin{equation}
    \big(\hat{\boldsymbol{U}}\big)^{\dg}\,\hat{a}_{p}\,\hat{\boldsymbol{U}} = \sum_{q}U_{pq}\hat{a}_{q}
    \end{equation}
    which is the relation quoted in Eq.~\eqref{eq:single_to_many_unitaries}; the companion identity for $\hat{a}^{\dg}_{p}$ follows by Hermitian conjugation.
\end{claim}
\begin{proof}
We begin by identifying the generator
    \begin{equation}
        \hat{P} = \frac{1}{2}\sum_{pq}\left([\log U]_{pq}\hat{a}_p^{\dg}\hat{a}_q-[\log{\;U}]^{*}_{pq}\hat{a}_q^{\dg}\hat{a}_p\right)
   \end{equation}
   so that Thouless's theorem reads $\hat{\boldsymbol{U}} = e^{\hat{P}}$. Since $U$ is unitary, $\log{U}$ is anti-Hermitian, and the antisymmetrized bracket above then renders $\hat{P}$ anti-Hermitian as well, so that $\hat{\boldsymbol{U}}^{\dg} = e^{-\hat{P}}$. As a result:
   \begin{equation}
       \big(\hat{\boldsymbol{U}}\big)^{\dg}\,\hat{a}_{p}\,\hat{\boldsymbol{U}} = e^{-\hat{P}}\,\hat{a}_{p}\,e^{\hat{P}}
   \end{equation}
   and the Hadamard lemma turns the right hand side into:
   \begin{equation}
       e^{-\hat{P}}\,\hat{a}_{p}\,e^{\hat{P}} = \sum_{n=0}^{\infty}\frac{(-1)^n}{n!}[\hat{P},\cdots,[\hat{P},\hat{a}_p],\cdots]^{(n)}\label{eq:given_hadamard}
   \end{equation}
   To simplify this, first note that a single commutator is already linear in the annihilation operators,
   \begin{align}
      [\hat{P},\hat{a}_p] &= \frac{1}{2}\sum_{rs}\left([\log{\;U}]_{rs}\delta_{rp}\hat{a}_s-[\log{\;U}]_{rs}^{*}\delta_{sp}\hat{a}_r\right)\nn\\
      &= -\sum_{r}[\log{\;U}]_{pr}\;\hat{a}_r
   \end{align}
   so that commuting once more simply appends another factor of the same matrix,
   \begin{align}
       [\hat{P},[\hat{P},\hat{a}_p]]&= \sum_{r}[\log{\;U}]_{pr}\;[\hat{P},\hat{a}_r] \nn\\
      &= \sum_{rr'}[\log{\;U}]_{pr}[\log{\;U}]^{*}_{r'r}\;\hat{a}_{r'}
   \end{align}
   Induction then gives:
   \begin{equation}
       [\hat{P},\cdots[\hat{P},\hat{a}_p]\cdots]^{(n)}= (-1)^n\left(\prod_{k=0}^{n-1}\sum_{r^{(k)}}[\log{\;U}]_{r^{(k-1)}r^{(k)}}\right)\hat{a}_{r^{(n-1)}}
   \end{equation}
   where $r^{(-1)} = p$ and $r^{(0)} = r$. Plugging this into Eq.~\eqref{eq:given_hadamard} we get:
   \begin{align}
       e^{-\hat{P}}\,\hat{a}_{p}\,e^{\hat{P}} &= \sum_{n=0}^{\infty}\frac{1}{n!}\sum_{r^{(n-1)}}([\log{\;U}])^{n}_{pr^{(n-1)}}\hat{a}_{r^{(n-1)}}\nn\\
       &= \sum_{n=0}^{\infty}\frac{1}{n!}\sum_{r}([\log{\;U}])^{n}_{pr}\hat{a}_{r}\nn\\
       &= \sum_{r}\sum_{n=0}^{\infty}\frac{1}{n!}([\log{\;U}])^{n}_{pr}\hat{a}_{r}\nn\\
       &= \sum_{r}U_{pr}\hat{a}_{r}
   \end{align}
   Here the second step uses the fact that $r^{(n-1)}$ is a dummy label, independent of the order $n$, so that we may simply rename it $r$. In the third step we exchange the two sums, which is permitted because the series converges for bounded operators. The last step then resums the Taylor series of the matrix exponential, using that $\log$ and $\exp$ are inverses on $B(\mathcal{H})$. Rearranging the above equation yields the desired result.
\end{proof}
It is this identity that lets each CDF fragment be pulled apart into a basis rotation, a layer of diagonal phases, and the inverse rotation, which is exactly the circuit structure of~\Cref{fig:x2c_cdf_circuits}.
\\

   Before assembling the Hamiltonian we have to settle on the form of the CDF ansatz itself, and the relativistic setting constrains it in two separate ways. The first is the loss of symmetry. The eight-fold symmetry of the non-relativistic two-body tensor is reduced to the four-fold symmetry of Eq.~\eqref{eq:four_fold_symmetry}, so the pair-index matricization is only Hermitian rather than real symmetric, and its eigenvalues are no longer guaranteed to be non-negative. The second is the way single-particle rotations lift to the many-body space. Claim~\ref{claim:thouless_theorem} gives that lift as the exponential of a one-body anti-Hermitian generator, and Claim~\ref{claim:givens_rotation_identity} shows that conjugating a ladder operator by it brings down the complex conjugate $\left(U_{pq}\right)^{*}$ of the single-particle matrix. Non-relativistically this goes unnoticed, since the rotations are real orthogonal and the conjugate is then nothing but a transpose. Here the rotations are complex elements of $U(2N)$, so the conjugation cannot be hidden in a transpose and has to be carried explicitly by the ansatz. Taken together, the two constraints leave the leaves complex conjugated and the cores real symmetric but indefinite, which is the form we now state.
\begin{claim}[Complex CDF representation] Let $g_{pqrs}^{(G)}$ be the complex relativistic two-body tensor of sector $G$, as defined in Section~\ref{sec:ham_compression}. Then its CDF representation compatible with the four-fold symmetry given in Eq.~\eqref{eq:four_fold_symmetry} is unique up to a diagonal unitary acting on the columns of each $U^{(\ell)}$, and reads:
\begin{equation}
    g^{\mathbb{C}-{\rm CDF},(G)}_{pqrs} = \sum_{\ell=1}^{L}\sum_{a,b=1}^{2N}\left(U^{(G,\ell)}_{pa}\right)^{*}U^{(G,\ell)}_{qa}~Z^{(G,\ell)}_{ab}~\left(U^{(G,\ell)}_{rb}\right)^{*}U^{(G,\ell)}_{sb}~,\label{eq:app_cdf_x2c_two_body}
\end{equation}
where the $U^{(\ell)}$ are single-particle unitaries and the $Z^{(\ell)}_{ab}$ are real symmetric matrices, both of size $2N\times 2N$.
    \label{claim:CDF-X2C_representation}
\end{claim}
\begin{proof}
We start from the general CDF form
   \begin{equation}
        g^{\mathbb{C}-{\rm CDF},(G)}_{pqrs} = \sum_{\ell=1}^{L}\sum_{a,b=1}^{2N}\mathcal{V}^{(G,\ell)}_{pa}U^{(G,\ell)}_{qa}~Z^{(G,\ell)}_{ab}~\widetilde{\mathcal{V}}^{(G,\ell)}_{rb}\widetilde{U}^{(G,\ell)}_{sb}~,\label{eq:cdf_general_ansatz}
   \end{equation}
   for $U, \widetilde{U}, \mathcal{V}, \widetilde{\mathcal{V}} \in U(2N)$ and $Z^{(\ell)} \in \mathbb{C}^{2N\times 2N}$, and we drop the sector label $G$ from here on to keep the notation light. Imposing the parity symmetry $g^{\mathbb{C}-\rm CDF}_{pqrs} = g^{\mathbb{C}-\rm CDF}_{rspq}$ then gives
\begin{align}
    \sum_{\ell=1}^{L}\sum_{a,b=1}^{2N}\mathcal{V}^{(\ell)}_{pa}U^{(\ell)}_{qa}~Z^{(\ell)}_{ab}~\widetilde{\mathcal{V}}^{(\ell)}_{rb}\widetilde{U}^{(\ell)}_{sb}&=\sum_{\ell=1}^{L}\sum_{a,b=1}^{2N}\mathcal{V}^{(\ell)}_{rb}U^{(\ell)}_{sb}~Z^{(\ell)}_{ba}~\widetilde{\mathcal{V}}^{(\ell)}_{pa}\widetilde{U}^{(\ell)}_{qa}\nn\\
    &=\sum_{\ell=1}^{L}\sum_{a,b=1}^{2N}\mathcal{V}^{(\ell)}_{rb}U^{(\ell)}_{sb}~(Z^{(\ell)})^T_{ab}~\widetilde{\mathcal{V}}^{(\ell)}_{pa}\widetilde{U}^{(\ell)}_{qa}
\end{align}
where in the first step we relabeled the summation indices $a\longleftrightarrow b$, and in the second we used the definition of the transpose. The above equation is satisfied if
\begin{align}
\label{eq:cdf_constraint_one}
    U^{(\ell)} &= \widetilde{U}^{(\ell)}~,\\ 
    \label{eq:cdf_constraint_two}
    \mathcal{V}^{(\ell)} &= \widetilde{\mathcal{V}}^{(\ell)}~,\\
    \label{eq:cdf_constraint_three}
    (Z^{(\ell)})^T &= Z^{(\ell)}
\end{align}
The conjugation symmetry $(g^{\mathbb{C}-\rm CDF}_{pqrs})^* = g^{\mathbb{C}-\rm CDF}_{srqp}$ in turn implies
\begin{align}
\sum_{\ell=1}^{L}\sum_{a,b=1}^{2N}(\mathcal{V}^{(\ell)}_{sb})^*(U^{(\ell)}_{rb})^*~(Z^{(\ell)}_{ba})^*~(\widetilde{\mathcal{V}}^{(\ell)}_{qa})^*(\widetilde{U}^{(\ell)}_{pa})^{*}&=\sum_{\ell=1}^{L}\sum_{a,b=1}^{2N}\mathcal{V}^{(\ell)}_{pa}U^{(\ell)}_{qa}~Z^{(\ell)}_{ab}~\widetilde{\mathcal{V}}^{(\ell)}_{rb}\widetilde{U}^{(\ell)}_{sb}
\end{align}
This is satisfied if
\begin{align}
    \label{eq:cdf_constraint_four}
    \mathcal{V}^{(\ell)} &= (\widetilde{U}^{(\ell)})^*~, \\
    \label{eq:cdf_constraint_five}
    (\widetilde{\mathcal{V}}^{(\ell)})^* &= U^{(\ell)}~,\\
    \label{eq:cdf_constraint_six}
   (Z^{(\ell)})^{\dg} &= Z^{(\ell)}
\end{align}
and which, together with the constraints in Eqs. \eqref{eq:cdf_constraint_one}, \eqref{eq:cdf_constraint_two}, and \eqref{eq:cdf_constraint_three}, imply
\begin{align}
    U^{(\ell)} &= \widetilde{U}^{(\ell)}~,\\
    \widetilde{\mathcal{V}}^{(\ell)}&=\mathcal{V}^{(\ell)} = (U^{(\ell)})^*~,\\
    \text{Im}(Z^{(\ell)})&=0~,\\
    (Z^{(\ell)})^{T} &=Z^{(\ell)}~.
\end{align}
Substituting these back into Eq.~\eqref{eq:cdf_general_ansatz} yields the form stated in the claim.

It remains to check that these constraints are necessary and not merely sufficient. Since $Z^{(\ell)}$ is a free parameter, the symmetry has to hold for every admissible core, and choosing $Z^{(\ell)}$ to be the matrix unit $\mathcal{Z}_{pp}$ collapses the parity condition to
\begin{equation}
\mathcal{V}^{(\ell)}_{pa}U^{(\ell)}_{qa}\widetilde{\mathcal{V}}^{(\ell)}_{ra}\widetilde{U}^{(\ell)}_{sa} = \widetilde{\mathcal{V}}^{(\ell)}_{pa}\widetilde{U}^{(\ell)}_{qa}\mathcal{V}^{(\ell)}_{ra}U^{(\ell)}_{sa}
\end{equation}
for every $p,q,r,s$. Both sides are products of four column vectors, each defined as $A_{pa} = (\boldsymbol{\eta}^{(a)})_{p}$ implying $\boldsymbol{v}\otimes\boldsymbol{u}\otimes\boldsymbol{\widetilde{v}}\otimes\boldsymbol{\widetilde{u}}=\boldsymbol{\widetilde{v}}\otimes\boldsymbol{\widetilde{u}}\otimes\boldsymbol{v}\otimes\boldsymbol{u}$ so the equality forces each of the column vectors to be parallel to its tilde counterpart, and since the columns are those of unitary matrices the proportionality constants are pure phases. Running the same argument on the conjugation relation fixes $\mathcal{V}^{(\ell)}\simeq(U^{(\ell)})^{*}$ in the same way with similarity up to a phase. The only surviving freedom is therefore a diagonal unitary $U^{(\ell)}\mapsto U^{(\ell)}D^{(\ell)}$, which leaves $\left(U^{(\ell)}_{pa}\right)^{*}U^{(\ell)}_{qa}$ and hence $g^{\mathbb{C}-\rm CDF}$ unchanged, and this is the column-phase redundancy of the claim.
\end{proof}
The constraints collected in Claim~\ref{claim:CDF-X2C_representation} pin down the reality and the symmetry of the cores, but they say nothing at all about their sign. This is a genuine departure from the non-relativistic setting, and it is worth isolating because it is what dictates the domain over which the fragments are optimized.
\begin{corollary}
As a consequence of Claim~\ref{claim:CDF-X2C_representation}, each core admits an orthogonal eigendecomposition
\begin{equation}
    Z^{(G,\ell)} = O^{(G,\ell)}~\Lambda^{(G,\ell)}~\left(O^{(G,\ell)}\right)^{T}~,\qquad O^{(G,\ell)}\in O(2N)~,
\end{equation}
with $\Lambda^{(G,\ell)}$ real and diagonal. Equivalently, at the cost of at most doubling the number of fragments, every core may be split as $Z^{(\ell)} = Z^{(\ell)}_{+}+Z^{(\ell)}_{-}$ with $Z^{(\ell)}_{+}\succeq 0$ and $Z^{(\ell)}_{-}\preceq 0$, so that each fragment is sign-definite and the search domain becomes $\mathbb{S}^{2N}_{+}\cup\mathbb{S}^{2N}_{-}$.
\label{cor:cdf_core_indefiniteness}
\end{corollary}
\begin{proof}
    The eigendecomposition is the spectral theorem applied to $Z^{(\ell)}$, which Claim~\ref{claim:CDF-X2C_representation} establishes to be real and symmetric. That no sign condition follows is immediate from the form of the constraints themselves: the conditions $\operatorname{Im}\left(Z^{(\ell)}\right)=0$ and $\left(Z^{(\ell)}\right)^{T}=Z^{(\ell)}$ are linear and therefore blind to an overall sign, since $Z^{(\ell)}$ satisfies them if and only if $-Z^{(\ell)}$ does.

    For the splitting, write $\Lambda^{(\ell)}=\Lambda^{(\ell)}_{+}+\Lambda^{(\ell)}_{-}$, separating the nonnegative and negative eigenvalues, and set $Z^{(\ell)}_{\pm}=O^{(\ell)}\Lambda^{(\ell)}_{\pm}\left(O^{(\ell)}\right)^{T}$. Both are real symmetric and sign-definite by construction. Because Eq.~\eqref{eq:app_cdf_x2c_two_body} is linear in the core, the fragment labelled $\ell$ separates into two fragments carrying $Z^{(\ell)}_{+}$ and $Z^{(\ell)}_{-}$ and sharing the same $U^{(\ell)}$, which leaves the reconstructed tensor unchanged.
\end{proof}
\begin{remark}
    The contrast with the non-relativistic case is instructive. There the eight-fold symmetric two-body tensor is positive semi-definite, so a Cholesky factorization exists and the fragments may be confined to the positive semi-definite cone $\mathbb{S}^{N}_{+}$.
    Corollary~\ref{cor:cdf_core_indefiniteness} accordingly places the cores in the full real symmetric subspace $\operatorname{Sym}_{N}(\mathbb{R})$, which is strictly larger than $\mathbb{S}^{2N}_{+}\cup\mathbb{S}^{2N}_{-}$, since a core with mixed-sign eigenvalues belongs to neither cone. The two domains are nevertheless interchangeable in practice. Writing $\Lambda^{(\ell)}=\Lambda^{(\ell)}_{+}+\Lambda^{(\ell)}_{-}$ to separate the nonnegative and the negative eigenvalues, and setting $Z^{(\ell)}_{\pm}=O^{(\ell)}\Lambda^{(\ell)}_{\pm}\left(O^{(\ell)}\right)^{T}$, the fragment labelled $\ell$ splits into two sign-definite fragments sharing the same $U^{(\ell)}$, since Eq.~\eqref{eq:app_cdf_x2c_two_body} is linear in the core. One may thus optimize over $\mathbb{S}^{2N}_{+}\cup\mathbb{S}^{2N}_{-}$.
\end{remark}
\subsection{Deriving the CDF representation of the X2C-Hamiltonian}
\label{app:MR-CDF}
Throughout this section we use the Jordan-Wigner form of the number operator,
\begin{equation}
    \hat{n}_{a} = \frac{1-\hat{\sigma}_{z,a}}{2} \label{eq:identity_n_to_pauli_z}
\end{equation}
together with $\hat{\sigma}_z^2=\mathbb{I}_{2^{2N}}$.

\begin{lemma}[One-body CDF fragment]
    \label{lemma:cdf_one_body}
    Let the one-body X2C term be diagonalized in the spinor basis as in Eq.~\eqref{eq:one_body_cdf}. Then it can be written as
\begin{equation}
    \hat{H}^{(0)} = \frac{1}{2}\sum_{a}Z^{(0)}_{aa}-\frac{1}{2}\big(\hat{\boldsymbol{U}}^{(0)}\big)^{\dg}\Bigg[\sum_{a}Z^{(0)}_{aa}\hat{\sigma}_{z,a}\Bigg]\hat{\boldsymbol{U}}^{(0)}\label{eq:cdf_one_body}
\end{equation}
    where the first term is a constant that contributes directly to the core energy $E_{\rm core}$.
\end{lemma}
\begin{proof}
We start with the one-body term in Eq.~\eqref{eq:one_body_cdf}, diagonalizing this in the spinor basis yields:
\begin{align}
    \hat{H}^{(0)} &= \sum_{pq}^{2N}\widetilde{h}_{pq}\hat{a}_p^{\dg}\hat{a}_q \nn\\
    &= \sum_{pq}^{2N}\sum_{a}^{2N}\left(U^{(0)}_{pa}\right)^{*}Z^{(0)}_{aa}~U^{(0)}_{qa}\hat{a}_p^{\dg}\hat{a}_q\nn\\
    &= \sum_{a}^{2N}Z^{(0)}_{aa}\big(\hat{a}^{(0)}_{a}\big)^{\dg}\hat{a}^{(0)}_{a}\label{eq:cdf_one_body_single_particle}
\end{align}
then using the result of Claim \ref{claim:givens_rotation_identity} for $U\mapsto U^{\dg}$ we get
\begin{equation}
    \hat{a}^{(0)}_p = \big(\hat{\boldsymbol{U}}^{(0)}\big)^{\dg}\,\hat{a}_{p}\,\hat{\boldsymbol{U}}^{(0)}
\end{equation}
which when plugging into Eq.~\eqref{eq:cdf_one_body_single_particle} we get
\begin{align}
    \hat{H}^{(0)} &= \big(\hat{\boldsymbol{U}}^{(0)}\big)^{\dg}\Bigg[\sum_{a}Z^{(0)}_{aa}\hat{a}_{a}^{\dg}\hat{a}_{a}\Bigg]\hat{\boldsymbol{U}}^{(0)} \nn\\
    &= \big(\hat{\boldsymbol{U}}^{(0)}\big)^{\dg}\Bigg[\sum_{a}Z^{(0)}_{aa}\hat{n}_{a}\Bigg]\hat{\boldsymbol{U}}^{(0)} \nn
\end{align}
and the identity in Eq.~\eqref{eq:identity_n_to_pauli_z} then gives Eq.~\eqref{eq:cdf_one_body}.
\end{proof}

Now we move to the two-body piece, the CDF Hamiltonian takes the form:
\begin{equation}
    \hat{H}^{(2)}_{\mathbb{C}{-\rm CDF}} = \frac{1}{2}\sum_{G=\rm SO,SF}\sum^{2N}_{pqrs}g^{\mathbb{C}-{\rm CDF},(G)}_{pqrs}\hat{a}^{\dg}_{p}\hat{a}_q\hat{a}^{\dg}_{r}\hat{a}_{s}
\end{equation}
and we will be focusing on a particular $G$-sector.

\begin{lemma}[Two-body CDF fragment of a single sector]
    \label{lemma:cdf_two_body_sector}
    For a fixed sector $G$, the two-body CDF Hamiltonian built from the $\mathbb{C}$-CDF decomposition of Eq.~\eqref{eq:cdf_x2c_two_body} can be written as
\begin{align}
    \hat{H}_{\mathbb{C}-{\rm CDF},G}^{(2)} &= \frac{1}{8}\sum_{\ell=1}^{L}\sum_{ab}^{2N}Z^{(G,\ell)}_{ab}+\frac{1}{8}\sum_{\ell=1}^{L}\sum_{a}^{2N}Z^{(G,\ell)}_{aa}\nn\\
    &\qquad\qquad+\sum_{\ell=1}^{L}\big(\hat{\boldsymbol{U}}^{(G,\ell)}\big)^{\dg}\left[\frac{1}{8}\sum_{a\neq b}^{2N}Z^{(G,\ell)}_{ab}\,\hat{\sigma}_{z,a}\hat{\sigma}_{z,b}-\frac{1}{4}\sum_{ab}^{2N}Z^{(G,\ell)}_{ab}\,\hat{\sigma}_{z,a}\right]\hat{\boldsymbol{U}}^{(G,\ell)}~.\label{eq:cdf_two_body_sector}
\end{align}
    The first two terms are constants that contribute to $E_{\rm core}$, the term quadratic in the Pauli-$Z$ operators is the purely two-body piece, and the remaining term is the contracted one-body piece of Eq.~\eqref{eq:cdf_contracted_one_body}.
\end{lemma}
\begin{proof}
Using the $\mathbb{C}$-CDF decomposition given in Eq.~\eqref{eq:cdf_x2c_two_body}, we have:
\begin{align}
    \hat{H}_{\mathbb{C}-{\rm CDF},G}^{(2)} &= \frac{1}{2}\sum^{2N}_{pqrs}g^{\mathbb{C}-{\rm CDF},(G)}_{pqrs}\hat{a}^{\dg}_{p}\hat{a}_q\hat{a}^{\dg}_{r}\hat{a}_{s}\nn\\
    &= \frac{1}{2}\sum^{2N}_{pqrs}\sum_{\ell=1}^{L}\sum_{a,b=1}^{2N}\left(U^{(G,\ell)}_{pa}\,\hat{a}_{p}\right)^{*}U^{(G,\ell)}_{qa}\,\hat{a}_{q}~Z^{(G,\ell)}_{ab}~\left(U^{(G,\ell)}_{sb}\,\hat{a}_{s}\right)^{*}U^{(G,\ell)}_{rb}\,\hat{a}_{r}\nn\\
    &= \frac{1}{2}\sum_{\ell=1}^{L}\sum_{ab}^{2N}Z^{(G,\ell)}_{ab}~\big(\hat{a}^{(\ell)}_{a}\big)^{\dg}\hat{a}^{(\ell)}_{a}\big(\hat{a}^{(\ell)}_{b}\big)^{\dg}\hat{a}^{(\ell)}_{b}\\
    &= \frac{1}{2}\sum_{\ell=1}^{L}\sum_{ab}^{2N}\big(\hat{\boldsymbol{U}}^{(G,\ell)}\big)^{\dg}\left[Z^{(G,\ell)}_{ab}~\hat{a}^{\dg}_{a}\hat{a}_{a}~\hat{a}^{\dg}_{b}\hat{a}_{b}\right]\hat{\boldsymbol{U}}^{(G,\ell)}\nn\\
    &= \frac{1}{2}\sum_{\ell=1}^{L}\sum_{ab}^{2N}\big(\hat{\boldsymbol{U}}^{(G,\ell)}\big)^{\dg}\left[Z^{(G,\ell)}_{ab}\,\hat{n}_{a}\hat{n}_{b}\right]\hat{\boldsymbol{U}}^{(G,\ell)}
\end{align}
where in going from the third to the fourth step we defined
\begin{equation}
    \hat{a}^{(\ell)}_p = \big(\hat{\boldsymbol{U}}^{(\ell)}\big)^{\dg}\,\hat{a}_{p}\,\hat{\boldsymbol{U}}^{(\ell)}
\end{equation}
and contracting with the many-body unitaries yields the final line. Utilizing the identity given in Eq.~\eqref{eq:identity_n_to_pauli_z} and expanding the corresponding of the product of the number operators we get:
\begin{align}
    \hat{H}_{\mathbb{C}-{\rm CDF},G}^{(2)} &= \frac{1}{2}\sum_{\ell=1}^{L}\sum_{ab}^{2N}\big(\hat{\boldsymbol{U}}^{(G,\ell)}\big)^{\dg}\left[Z^{(G,\ell)}_{ab}\,\left(\frac{1-\hat{\sigma}_{z,a}}{2}\right)\left(\frac{1-\hat{\sigma}_{z,b}}{2}\right)\right]\hat{\boldsymbol{U}}^{(G,\ell)}\nn\\
    &= \frac{1}{8}\sum_{\ell=1}^{L}\sum_{ab}^{2N}Z^{(G,\ell)}_{ab}-\frac{1}{8}\sum_{\ell=1}^{L}\sum_{ab}^{2N}\big(\hat{\boldsymbol{U}}^{(G,\ell)}\big)^{\dg}\left[Z^{(G,\ell)}_{ab}\,\left(\hat{\sigma}_{z,a}+\hat{\sigma}_{z,b}\right)\right]\hat{\boldsymbol{U}}^{(G,\ell)}\nn\\
    &\qquad\qquad\qquad\qquad\qquad\qquad+\frac{1}{8}\sum_{\ell=1}^{L}\sum_{ab}^{2N}\big(\hat{\boldsymbol{U}}^{(G,\ell)}\big)^{\dg}\left[Z^{(G,\ell)}_{ab}\,\hat{\sigma}_{z,a}\hat{\sigma}_{z,b}\right]\hat{\boldsymbol{U}}^{(G,\ell)}
\end{align}
where the product between the identities has led to the constant contribution, which ultimately contributes to the core energy. We now realize that the contracted one-body term can be simplified to
\begin{align}
    \hat{H}_{{\rm contr},G}^{(1)} &=-\frac{1}{8}\sum_{\ell=1}^{L}\sum_{ab}^{2N}\big(\hat{\boldsymbol{U}}^{(G,\ell)}\big)^{\dg}\left[\left(Z^{(G,\ell)}_{ab}+Z^{(G,\ell)}_{ba}\right)\,\hat{\sigma}_{z,a}\right]\hat{\boldsymbol{U}}^{(G,\ell)}\nn\\
    &=-\frac{1}{4}\sum_{\ell=1}^{L}\sum_{ab}^{2N}\big(\hat{\boldsymbol{U}}^{(G,\ell)}\big)^{\dg}\left[Z^{(G,\ell)}_{ab}\,\hat{\sigma}_{z,a}\right]\hat{\boldsymbol{U}}^{(G,\ell)}~.\label{eq:cdf_contracted_one_body}
\end{align}
where we have absorbed the symmetric sum over the Pauli-$Z$ matrices over to the CDF cores $Z^{(\ell)}$ and then using their symmetry in the indices we get the final simplified expression. Meanwhile, we can further divide the remaining symmetric product over Pauli-$Z$ matrices term into diagonal and non-diagonal pieces as follows: 
\begin{align}
    \hat{H}_{\mathbb{C}-{\rm CDF},G}^{(2)} &= \frac{1}{8}\sum_{\ell=1}^{L}\sum_{ab}^{2N}Z^{(G,\ell)}_{ab}+\hat{H}_{{\rm contr},G}^{(1)}+\frac{1}{8}\sum_{\ell=1}^{L}\sum_{ab}^{2N}\big(\hat{\boldsymbol{U}}^{(G,\ell)}\big)^{\dg}\left[Z^{(G,\ell)}_{ab}\,\hat{\sigma}_{z,a}\hat{\sigma}_{z,b}\right]\hat{\boldsymbol{U}}^{(G,\ell)}\nn\\
    &= \frac{1}{8}\sum_{\ell=1}^{L}\sum_{ab}^{2N}Z^{(G,\ell)}_{ab}+\hat{H}_{{\rm contr},G}^{(1)}+\frac{1}{8}\sum_{\ell=1}^{L}\sum_{a}^{2N}\big(\hat{\boldsymbol{U}}^{(G,\ell)}\big)^{\dg}\left[Z^{(G,\ell)}_{aa}\,(\hat{\sigma}_{z,a})^2\right]\hat{\boldsymbol{U}}^{(G,\ell)}\nn\\
    &\qquad+\frac{1}{8}\sum_{\ell=1}^{L}\sum_{a\neq b}^{2N}\big(\hat{\boldsymbol{U}}^{(G,\ell)}\big)^{\dg}\left[Z^{(G,\ell)}_{ab}\,\hat{\sigma}_{z,a}\hat{\sigma}_{z,b}\right]\hat{\boldsymbol{U}}^{(G,\ell)}~.
\end{align}
Now using the identity that $\hat{\sigma}_z^2=\mathbb{I}_{2^{2N}}$ we get another additional contribution to $E_{\rm core}$ and a purely-two-body piece:
\begin{align}
    \hat{H}_{\mathbb{C}-{\rm CDF},G}^{(2)} &= \frac{1}{8}\sum_{\ell=1}^{L}\sum_{ab}^{2N}Z^{(G,\ell)}_{ab}+\frac{1}{8}\sum_{\ell=1}^{L}\sum_{a}^{2N}Z^{(G,\ell)}_{aa}+\hat{H}^{(1)}_{{\rm contr},G}\nn\\
    &\qquad\qquad+\frac{1}{8}\sum_{\ell=1}^{L}\sum_{a\neq b}^{2N}\big(\hat{\boldsymbol{U}}^{(G,\ell)}\big)^{\dg}\left[Z^{(G,\ell)}_{ab}\,\hat{\sigma}_{z,a}\hat{\sigma}_{z,b}\right]\hat{\boldsymbol{U}}^{(G,\ell)}~,
\end{align}
and substituting Eq.~\eqref{eq:cdf_contracted_one_body} and rearranging gives Eq.~\eqref{eq:cdf_two_body_sector}.
\end{proof}

\begin{claim}[CDF representation of the X2C Hamiltonian]
    \label{claim:cdf_x2c_hamiltonian}
    Collecting the one- and two-body fragments of Lemma~\ref{lemma:cdf_one_body} and Lemma~\ref{lemma:cdf_two_body_sector} over both sectors yields the CDF-X2C Hamiltonian in the form quoted in Section~\ref{sec:mr_cdf_sprint}:
\begin{align}
    \hat{H}_{\mathbb{C}-\rm CDF} &= E_{\rm core}+\sum_{G=\rm SF,SO}\sum_{\ell\geq 1}\big(\hat{\boldsymbol{U}}^{(G,\ell)}\big)^{\dg}\Bigg[\frac{1}{8}\sum_{a\neq b}Z^{(G,\ell)}_{ab}\hat{\sigma}_{z,a}\hat{\sigma}_{z,b}\nn\\
    &\qquad\qquad\qquad\qquad\qquad-\frac{1}{4}\sum_{a,b}Z^{(G,\ell)}_{ab}\hat{\sigma}_{z,a}\Bigg] \hat{\boldsymbol{U}}^{(G,\ell)}\nn\\
    &\qquad\qquad\qquad-\frac{1}{2}\big(\hat{\boldsymbol{U}}^{(0)}\big)^{\dg}\Bigg[\sum_{a}Z^{(0)}_{aa}\hat{\sigma}_{z,a}\Bigg]\hat{\boldsymbol{U}}^{(0)}\label{eq:app_cdf_x2c_hamiltonian}
\end{align}
where
\begin{equation}
    E_{\rm core} = \frac{1}{2}\sum_{a}Z^{(0)}_{aa}+\sum_{G=\rm SF,SO}\Bigg[\frac{1}{8}\sum_{\ell}\sum_{a\neq a'}Z_{aa'}^{(G,\ell)}+\frac{1}{4}\sum_{\ell}\sum_{a}Z_{aa}^{(G,\ell)}\Bigg]
\end{equation}
\end{claim}
\begin{proof}
    Summing the one-body fragment of Eq.~\eqref{eq:cdf_one_body} and the sector-resolved two-body fragments of Eq.~\eqref{eq:cdf_two_body_sector} over $G=\rm SF, SO$, and collecting every scalar term into $E_{\rm core}$, gives the stated result.
\end{proof}

\section{Circuit optimizations for randomized Pauli evolution}\label{app:pauli_circuit_optimizations}
Here we review some optimizations for both the deterministic and randomized product formulas in the partially randomized circuits. The symmetric Trotter product formula with a single-qubit Hadamard test enables a double-sided construction that halves the number of Trotter steps required for the deterministic arm. The Pauli rotations for both the deterministic arm and randomized arm can then be synthesized using a Hamming weight phase gradient, and we further describe how we share one phase-gradient register across the deterministic bit planes.

\subsection{Review of the Hamming weight phase gradient}
Here we review how to synthesize Pauli rotations by a Hamming weight phase gradient as used by G\"unther et al.~\cite{Gunther2026} for the randomized arm. Gidney~\cite{Gidney2018} showed how to apply several equal-angle rotations simultaneously by computing the Hamming weight, phasing its binary representation, and then uncomputing the weight. Kivlichan et al.~\cite{Kivlichan2020} used this procedure to reduce the cost of repeated rotations in Trotter circuits for electronic structure by rotating within the Hamming weight ancilla register. Wan et al.~\cite{Wan2022} applied Hamming-weight phasing to groups of sampled Pauli rotations in randomized time evolution. In the circuit of G\"unther et al., the phase is applied by adding the weight into a reusable phase-gradient register, a catalyst state, using the arithmetic described by Sanders et al.~\cite{Sanders2020}.

\begin{figure}
    \centering
    \paperdiagram{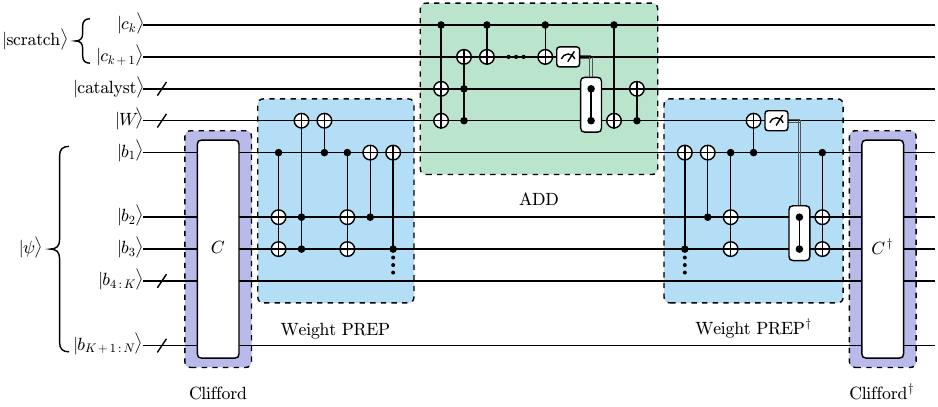}{0.4336\linewidth}
      \captionsetup{
        font=small,
        justification=raggedright,
        singlelinecheck=false
    }
    \caption{Hamming weight phase gradient circuit for the product of equiangular Pauli rotations of commuting, independent Pauli strings. $\ket\psi$ contains the system qubits, $\ket W$ labels the at most $K-1$ ancilla qubits needed to compute the Hamming weight, $\ket{\text{catalyst}}$ contains the $J$ qubits of the catalyst state $\ket{G_J}$, and $\ket{\text{scratch}}$ are the $J-1$ scratch ancillas needed to efficiently add the Hamming weight to the catalyst state. The Clifford circuit $C$ diagonalizes the Pauli rotations to a product of single-qubit $Z$ rotations. The Weight PREP circuit computes the Hamming weight of the bitstring $b_1b_2...b_K$ onto a subset of the $W$ registers and $\ket {b_1}$. The ADD circuit then adds the Hamming weight into the catalyst using the scratch register. Uncomputing the ancillas in the scratch and $W$ registers requires no additional Toffolis using the measure-and-fix-up procedure (represented by an $X$ measurement in the figure). The catalyst state is neither changed nor uncomputed and can be immediately used for the next group of rotations.}
    \label{fig:HWPG}
\end{figure}

Suppose we have a group of $K$ equiangular Pauli rotations \begin{align}
    U = \prod_{k=1}^K e^{-i\phi P_k}
\end{align} by angle $\phi$ where the Pauli strings $P_k$ are commuting and independent, meaning $[P_i,P_j] = 0$ and no product of distinct strings in the group is proportional to the identity. Given the state $\ket\psi$ of our system, we want a circuit that performs $U\ket\psi$ with few Toffoli gates. There exists a Clifford circuit $C$ that maps $U$ to $\tilde U$, the product of single qubit $Z_k$ rotations
\begin{align}
    \tilde U = \prod_{k=1}^K e^{-i\phi Z_k}
\end{align}
and maps $\ket\psi$ to $\ket{\tilde \psi} = \sum_b c_b \ket b$ where $b = b_1...b_K...b_N$ is the computational basis. Since the $Z_k$ are diagonal in this basis, we have $Z_k\ket b = (1-2b_k)\ket b$ and furthermore
\begin{align}
\prod_{k=1}^K e^{-i\phi Z_k}\ket b = e^{-i\phi\sum_{k=1}^K(1-2b_k)}\ket b = e^{-i\phi (K-2w)}\ket b
\end{align}
where $w(b)$ is the Hamming weight of the first $K$ bits of $b$. Using at most $K-1$ Toffolis on $K-1$ ancilla, a modified quantum adder can compute the Hamming weight onto $\ceil{\log_2(K+1)}$ output qubits drawn from the work register and the group qubits, as in \Cref{fig:HWPG}, giving us a circuit $\ket b\ket0 \to \ket b \ket {w(b)}$. Thus an efficient means for computing the Hamming weight \textit{phase} $e^{2i\phi w(b)}$ yields an efficient product of Pauli rotations.

Consider the phase gradient defined as
\begin{align}
    \ket {G_J} &:= \frac{1}{2^{J/2}}
    \sum_{j=0}^{2^J-1}\omega^{-j}\ket j = \operatorname{QFT}^{\dagger}\ket 1
\end{align}
where $\omega = e^{2\pi i/ 2^J}$ is the $2^J$th root of unity. We observe that this state is an eigenstate of the quantum adder defined by $\operatorname{Add}\ket w\ket j=\ket w \ket{j+w\bmod 2^J}$, and in fact
\begin{align}
    \operatorname{Add}\ket w\ket{G_J} = e^{2\pi i w/2^J} \ket w\ket{G_J}
\end{align}
We can thus use this state as a catalyst for applying the correct phases to each state in the superposition. 

Just with these pieces we can immediately write down the circuit for our equiangular Pauli rotation group if our rotation is by the angle $\phi = \pi 2^{-J}$. Then
\begin{align}
    \sum_b c_b \ket b\ket 0 \ket{G_J} \to \sum_b c_b \ket b \ket{w(b)} \ket{G_J} \to \sum_b c_b e^{2\pi i w / 2^J} \ket b \ket{w} \ket{G_J} = \sum_b c_b e^{2i\phi w}\ket b \ket  w \ket{G_J}
\end{align}
For the group arithmetic then we thus only use at most $2J+K-2$ ancilla and $J+K-2$ Toffoli to perform all the Pauli rotations in the group. We synthesize the circuit in \Cref{fig:HWPG} using familiar quantum addition tools and the Hamming weight state is uncomputed along with the ancilla for the other temporary ANDs during the measure-and-fix-up step.

\subsection{Sharing the deterministic phase-gradient register}
We show in Section~\ref{sec:Pauli_error_compilation} and Appendix~\ref{sec:u2_pauli_resources} that the angle for the equiangular Pauli rotations that make up almost all of the circuit for the randomized arm can be chosen to be exactly of this form $\phi = \pi 2^{-J}$. For the deterministic arm each Pauli rotation will generally be distinct and not of this form. However, the rotation angle $\phi$ for a single deterministic Pauli can be decomposed into its binary representation $\phi/\pi=0.\phi_1\phi_2\ldots$ for $0\leq\phi<\pi$, with the coefficient sign absorbed into the Pauli string, so that $\phi = \pi \sum \phi_j 2^{-j}$. Following the compilation of G\"unther et al.~\cite{Gunther2026}, the Pauli rotations of the deterministic arm are split into bit planes: we group them both by Paulis that are independent and commuting and also with angles that have a 1 at the same bit position. Using the shifted additions described by Sanders et al.~\cite{Sanders2020}, we can share one catalyst across these bit planes. Given a maximum half-step precision of $J$, the corresponding catalyst state of $J$ qubits can catalyze all the $\phi_j$ rotations by modifying the Hamming weight adder to add $2^{J-j-1}w$, which just requires shifting the adder. Each group restores the register, so the next bit plane can use it with a different shift. For the $\ce{U2}$ circuit in Table~\ref{tab:u2_method_comparison}, the active levels are $j=8,...,16$. A separate catalyst for each level would use $\sum_{j=8}^{16}(j+1)=117$ qubits. With the same serial additions and all other registers held fixed, sharing a single 17-qubit catalyst reduces the qubit count of the evolution circuit from 227 to 127. More specific implementation details are presented in Appendix~\ref{sec:u2_pauli_resources}.

\subsection{Double-sided controlled evolution}
In a standard single-qubit Hadamard test, a controlled unitary evolves the $\ket 1$ branch by $U$ and acts trivially on the $\ket 0$ branch. But because of the symmetry of the second-order deterministic Trotter product formula, we can instead time-evolve the $\ket 1$ branch forward and the $\ket 0$ branch backward and accomplish twice the effective evolution time using essentially the same number of gates \cite{Gunther2026}. The backwards time-evolution on $\ket 0$ can be performed by conjugating the Hamming-weight addition circuit with $CX$ on the relevant $K$ bits. The adder then sees $w$ on the $\ket 1$ branch and $K-w$ on the $\ket 0$ branch using the same circuit. These are then applied to the same catalyst of $J = n_{\max}+1$ qubits, where $n_{\max}$ is the number of bits kept in the full-step deterministic angles, a free parameter that is searched over and optimized.

The randomized evolutions lack the requisite symmetric structure, and so two independently sampled randomized evolutions are performed per symmetric step using two distinct phase-gradient registers, each of size $J_R$; for the $\ce{U2}$ dimer we use $J_R=15$. Whereas the catalyst for the deterministic groups is unentangled with the control qubit, the catalyst for the forward (backward) randomized circuit is prepared in the superposition $\ket {G_{J_R}}$ on $\ket 1$ ($\ket 0$) and $\ket{+}^{J_R}$ on $\ket 0$ ($\ket 1$) since $\ket +^{J_R}$ is invariant under addition.

\begin{figure}
    \centering
    \captionsetup{
        font=small,
        justification=raggedright,
        singlelinecheck=false
    }
    \paperdiagram{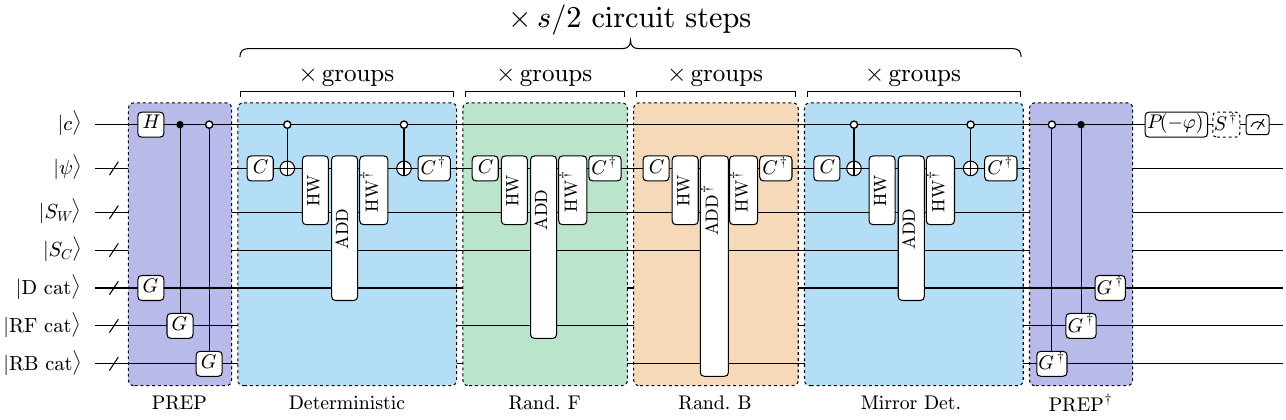}{0.3264\linewidth}
    \caption{An overview of the complete double-sided partially-randomized circuit. First, the control qubit and the catalysts are prepared. The registers $S_W$ and $S_C$ are the Hamming-weight and adder scratch registers of \cref{fig:HWPG} (labelled $W$ and scratch there) and are shared by all four blocks of the main subcircuit, while D cat, RF cat and RB cat are the catalysts for the deterministic, forward randomized and backward randomized groups. The deterministic catalyst is never entangled with the control qubit, but the double-sided construction means we have two catalysts for the forward and backward portions of the randomized circuit. For an evolution time $t = s\delta$, the double-sided construction needs only $s/2$ copies of the main subcircuit. This main subcircuit is constructed from groups of the Hamming weight phase gradient circuit for the deterministic arm, then groups for the forward direction of the randomized arm circuit, then groups for the backward direction with the opposite phase, and then groups for the deterministic circuit in the inverse order. The groups are formed from commuting, independent Pauli rotations, fixed for the deterministic arm and sampled for the randomized arm. Finally the catalyst states are unprepared, the phase is corrected, and the control qubit is measured.}
    \label{fig:prqpe_full_circuit}
\end{figure}

So for each symmetric step, the deterministic groups are applied in one order, the forward and backward randomized circuits are both performed, and then the deterministic groups are applied in reverse order. For evolution time $t_m = 2^m\delta$, we then need only $2^{m-1}$ symmetric steps. Note that each randomized group $g$ accrues a phase $e^{iK_g\phi_g}$ on the forward branch, and $e^{-iK_g\phi_g}$ on the backwards one. We correct for this with a phase $e^{-i(\Phi_F + \Phi_B)}$ applied to the $\ket 1$ branch after unpreparing the catalysts but before measuring the control qubit, where $\Phi_F + \Phi_B$ sums over all of these $K_g\phi_g$ phases. This whole circuit construction can then be seen at a glance in \Cref{fig:prqpe_full_circuit}. The evolution gate counts in Table~\ref{tab:u2_method_comparison} exclude catalyst preparation, its inverse, and synthesis of this readout phase because they comprise a negligible portion of the total count and are mostly invariant to the scale of the simulation.

\section{Complex-Processed Randomized near-Integrable Trotterization ($\mathbb{C}$-PRINT) optimizations}
\jn{appe}This appendix complements the $\mathbb{C}$-PRINT material of Sections~\ref{sec:quantum_algos} and~\ref{sec:gsee}. We first go through the $\mathbb{C}$-PRINT optimization strategies in some detail, with the aim of giving the reader enough context for the \ce{U2} ground-state resource estimates reported in Section~\ref{sec:applications}. We then discuss at length how the CDF rank cutoff should be chosen so that the error it introduces in the correlation energy stays negligible, a choice that was central to the error-budget allocation there. We close by evaluating a suitable grouping parameter from the norms of the CDF coefficients.
\subsection{SPRINT review}
\label{app:trotter_sprint_optimizations}
We borrow five of the six optimization tricks used in the SPRINT routine of Ref.~\cite{casaressprint2026}: \textit{near-integrable product formulas}, a similarity-transform-based \textit{processing} protocol, \textit{randomization} of the CDF fragments, \textit{tighter Trotter error estimates}, and a modified version of the QROM-based \textit{compilation} strategy. The one we leave aside is symmetry protection, which suppresses the leakage errors caused by the extra unphysical orbitals that a GRADE factorization introduces. Since we do not implement GRADE for relativistic Hamiltonians here, we defer both it and the accompanying symmetry protection to future work. Generalizing the remaining symmetries used here to relativistic systems was straightforward. Several of these techniques are, to our knowledge, still new to the literature, so we revisit them only briefly, with the aim of introducing them rather than reproducing their derivations. As the QROM strategy we implement in this paper is a slight variant of the one discussed in Ref. \cite{casaressprint2026} we discuss it separately in the next subsection, for now we revisit the following SPRINT optimization strategies:
\begin{itemize}
    \item \textbf{Near-integrable product formulas:} The idea is to exploit the large spread in magnitude among the one- and two-body fragments. Once that spread is wide enough, commutators between the smaller-norm fragments become negligible compared with those between the larger-norm fragments, and compared with the cross terms between the two. To make this concrete, suppose we sort the CDF fragments by their Frobenius norm into two groups, $A$ and $B$, such that every fragment in group $B$ has a norm at least a factor of $\gamma$ smaller than any fragment in group $A$, in other words:
    \begin{equation}
        \hat{H}_{\mathbb{C}-{\rm CDF}} = \hat{H}_A+\gamma\hat{H}_B~.
    \end{equation}
    More generally the grouping works as follows:
    \begin{equation}
        \hat{H}_A = \sum_{\ell \leq m}\hat{H}^{(\ell)}~,\qquad\hat{H}_{B} = \sum_{\ell\geq m+1}\hat{H}^{(\ell)}
    \end{equation}
    a concrete choice, however, adopted in Ref.~\cite{casaressprint2026}, is $m=1$.
    With this split, a nested commutator such as $[\hat{H}_0,[\hat{H}_{1},\hat{H_{0}}]]$ scales as $\mathcal{O}(\gamma^{0})$, whereas $[\hat{H}_2,[\hat{H}_{2},\hat{H_{3}}]]$ scales as $\mathcal{O}(\gamma^3)$. Now suppose we construct a near-integrable formula of the form:
    \begin{equation}
        \hat V_{2,1}(\delta) = \hat S_{1,A}(\delta/2)\times \hat S_{1,B}(\delta)\times \hat S^{\dg}_{1,A}(-\delta/2)
    \end{equation}
    As shown in Section~III.B of Ref.~\cite{casaressprint2026}, provided $\gamma^2<\delta$ this product formula attains an error comparable to that of a second-order Trotter-Suzuki formula while costing no more than a first-order one, since the majority of the fragments live in group $B$. More generally, for $n>1$ the $2n^{\rm th}$-order near-integrable product formula between fragment groups $A$ and $B$ is given as:
    \begin{equation}
        \hat V_{2n,2n-2} = \hat S_{2n,A}(\delta/2)\times \hat S_{2n-2,B}(\delta)\times \hat S_{2n,A}(\delta/2)
    \end{equation}
    which achieves the accuracy of a $2n^{\rm th}$-order Trotter-Suzuki formula at the cost of a $(2n-2)^{\rm th}$-order one. This is especially advantageous when $|A|\ll|B|$, which holds for a broad class of relativistic systems, as we show in Appendix~\ref{app:trotter_error_optimizations} for a range of active space sizes. Here we partition the full X2C Hamiltonian into groups $A$ and $B$ as described above, together with a third group $C$ collecting the smallest residual tail terms. We then use a fourth-order near-integrable product formula, which takes the following form:
    \begin{equation}
        \hat V_{4,2}(\delta) = \hat S_{4,A}(\delta/2)\times \hat V_{2,B+C}(\delta)\times \hat S_{4,A}(\delta/2)\label{eq:near_integrable_formula_1}
    \end{equation}
    where the $B+C$ block is itself handled by a second-order near-integrable product formula, written as follows:
    \begin{equation}
        V_{2,B+C}(\delta) = \hat S_{1,B}(\delta/2)\hat S_{\rm qDRIFT,C}(\delta)\hat S^{\dg}_{1,B}(-\delta/2)\label{eq:near_integrable_formula_2}
    \end{equation}
    in which the group $C$ fragments are evolved with qDRIFT, whose cost is even lower. As a result, the dominant cost of implementation is the same as a second-order Trotter-Suzuki formula.
\item \textbf{Processing:} Near-integrability is not the only route to a smaller Trotter error in the effective Hamiltonian $\hat{H}_{\rm eff}$; a second option is to apply a similarity transform of the form:
    \begin{equation}
        \hat{U}(\delta) = e^{\hat{P}}e^{-i\delta \hat{H}_{\rm eff}}e^{-\hat{P}}
    \end{equation}
    This again exploits the known commutator structure of the product-formula error. The key difference is that it carries only a sub-leading constant gate cost, since it need be applied just once before and once after the time evolution with respect to the effective unitary, as follows:
    \begin{equation}
        [\hat{U}(\delta)]^N = e^{\hat{P}}e^{iN\delta \hat{H}_{\rm eff}}e^{-\hat{P}}~.
    \end{equation}
    At fourth-order, as shown in section~III.C of Ref.~\cite{casaressprint2026}, the following choice of the processor $P$:
    \begin{equation}
        \hat{P} = \gamma\delta^2\frac{[\hat{H}_A,\hat{H}_B]}{24}
    \end{equation}
    removes the $\mathcal{O}(\gamma\delta^3)$ nested commutators entirely and halves the $\mathcal{O}(\gamma^2\delta^3)$ ones. Since $\gamma\sim \delta$, this amounts to halving the fifth-order Trotter error,
    \begin{equation}
        \hat{H}_{\rm eff} = \delta(\hat{H}_A+\gamma\hat{H}_B)+\mathcal{O}(\delta^5)+\mathcal{O}(\gamma^2\delta^3)
    \end{equation}
    giving fourth-order accuracy at the cost of a second-order formula. Following the prescription of that reference, we implement the processor by repeated application of the Lie-Trotter product formula together with its time-reverse:
    \begin{equation}
        e^{P} \approx e^{i\frac{\gamma\delta}{\sqrt{24}}\hat{H}_B}e^{i\frac{\delta}{\sqrt{24}}\hat{H}_A}e^{-i\frac{\gamma\delta}{\sqrt{24}}\hat{H}_B}e^{-i\frac{\delta}{\sqrt{24}}\hat{H}_A}~.
    \end{equation}
    Provided the time evolution is long enough, the gate and qubit costs associated with processing remain negligible.
   \item \textbf{Randomization:} A crucial ingredient of SPRINT is the fragment randomization protocol. As it turns out, randomization at each Trotter step leads to a statistical cancellation among the nested commutators, particularly those of the form $[\cdots[\hat{H}^{(i)},\hat{H}^{(j)}]]$ in which the fragments $\hat{H}^{(i)}$ and $\hat{H}^{(j)}$ appear nowhere else in the nesting. If this is the case, then on average one expects such terms to cancel as $(1+\pi_{i,j})\big([\cdots[\hat{H}^{(i)},\hat{H}^{(j)}]]\big) = 0$, where $\pi_{i,j}$ is the permutation operator on the labels $i$ and $j$. Furthermore, this introduces no additional resource overhead. This may seem like a minor change, but in the non-relativistic case it yields a $\times 1.4$ reduction in the Toffoli count, as shown in section~IV.C of Ref.~\cite{casaressprint2026}. 

    \item \textbf{Tighter Trotter error:} Usually the Trotter error is calculated by bounding it from above with the spectral norm of a sum of commutators, as described in Refs.~\cite{Berry_2006,Childs_2021}. This crude bound follows from operator inequalities. It tends to severely overestimate the error, and with it the number of Trotter steps needed for a given time-evolution task. Directly computing the Trotter error from the effective Hamiltonian of the product formula avoids that overestimate, but quickly becomes computationally infeasible. We therefore adopt the theory and software developed in Ref.~\cite{Maxwell_2026}, which is provably polynomially more efficient and also yields much smaller values for the Trotter error itself. The basic idea behind their approach is that approximate time evolution under a precise Hamiltonian is the same as precise time evolution under an approximate Hamiltonian. The result responsible for the substantially smaller upper bound is Theorem 3 of the paper. Take an effective Hamiltonian $\hat{H}_{\rm eff}$ derived directly from a given product formula. Suppose it is related to the true Hamiltonian $\hat{H}$ by a bounded Hermitian error operator $\hat{\mathcal{E}}$ as:
    \begin{equation}
        \hat{H}_{\rm eff}= \hat{H}+\hat{\mathcal{E}}
    \end{equation}
    then the corresponding difference between the unitaries is given as:
    \begin{equation}
        \lim_{t\to \infty}\|(\hat{U}(t)-e^{it\hat{H}})|\Psi_n\rangle\| \leq \widetilde{\delta}^{d}\langle\Psi_n|\hat{\mathcal{E}}|\Psi_n\rangle
    \end{equation}
    where $|\Psi_n\rangle$ is the $n^{\rm th}$ eigenstate of $\hat{H}$ and $\widetilde{\delta}=\delta\cdot t^{-\frac{1}{d}}$. This has been shown to be a far tighter bound on the Trotter error than the traditional ones of Refs.~\cite{Berry_2006,Childs_2021}. The authors of Ref.~\cite{Maxwell_2026} also cut down the number of commutators that have to be evaluated, by working in a grouped Hall basis. At fourth order this brings the count to $\mathcal{O}(n^2)$, a substantial reduction from the $\mathcal{O}(n^5)$ scaling, where $n$ is the total number of fragments in the Hamiltonian.
    \end{itemize}
    \subsection{QROM for Trotter formulas} 
    \label{app:trotter_qrom_optimizations}
    We use a QROM implementation similar to the one in Ref.~\cite{casaressprint2026}. The crucial change is making it compatible with the double-phase trick of Ref.~\cite{fomichev2025}. In the latter, rather than compiling $\sigma_z\otimes\sigma_z$ rotations directly, which would amount to $2N^2-N$ rotations in total, the authors load the rotation angles via QROM. They exploit the fact that the $\sigma_z\otimes\sigma_z$ operators within a group of $n$ qubits are diagonal. In the computational basis $|z\rangle = |z_1\cdots z_n\rangle$ each Pauli operator satisfies $\sigma_{z,i}|z_i\rangle = e^{i\pi z_i}|z_i\rangle$, so the full rotation block implements:
    \begin{equation}
        \prod_{i<j}e^{i\theta_{ij}\sigma_{z,i}\sigma_{z,j}}|z\rangle = e^{i\varphi(z)}|z\rangle
    \end{equation}
    where 
    \begin{equation}
        \varphi(z) = \sum_{i<j}\theta_{ij}e^{i\pi(z_i+z_j)}
    \end{equation}
    This phase is then applied with a Gidney adder, using the phase-gradient state:
    \begin{equation}
        |\varphi_b\rangle = \frac{1}{\sqrt{2^b}}\sum_{k=0}^{2^b-1} e^{-2\pi ik/2^b}|k\rangle
    \end{equation}
    for the $b$-bit representation of $\varphi(z)$. So instead of loading $n(n-1)/2$ individual rotations, one computes $2^n$ phases $\varphi(z)$ and loads them using QROM. Because the phases are symmetric under the parity of the bit strings $\{z_i\}$, only $2^{n-1}$ of them need to be computed. As a result, the QROM cost for a single controlled application of the unitary is:
    \begin{equation}
        C_{\rm QROM}(n,b) = \min_{k,k'}\left(\frac{2^{n-1}}{k}+\frac{2^{n-1}}{k'}+2b(k-1)+k'+b\right)~.
    \end{equation}
\begin{figure}[!ht]
\captionsetup{
        font=small,
        justification=raggedright,
        singlelinecheck=false
    }
\centering
% Cached from qrom_trotter_circuit.tex; its render_*.tex file rebuilds the PDF.
\includegraphics[width=0.7\linewidth]{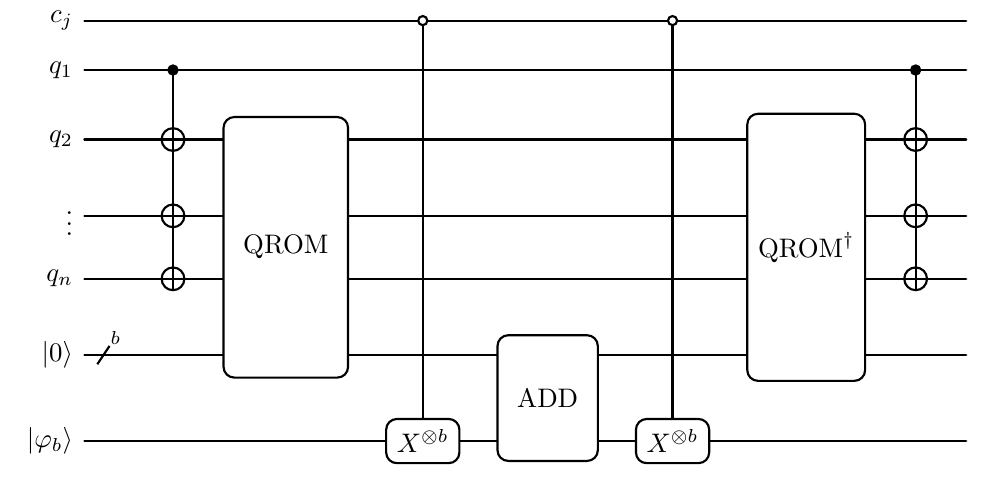}
\caption{QROM-based implementation of the diagonal rotation block augmented with the double-phase trick. The CNOT gates canonicalize the system register, after which the QROM loads the cumulative phase into a $b$-qubit ancilla. The Gidney adder $\rm ADD$ applies this phase through the phase-gradient state $\ket{\varphi_b}$. The two open-controlled $X^{\otimes b}$ layers act when $c_j=0$, converting addition into subtraction, while the $c_j=1$ branch performs addition. The resulting operation is $\ket{0}\!\bra{0}_{c_j}\otimes U^\dagger+\ket{1}\!\bra{1}_{c_j}\otimes U$. Finally, the QROM and CNOT gates are uncomputed.}
\label{fig:qrom_trotter_circuit}
\end{figure}
However, there is a further saving available. Instead of implementing $|0\rangle+e^{i\varphi(z)}|1\rangle$ with respect to a control qubit $c$, we implement $e^{-i\varphi(z)/2}|0\rangle+e^{i\varphi(z)/2}|1\rangle$, so that the relative phase accumulated over a full implementation cycle is still $e^{i\varphi(z)}$. This halves the bit precision required. But as shown in \Cref{fig:qrom_trotter_circuit}, it also converts a controlled Gidney adder gate to an uncontrolled one achieved by conjugating the Gidney adder gates \textbf{ADD} with the controlled NOT gates ($\textbf{X}$-gates) and thus reducing the associated cost by $b-1$. The final QROM cost is then
  \begin{equation}
        C^{\rm DP}_{\rm QROM}(n,b) = \min_{k,k'}\left(\frac{2^{n-1}}{k}+\frac{2^{n-1}}{k'}+2(b-1)(k-1)+k'+b-1\right)~.
    \end{equation}
    Compared to the baseline cost of $bn(n-1)/2$, the QROM approach above yields a significant saving in the Toffoli count.
\subsection{CDF optimal cutoff selection}
\label{app:cdf_optimal_cutoffs}
We determine the outer CDF rank from the energy convergence of a family of
\ce{U2} active-space Hamiltonians. Throughout, we retain only the
electron-repulsion integrals of the spin-free sector, $G=\rm SF$, and neglect
the two-electron spin-orbit contributions. For a rank-$L$
reconstruction $g_{\mathbb{C}-\rm CDF}^{(L)}$, we monitor
\begin{equation}
    \eps_{\mathbb{C}-\rm CDF}(L)
    =
    \left|
    E\!\left[h,g_{\mathbb{C}-\rm CDF}^{(L)}\right]
    -
    E[h,g]
    \right|~,
    \label{eq:cdf_cutoff_energy_error}
\end{equation}
where the one-body tensor, electron number, and active space are held fixed.
This is the relevant stopping criterion because a small tensor residual does
not by itself guarantee a small energy error. Increasing $L$, on the other
hand, lengthens every product-formula segment and enlarges the fragment data
tables, besides introducing additional commutator channels. The useful
operating point is therefore the smallest size-scaled rank that reliably
brings $\eps_{\mathbb{C}-\rm CDF}(L)$ below the desired accuracy.

\begin{figure*}[h!]
    \centering
     \captionsetup{
        font=small,
        justification=raggedright,
        singlelinecheck=false
    }
    \begin{subfigure}[t]{0.49\textwidth}
        \centering
        \includegraphics[width=\linewidth]{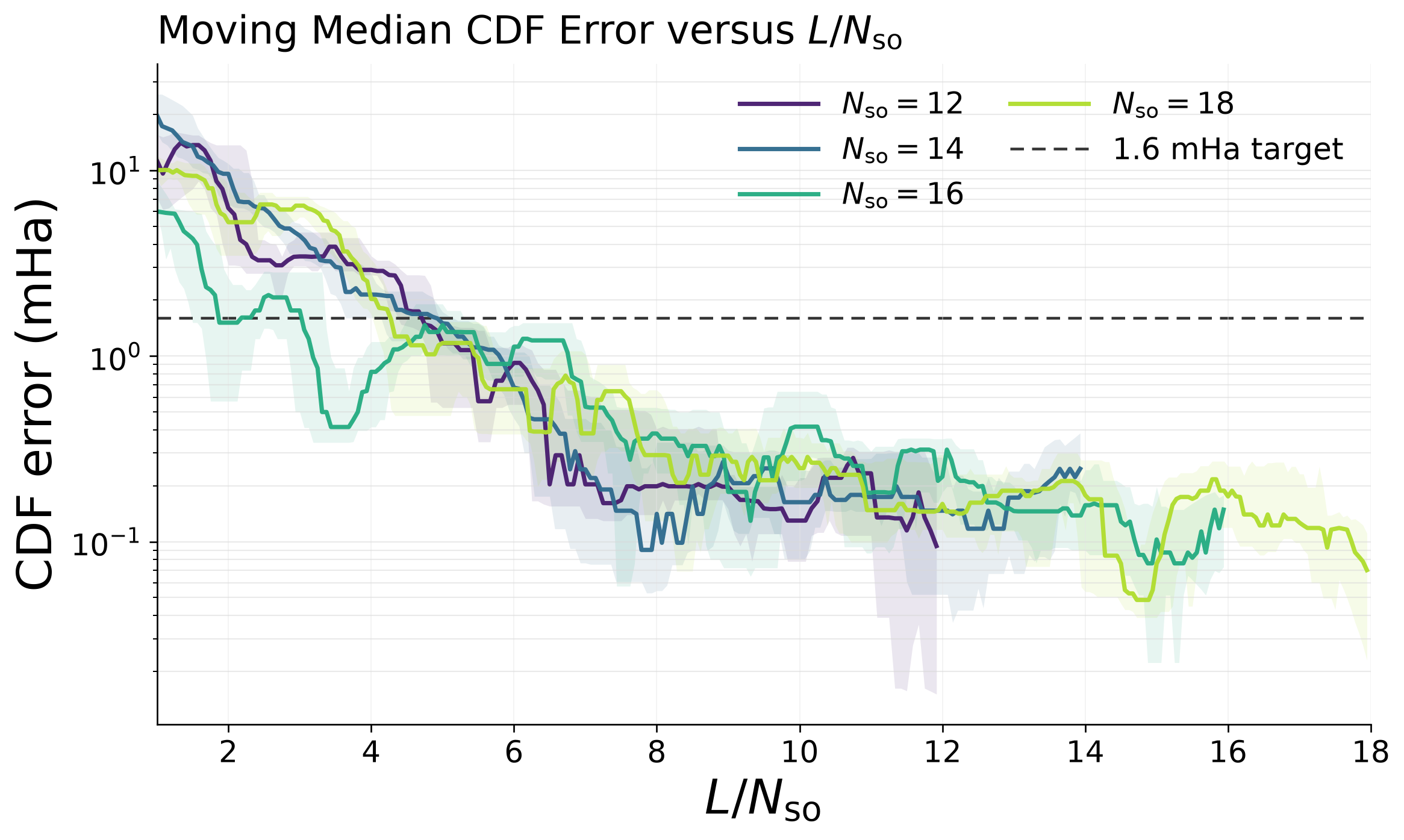}
        \caption{CDF convergence across complete active-space scans.}
        \label{fig:cdf_scaled_convergence}
    \end{subfigure}
    \hfill
    \begin{subfigure}[t]{0.49\textwidth}
        \centering
        \includegraphics[width=\linewidth]{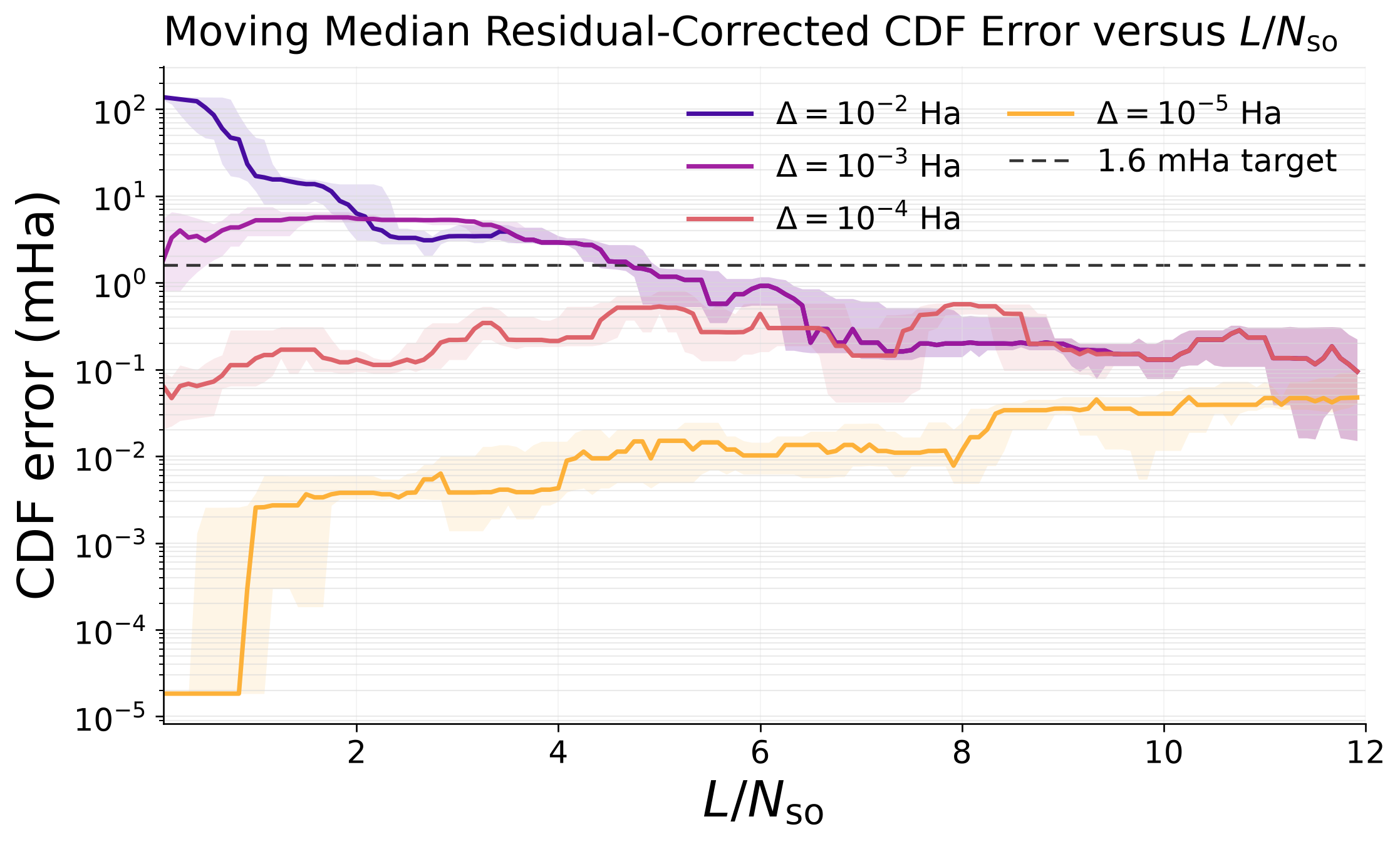}
        \caption{Effect of restoring the thresholded $N_{\rm so}=12$ residual.}
        \label{fig:cdf_residual_cutoff_convergence}
    \end{subfigure}
    \caption{\small Selection of the CDF outer-rank cutoff for the \ce{U2}
    Hamiltonian. The solid lines are centered moving medians, and the shaded
    regions are the corresponding local interquartile ranges.  Panel (a) compares the uncorrected CDF energy error for four
    active spaces. Panel (b) shows the error after entries of the CDF residual
    above the indicated threshold $\Delta$ are restored.}
    \label{fig:cdf_cutoff_selection}
\end{figure*}
To obtain \Cref{fig:cdf_scaled_convergence}, we form the leading
$N_{\rm so}=12,14,16,$ and $18$ active spaces from the same \ce{U2}
integral data. For $N_{\rm so}=12$, the 12-electron sector
contains only the fully occupied determinant and the energies are exact,
whereas the larger active spaces use the fixed DMRG protocol employed in the
main calculation.

The raw energy error is not monotone in $L$, even though the CDF tensor
residual generally decreases. We therefore use a local summary rather than
selecting a favorable isolated crossing of the target. At every plotted value
$x_i=L_i/N_{\rm so}$, the solid line is the median of all errors satisfying
$|x_j-x_i|\leq0.5$, and the lower and upper edges of the band are the
corresponding 25th and 75th percentiles. The fixed window in $L/N_{\rm so}$
makes the smoothing comparable across active-space sizes. Near
$L/N_{\rm so}=6$, the median errors for all four active spaces lie between
$0.66$ and $1.12$~mHa, and even their upper quartiles lie between $0.86$ and
$1.46$~mHa. The curves have therefore entered the sub-$1.6$~mHa regime by
this point. Increasing the rank further can continue to reduce the error, but
it is no longer required to reach the target. We consequently adopt
\begin{equation}
    L=6N_{\rm so}
    \label{eq:cdf_outer_rank_choice}
\end{equation}
as a conservative, size-extensive operating point.

The second diagnostic asks whether the remaining factorization bias is better
handled by adding more CDF fragments or by retaining a sparse part of the
residual. Using the same deterministic optimization parameters as before, we
form for the $N_{\rm so}=12$ fit
\begin{equation}
    R^{(L)}=g-g_{\mathbb{C}-\rm CDF}^{(L)}~,\qquad
    g_{\rm corr}^{(L,\Delta)}
    =
    g_{\mathbb{C}-\rm CDF}^{(L)}+\mathcal{T}_{\Delta}\!\left[R^{(L)}\right]~,
    \label{eq:cdf_thresholded_residual}
\end{equation}
where $\mathcal{T}_{\Delta}$ retains entries with
$|R_{pqrs}^{(L)}|\geq\Delta$ for
$\Delta=10^{-2},10^{-3},10^{-4},$ and $10^{-5}$~Ha. We evaluate every prefix
$L=1,\ldots,143$. Since this fixed-particle-number sector is
one-dimensional, all energies in \Cref{fig:cdf_residual_cutoff_convergence}
are exact and carry no DMRG approximation. We then apply the same
moving-median and interquartile construction used in
\Cref{fig:cdf_scaled_convergence}. Around $L/N_{\rm so}=6$, the median errors
are approximately $0.92$, $0.92$, $0.44$, and $0.010$~mHa for the four
thresholds, respectively. A modest thresholded correction, therefore, recovers
much of the accuracy that would otherwise require extending the deterministic
factorization. These observations determine the representation used in
Section~\ref{sec:mr_cdf_sprint}.
\subsection{Grouping strategy for the \ce{U2} dimer}
\label{app:trotter_error_optimizations}

\begin{figure*}[h!]
    \centering
    \captionsetup{
        font=small,
        justification=raggedright,
        singlelinecheck=false
    }
    \begin{subfigure}[t]{0.49\textwidth}
        \centering
        \includegraphics[width=\linewidth]{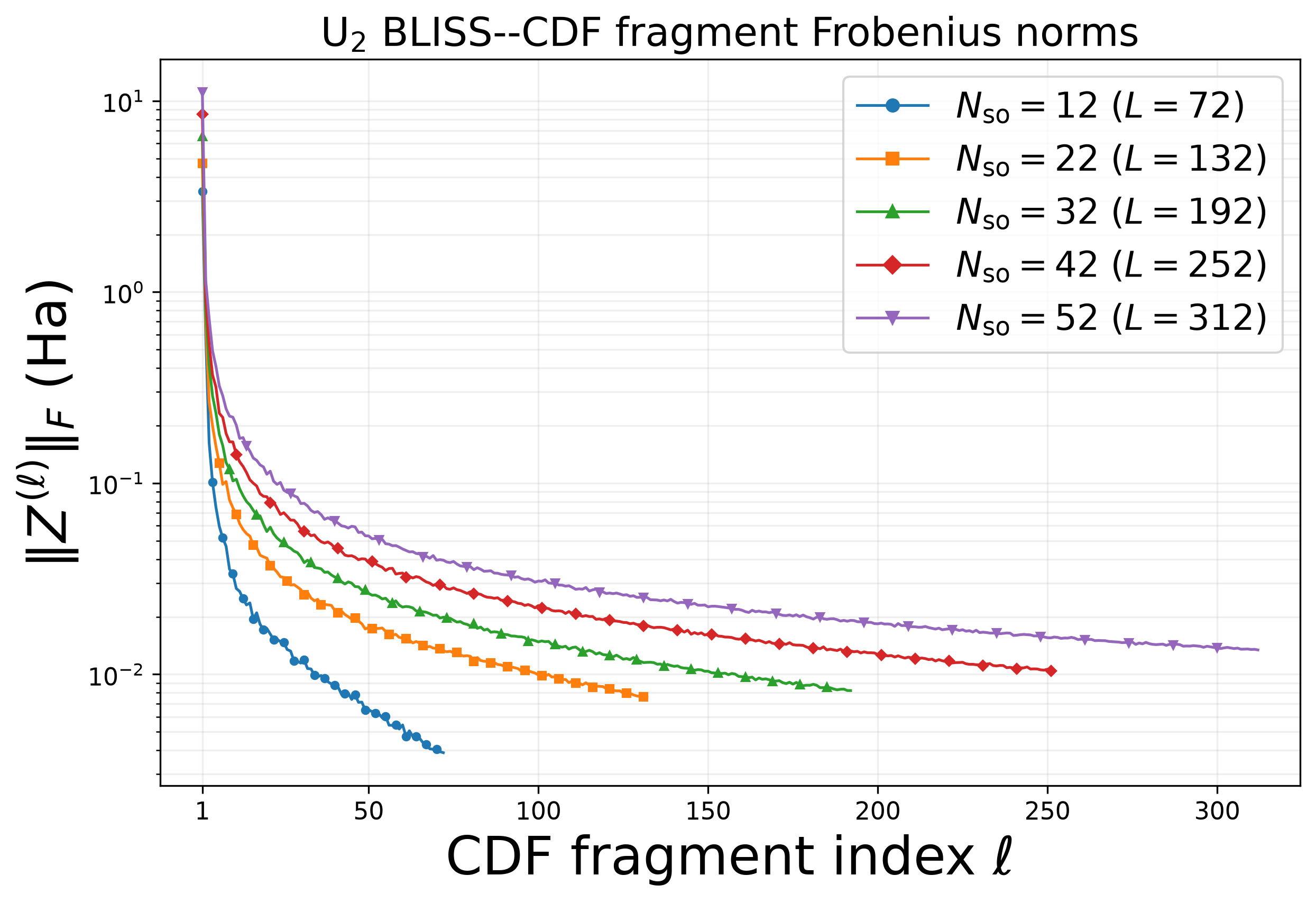}
        \caption{Core norms across the five \ce{U2} active spaces.}
        \label{fig:u2-cdf-frobenius-scaling}
    \end{subfigure}
    \hfill
    \begin{subfigure}[t]{0.49\textwidth}
        \centering
        \includegraphics[width=\linewidth]{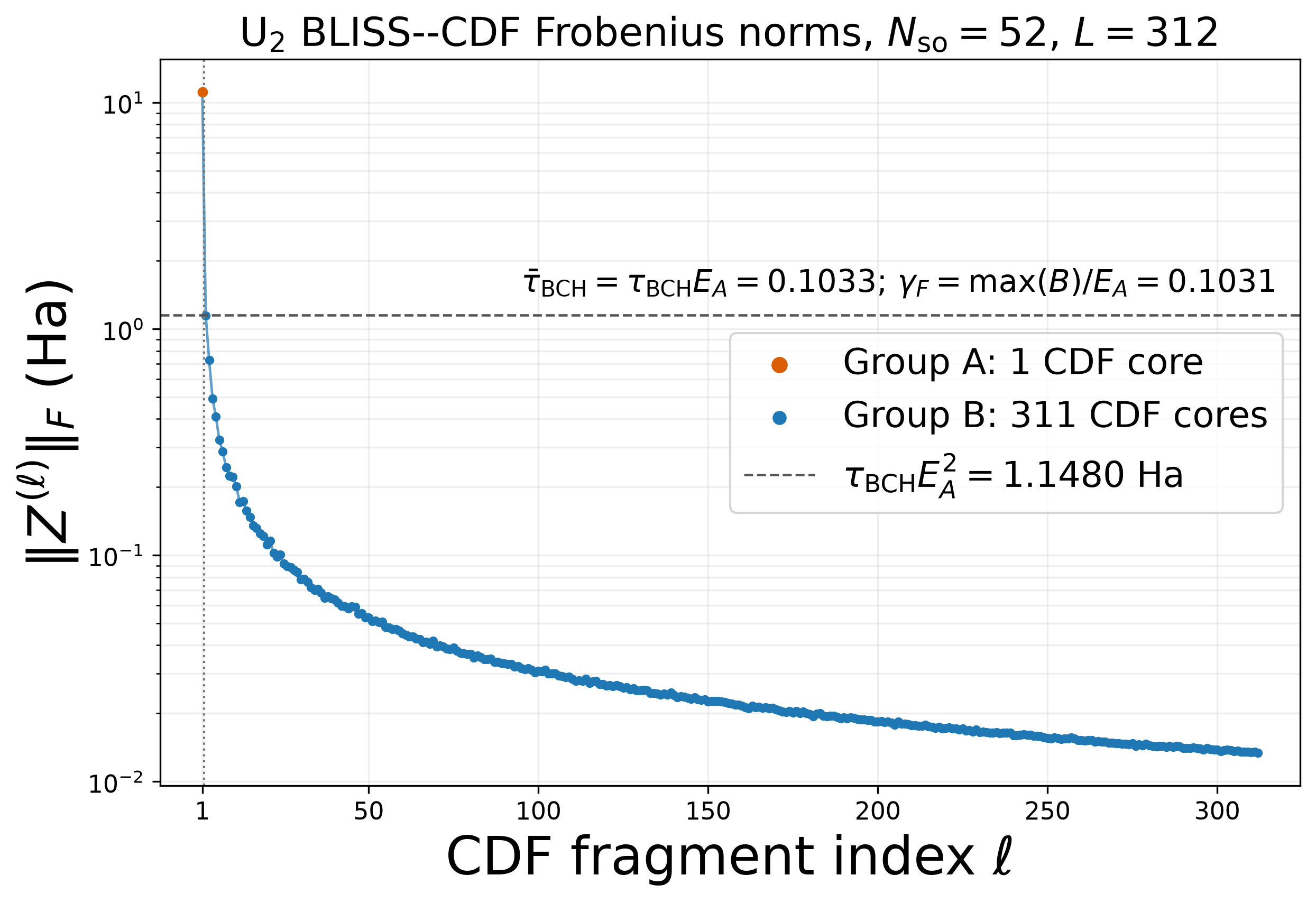}
        \caption{SPRINT group-$A$--$B$ split at $N_{\rm so}=52$.}
        \label{fig:u2-n52-cdf-grouping}
    \end{subfigure}
    \caption{\small
    Frobenius norms $\|Z^{(\ell)}\|_F$ of the BLISS--CDF cores of the
    \ce{U2} Hamiltonian. Panel (a) covers the five active spaces at
    $L=6N_{\rm so}$. Each displays a dominant leading core, a rapid initial
    decrease, and a long weak tail. Panel (b) shows the $\mathbb{C}$-PRINT grouping for
    $N_{\rm so}=52$, where group $A$ contains the one body piece and the CDF core $\ell=1$ (orange) and
    group $B$ the remaining cores $\ell=2,\ldots,312$ (blue). The one-body
    term is also assigned to group $A$ but is not plotted. The dashed line is
    the $\mathbb{C}$-PRINT-matched tail scale $\tau_{\rm BCH}E_A^2=1.1480$~Ha.}
    \label{fig:u2-cdf-frobenius}
\end{figure*}
To fix the $A$--$B$ partition of Section~\ref{sec:mr_cdf_sprint}, we evaluate
the Frobenius norm of every BLISS--CDF core,
\begin{equation}
    \|Z^{(\ell)}\|_F
    =
    \left(
        \sum_{pq}
        \left|Z_{pq}^{(\ell)}\right|^2
    \right)^{1/2}~.
\end{equation}
This is an inexpensive empirical proxy for the scale of each factorized
fragment, although it does not by itself bound the nested commutators that
govern the product-formula error. All five active spaces show the same
qualitative hierarchy, as \Cref{fig:u2-cdf-frobenius-scaling} makes clear: one
dominant CDF core, a steep initial decrease, and a long slowly decaying tail.
Following the construction of Ref.~\cite{casaressprint2026}, we partition the
$N_{\rm so}=52$, $L=312$ Hamiltonian as
\begin{align}
    \hat{H}_A &=
    \hat{H}_{\rm 1b}+\hat{H}^{(1)}~,\\
    \hat{H}_B &=
    \sum_{\ell=2}^{312}\hat{H}^{(\ell)}~.
\end{align}
Group $A$ therefore holds two deterministic terms, the one-body term and the
leading CDF fragment, while group $B$ holds the remaining 311 CDF fragments.
\jn{efour}This is the concrete $\mathbb{C}$-PRINT choice $\hat{H}_A=\hat{H}_{\rm 1b}+\hat{H}^{(1)}$
introduced above, with the one-body term written out separately so that $\ell$
counts CDF cores from one, as on the horizontal axis of
\Cref{fig:u2-n52-cdf-grouping}.

Comparing the scale separation against the timestep requires both quantities in
the same dimensionless normalization. The dominant group-$A$ energy scale is set by the
one-body term,
$
    E_A
    =
    \|Z^{(0)}\|_F
    =
    11.1169~{\rm Ha}~,
$
and the largest group-$B$ core has norm
$
    E_B
    =
    \max_{\ell\in B}\|Z^{(\ell)}\|_F
    =
    1.14584~{\rm Ha}~.
$
Referred to the one-body term, the Frobenius realization of the $\mathbb{C}$-PRINT scale
parameter is
\begin{equation}
    \gamma_F
    =
    \frac{E_B}{E_A}
    =
    \frac{1.1458}{11.1169}
    =
    0.1031~.
\end{equation}
The physical BCH timestep obtained from the total Hamiltonian one-norm is
$
    \tau_{\rm BCH}
    =
    0.0093~{\rm Ha}^{-1}~.
$
The $\mathbb{C}$-PRINT comparison $\gamma\sim\tau$ presumes that the dominant Hamiltonian
scale has been normalized to unity, so the timestep to compare against is
\begin{equation}
    \overline{\tau}_{\rm BCH}
    =
    \tau_{\rm BCH}E_A
    =
    0.1033~.
\end{equation}
The two scales agree closely, $\gamma_F/\overline{\tau}_{\rm BCH}=0.99810$, a
discrepancy of roughly $0.2\%$. Equivalently, the group-$B$ threshold implied
by $\gamma_F=\overline{\tau}_{\rm BCH}$ is
\begin{equation}
    E_B^{\rm target}
    =
    \overline{\tau}_{\rm BCH}E_A
    =
    \tau_{\rm BCH}E_A^{2}
    =
    1.1480~{\rm Ha}~,
\end{equation}
which sits just above the observed $E_B$ and is the dashed line in
\Cref{fig:u2-n52-cdf-grouping}.

This agreement of scales motivates the near-integrable $\mathbb{C}$-PRINT partition, but
the Frobenius norms remain empirical proxies, and $\gamma_F$ is referred to the
one-body term rather than to the smallest norm in group $A$. We therefore
determine the final accuracy from the explicit state-specific BCH calculation
of Section~\ref{sec:sprint_error_compilation}, which uses this same
one-body-plus-leading-CDF group $A$.

\section{Review of quantum phase estimation methods}
\label{app:quantum_phase_estimation}
Section~\ref{sec:gsee} pairs each simulation method with a phase-estimation protocol. With qubitization we use coherent QPE, which is standard~\cite{nielsen2010quantum,LeeTHC2021}, and all we take from it is the query count of Eq.~\eqref{eq:circuit_depth} in Section~\ref{sec:qpe_protocols} and the $\ceil{\log_2\mathcal{I}}$ readout qubits. Here we review the other two protocols: iterative QPE, used with $\mathbb{C}$-PRINT, and robust phase estimation, used with randomized Pauli evolution. Both use a single ancilla qubit instead of a readout register. Iterative QPE measures the phase one bit per round. Robust phase estimation reconstructs it from repeated Hadamard tests at evolution times that double each round, so its cost depends on how many repetitions each time needs.
\subsection{Iterative QPE}
\label{app:iterative_qpe}
Iterative QPE, which also goes by the name iterative phase estimation algorithm (IPEA), comes in many versions \cite{Kitaev1995QuantumMeasurements, GriffithsNiu1996SemiclassicalQFT, AspuruGuzik2005MolecularEnergies, Dobsicek2007IterativeQPE, Higgins2007EntanglementFree, Higgins2009NonadaptivePhaseEstimation, Svore2014FasterPhaseEstimation, Kimmel2015RobustPhaseEstimation, Kimmel2021RobustPhaseEstimationErratum, WiebeGranade2016BayesianPhaseEstimation, Yamamoto2024BayesianQPE}. The one we use for our $\mathbb{C}$-PRINT-based Trotter ground-state energy estimation is the bitwise semiclassical IPEA, first introduced in Refs.~\cite{AspuruGuzik2005MolecularEnergies, Dobsicek2007IterativeQPE}. The key distinction from coherent QPE lies in how the phase is read out. Rather than computing it coherently across a multiqubit register and measuring once at the end, we extract it bit by bit, using a single ancilla and one measurement per round. This removes the ancilla register that the QFT would otherwise need, at the cost of a longer circuit and more wallclock time. For the application we are concerned with, that increase is only marginal, while the qubit savings are substantial.
\begin{figure}[h!]
  \captionsetup{
        font=small,
        justification=raggedright,
        singlelinecheck=false
    }
% Cached from iqpe_circuit.tex; render_iqpe_circuit.tex rebuilds the PDF.
  \centerline{\includegraphics[width=0.6\linewidth]{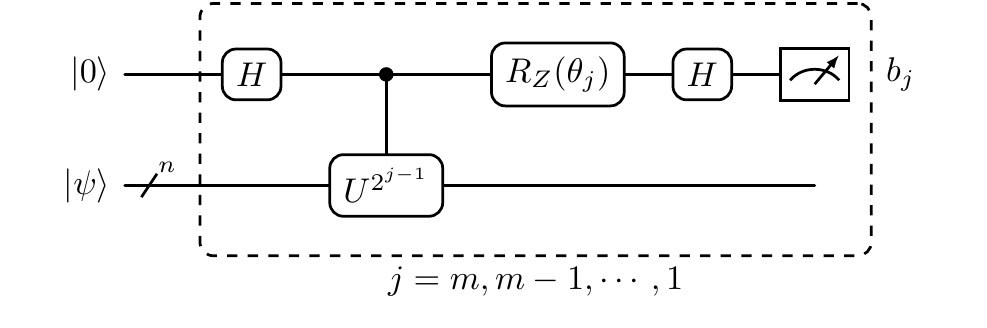}}
  \caption{Iterative quantum phase estimation. A single ancilla is reused over
  $m$ rounds $j=m,m-1,\ldots,1$, which run from the least to the most
  significant bit of the phase. Round $j$ applies $U^{2^{j-1}}$ controlled on
  the ancilla and then rotates by the angle $\theta_j$, which is fixed
  classically by the bits $b_{j+1},\ldots,b_m$ measured in the preceding rounds,
  and returns the bit $b_j$. The system register is held in $\ket{\psi}$
  throughout, so only one ancilla qubit is ever required.}
  \label{fig:iqpe_circuit}
\end{figure}
We start from an $m$-bit representation of the phase $\varphi = 0.b_1b_2\dots b_m\dots$, with $b_1$ the most significant bit. To estimate $m$ bits, IPEA runs over $j=m,m-1,\dots,1$. Each round first prepares one ancilla in $|+\rangle$ via a Hadamard gate, and then applies the controlled-$\hat{U}^{2^{j-1}}$ operation, whose phase kickback leaves:
\begin{equation}
    |\Psi\rangle = \frac{|0\rangle+e^{2\pi i2^{j-1}\varphi}|1\rangle}{\sqrt{2}}
\end{equation}
\jn{fexp}where, modulo integers,
\begin{equation}
    2^{j-1}\varphi = \frac{b_j}{2}+\frac{b_{j+1}}{4}+\frac{b_{j+2}}{8}+\dots+\frac{b_m}{2^{m-j+1}}
\end{equation}
This carries an extra relative phase of $2\pi(\frac{b_j}{2}+\frac{b_{j+1}}{4}+\frac{b_{j+2}}{8}+\dots)$. Because IPEA runs from $j=m$ down to $j=1$, those bits have already been measured, so the rotation gate $R_{Z}(\theta_j)$ removes them and leaves the desired state:
\begin{equation}
    |\tilde{\Psi}\rangle = \frac{|0\rangle+e^{\pi ib_j}|1\rangle}{\sqrt{2}}.
\end{equation}
A final Hadamard on this state, followed by a measurement of the ancilla, returns the bit $b_j$. One such round is summarized by the dashed box in \Cref{fig:iqpe_circuit}. Resetting the ancilla frees it to repeat the same steps for every remaining round $j$. This produces the same joint phase-estimate distribution as the coherent QPE case:
\begin{equation}
    P(y) = \left[\frac{\sin(\pi2^m\delta\varphi)}{2^m\sin{(\pi\delta\varphi)}}\right]^2~,\qquad~\delta\varphi=\varphi-\frac{y}{2^m}~.
\end{equation}
For an exact $m=n$-bit phase every bit is deterministic. \jn{fpad}When the phase is not an exact $n$-bit number, extra rounds are needed. As in coherent QPE~\cite{nielsen2010quantum}, obtaining the phase to $n$ bits with probability at least $1-\delta_{\rm fail}$ requires
\begin{equation}
m= n + \left\lceil \log\left(2 + \frac{1}{2\delta_{\rm fail}}\right) \right\rceil.\label{eq:bit_precision_error}
\end{equation}
\jn{fm}The circuit depth for iterative QPE goes as $2^m-1$, where for ground-state energy estimation at precision $\eps_{\rm QPE}$ we take $m=\ceil{\log_2{\mathcal{I}}}$, with $\mathcal{I}$ as given in Eq.~\eqref{eq:circuit_depth}.
\subsection{Robust phase estimation}
\label{app:pauli_rpe}
\begin{figure}[h!]
  \captionsetup{
        font=small,
        justification=raggedright,
        singlelinecheck=false
    }
  % Cached from rpe_circuit.tex; render_rpe_circuit.tex rebuilds the PDF.
  \centerline{\includegraphics[width=0.6\linewidth]{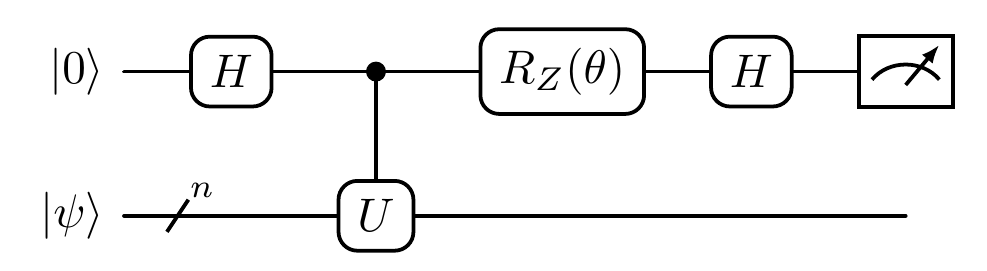}}
  \caption{Hadamard test underlying robust phase estimation, following
  Ref.~\cite{Gunther2026}. Setting $\theta=0$ measures the $X$ quadrature, and setting $\theta=-\pi/2$ measures the $Y$ quadrature.}
  \label{fig:rpe_circuit}
\end{figure}

For randomized Pauli evolution we use the standard robust phase estimation protocol~\cite{Kimmel2015RobustPhaseEstimation}, as described by G\"unther et al.~\cite{Gunther2026}. At each evolution time $t_m=2^m\delta$, two sets of Hadamard tests, one for each quadrature, estimate the signal $g_m=\langle X\rangle_m+i\langle Y\rangle_m$ (Fig.~\ref{fig:rpe_circuit}). Each test starts with a fresh preparation of the reference state and an independently sampled evolution circuit. For ideal evolution of an eigenstate with energy $E$, $g_m=e^{-iEt_m}$, so the measured phase determines $E$ modulo $2\pi/t_m$. At the shortest time we use the principal value of the phase. Each time we double the evolution time, we select the energy consistent with the measured phase that is closest to the preceding estimate. The estimate at the longest evolution time is the reported energy. The number of repetitions at each evolution time is given in Appendix~\ref{sec:u2_pauli_resources} for both partial randomization and qDRIFT.

\section{Numerical details of the \ce{U2} resource estimates}
\label{app:qre_details}
In this section, we expand on the results presented in Section~\ref{sec:applications}. In particular, we look at the numerical details of how the quantum resource estimation is carried out for each of the three techniques: qubitization with $\mathbb{C}$-XDF, randomized Pauli evolution, and $\mathbb{C}$-PRINT. For each of them we go through the optimization strategy for the various simulation errors and parameters, and discuss in depth how we arrive at the optimal resource estimates. Many of the techniques used here build on the theoretical foundations fleshed out in Section~\ref{sec:gsee} and on the algorithmic framework devised in Section~\ref{sec:quantum_algos}. 
\subsection{State preparation cost}
\label{app:qre_state_prep}
We estimate the state-preparation cost with the sequential canonical-MPS construction of Ref.~\cite{Fomichev2023}, evaluating its Toffoli cost from the cut-by-cut bond dimensions $\chi_j$ rather than from a single maximum bond dimension. We use previously stated converged DMRG results with multiple sweeps whose maximum bond dimension is $\chi_{\rm max} = 500$.
Each relativistic MPS site represents the occupation of one complex spinor and therefore has local dimension $d=2$, rather than the $d=4$ spatial-orbital representation commonly used in non-relativistic DMRG.
We allocate a provisional global synthesis allowance $D_{\rm synth}=10^{-2}$ uniformly over the $M_{\rm rot}=332{,}860$ elementary rotations obtained by counting the two controlled state preparations per reflection in that construction.
This fixes $b=\lceil\log_2(M_{\rm rot}/D_{\rm synth})\rceil=25$ bits, corresponding to a per-rotation error of $2^{-25}=2.98\times10^{-8}$ and an additive synthesis bound $M_{\rm rot}2^{-b}=9.920\times10^{-3}$ on the trace distance between the synthesized state and the ideal MPS.
Padding each non-power-of-two output dimension $d\chi_j$ to a register of $\lceil\log_2(d\chi_j)\rceil$ qubits, this gives $T_{\rm state-prep}=1.23\times10^{8}$ Toffoli gates, paid once per QPE execution.
As discussed in Section~\ref{sec:gsee}, this synthesis error enters the success-probability budget rather than the additive energy-error budget.
With $p_{\chi} = |c_{\chi}|^2$ the overlap of the classical MPS with the ground state, the synthesized state satisfies $p_{\rm true}\geq p_{\chi}-9.920\times10^{-3}$, so rotation synthesis lowers this weight by at most 0.992 $\%$.
The per-run QPE success probability correspondingly obeys $p_{\rm success}\geq s_{\rm QPE}\,(p_{\chi}-9.920\times10^{-3})$, where $s_{\rm QPE}$ is the probability that a single run returns an estimate within the target accuracy when the input lies in the target ground-state subspace.
Our current MPS data do not yet determine $p_{\chi}$, so we quote no numerical success probability, and the reported resources are single-run costs that exclude any repetition overhead.
A higher-$\chi$ reference or a low-energy spectral-weight calculation is still needed to certify $p_{\chi}$. This is therefore a conservative state-preparation cost per QPE run, rather than an end-to-end estimate accounting for the prepared state’s spectral overlap and the resulting single-run QPE success probability. The numbers above are for the reference state used with the BLISS--$\mathbb{C}$-XDF and BLISS--$\mathbb{C}$-CDF Hamiltonians, where the single state preparation changes the total Toffoli count only at subleading order (Section~\ref{sec:u2_qre}). The randomized Pauli methods use the reference state in the orbital-optimized basis, which has a different bond profile. The same procedure gives $M_{\rm rot}=404{,}598$ and $b=26$, a synthesis bound of $6.03\times10^{-3}$, and $T_{\rm state-prep}=1.51\times10^{8}$ Toffoli gates. These methods prepare the state once per Hadamard test, so state preparation is a large part of their total cost (Table~\ref{tab:u2_method_comparison}). The preparation acts on the 52 system qubits and uses one control qubit for the reflections, a $b$-bit angle register, a $b$-bit phase-gradient register and $b-1$ carry qubits. The bond index is held on system qubits whose sites have not yet been prepared, and the lookup that loads the angles uses the carry qubits as its workspace. With the phase-estimation control qubit this is $52+1+2b+(b-1)+1$ logical qubits (which is 128 for $b=25$ and 131 for $b=26$).
\subsection{Qubitization}
\label{sec:u2_qubitization_resources}
\subsubsection{Optimal factorization protocol}
We examine a series of $N_e=12$ active spaces for the \ce{U2} dimer, with $N_{\rm so}$ ranging from 12 to 52 in steps of 10. Using the relativistic active-space construction described at the beginning of Section \ref{sec:applications}, we follow the prescription of the previous subsection and optimize the cost function $F_{\rho}$ over $(\boldsymbol{\eta},\boldsymbol{\nu})$ at fixed tolerance $\boldsymbol{\delta}$. The optimization is carried out using the \textsc{\textsc{jax}} and \textsc{optax} \cite{deepmind2020jax} libraries in Python. We restrict the search in $\boldsymbol{\delta}$ space to the line $\delta_{\rm rank}=\delta_{\rm leaf}=\delta$, sampling 20 values in $[10^{-1},10^{-6}]$~a.u. The final resource estimates are only weakly sensitive to this restriction. For example, polynomial paths in $\boldsymbol{\delta}$ space up to degree four change the Toffoli count by only $1\%$--$5\%$ and leave the qubit count unchanged. To optimize the $(\boldsymbol{\eta},\boldsymbol{\nu})$ parameter space, we take $\rho=4.00\times 10^{-9}$~Ha and run 500 optimization steps with a learning rate of $2\times 10^{-3}$. The resulting Hamiltonians are then used to compute the DMRG ground state and energy with the \texttt{DMRGDriver} class in the \textsc{pyblock2} library \cite{zhai2023block2}. For each active space and each value of $\delta$, we compute the $\mathbb{C}$-XDF DMRG energy $E_{\rm DMRG}^{\mathbb{C}-\text{XDF}}(\delta)$ from the factorized two-body integrals, together with the DMRG energy of the unfactorized Hamiltonian, $E_{\rm DMRG}$. The DMRG schedule consists of 20 sweeps. The first two use a bond dimension of 250 and noise tolerances of $10^{-4}$ and $10^{-5}$, respectively. From the third sweep onward, the bond dimension is increased to 500 and the noise is set to zero. The global DMRG convergence threshold is the \textsc{pyblock2} default of $10^{-8}$~Ha between consecutive sweeps, while the local Davidson squared-residual threshold is tightened to $10^{-10}$.

\begin{table}[h!]
\centering
\begin{threeparttable}
\caption{BLISS--$\mathbb{C}$-XDF factorization analysis for the \ce{U2} active spaces.}
\label{tab:u2_qre_factorization}
\begin{tabular}{cccccc}
\toprule
spinors
& Tolerance (a.u.)
& $\eps_{\mathbb{C}-\text{XDF}}$ (mHa)
& $\lambda^{\rm BLISS}$ (Ha)
& $\Xi$
& $R$ \\
$N_{\rm so}$ & $\delta$ & & & & \\
\midrule
12 & $\mathbf{7\times10^{-5}}$    & 0.51  &  6.38 &  6  &  95 \\
22 & $\mathbf{1.21\times10^{-4}}$ & 0.49  & 12.40 & 10  & 160 \\
32 & $\mathbf{1.83\times10^{-4}}$ & 0.55  & 17.80 & 15  & 195 \\
42 & $\mathbf{1.71\times10^{-4}}$ & 0.59  & 28.50 & 19  & 247 \\
\addlinespace
52 & $\mathbf{2.50\times10^{-4}}$ & 0.58  & 31.40 & 24  & 284 \\
52 & $5.00\times10^{-5}$          & 0.11  & 40.20 & 25  & 331 \\
52 & $1.00\times10^{-5}$          & 0.019 & 44.90 & 25  & 387 \\
\bottomrule
\end{tabular}
\begin{tablenotes}[flushleft]
\footnotesize
\item The factorization errors were obtained by log--log interpolation of
the available $N_{\rm so}=12,\cdots,32$ BLISS--$\mathbb{C}$-XDF--DMRG results and transferred to the other
active spaces under the assumption of a weak dependence on $N$.
The resource-selected tolerances $\delta^{*}$ are highlighted in bold.
The finer-tolerance rows are shown only for $N_{\rm so}=52$, for which the complete
five-tolerance factorization scan was performed.
Here $\Xi$ is the average inner rank defined in Eq. \eqref{eq:qrom_data_size} and $R$ is the retained outer rank.
\end{tablenotes}
\end{threeparttable}
\end{table}

Integrals smaller than $10^{-12}$~Ha are omitted from the MPO, and the internal MPS truncation floor is set to the \textsc{pyblock2} default of $10^{-20}$. In every case considered, the desired convergence was reached within 15 sweeps. We then plot $|E_{\rm DMRG}-E_{\rm DMRG}^{\mathbb{C}-\text{XDF}}(\delta)|$ for the 20 values of $\delta\in[10^{-1},10^{-6}]$~a.u. and active spaces from $N_{\rm so} =12$ to $N_{\rm so} =32$.
\\
\begin{figure}[ht!]
    \captionsetup{
        font=small,
        justification=raggedright,
        singlelinecheck=false
    }
    \centering

    \begin{subfigure}[b]{0.7\textwidth}
        \centering
        \includegraphics[width=\textwidth]{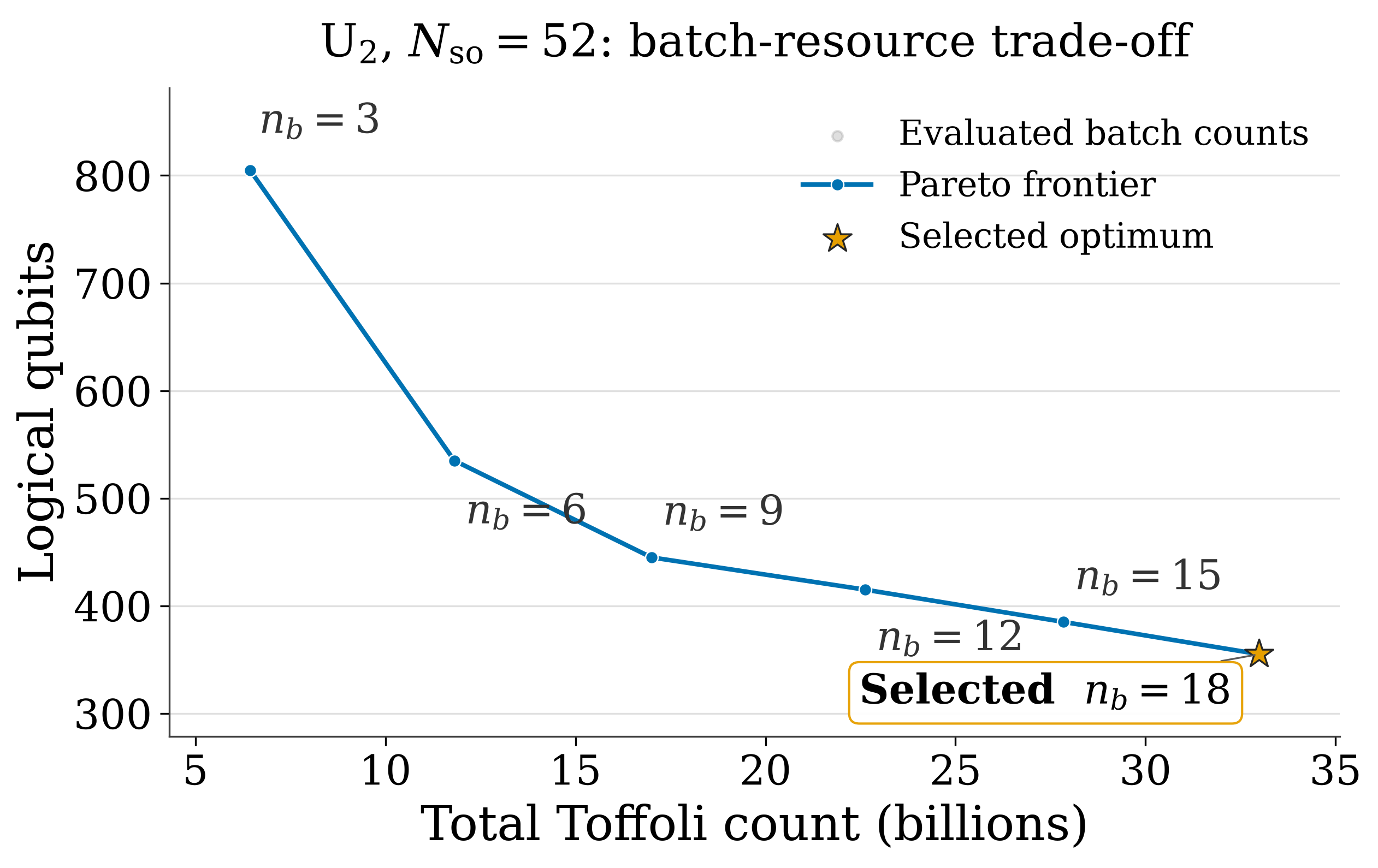}
        \caption{For the selected batch counts
        $n_b=3,6,9,12,15,18$, all allowed six-component QROM tuples are
        evaluated. The blue curve traces the resulting Pareto frontier, while
        the outlined point marks the selected $n_b=18$ solution.}
        \label{fig:batch-search}
    \end{subfigure}
    \hfill
    \begin{subfigure}[b]{0.7\textwidth}
        \centering
        \includegraphics[width=\textwidth]{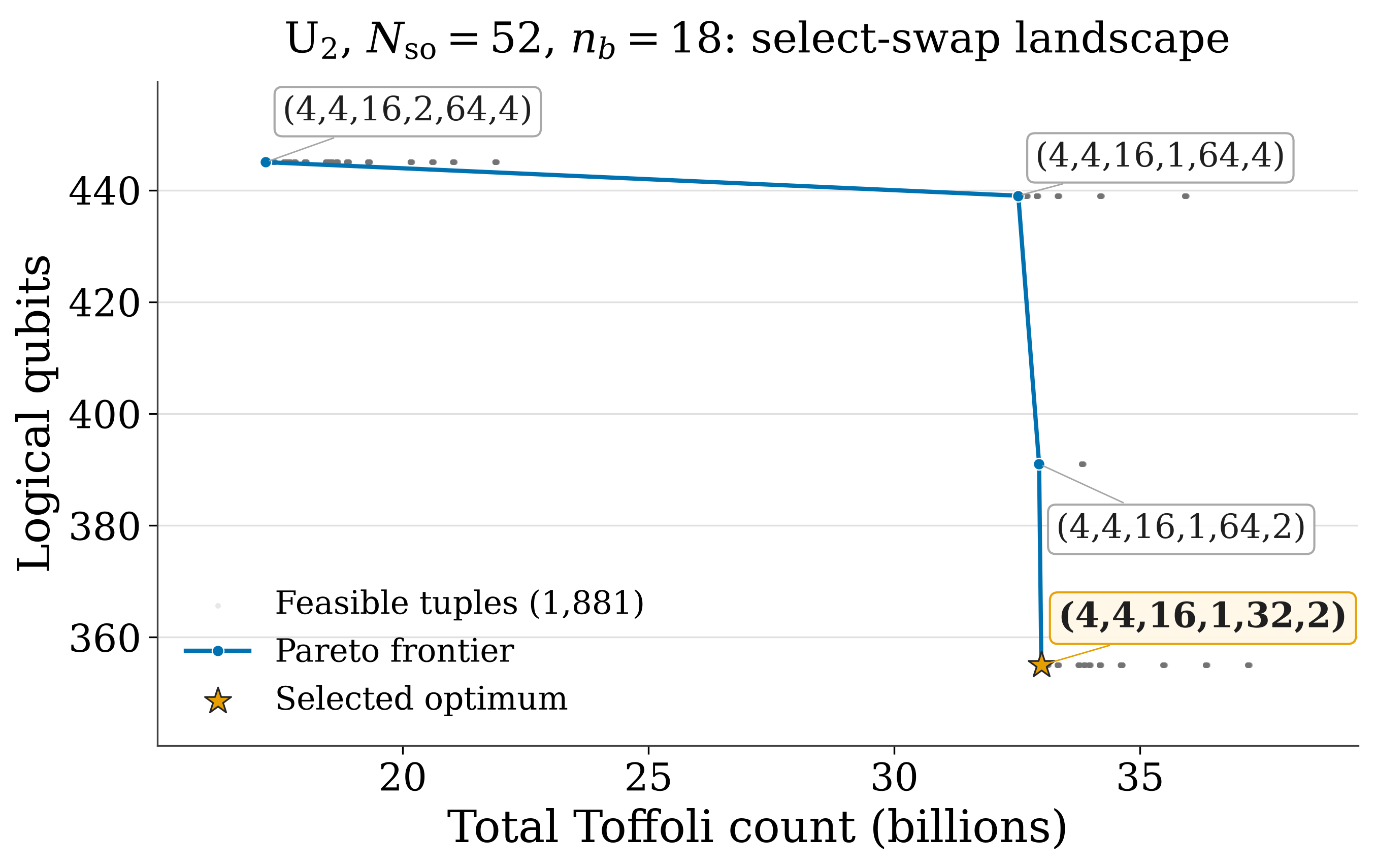}
        \caption{Select--swap resources at fixed $n_b=18$. Gray points show
        the distinct feasible tuple outcomes, while the blue curve traces their
        Pareto frontier. Labels give
        $\boldsymbol{k}=(k_{\rm prepare},k_{\rm offset},k_{\rm alias},
        k_{\rm rotation},k_{\rm coefficient},k_{\rm keep})$;
        the orange point is the qubit-first optimum.}
        \label{fig:select-swap-search}
    \end{subfigure}

    \caption{QROM batching and select--swap optimization for the $N_{\rm so}=52$
    BLISS--$\mathbb{C}$-XDF Hamiltonian at
    $\delta^{*}=2.50\times10^{-4}$. Precision parameters are determined using
    $b_r=7$ and $\eps_{\rm QROM}=0.132\,\mathrm{mHa}$. Configurations are
    selected by minimizing logical qubits first and total Toffolis second,
    subject to $T_{\rm max}\leq10^{11}$.}
    \label{fig:batch-select-swap-search}
\end{figure}
The cutoff $\delta^{*}$ required to achieve a target accuracy $\eps_{\mathbb{C}-\text{XDF}}$ exhibits a sufficiently smooth dependence on the active-space size and broadly increases with $N$. We use this trend to extrapolate $\delta^{*}$ at $N_{\rm so}=52$ for several choices of $\eps_{\mathbb{C}-\text{XDF}}$. The resulting tolerances determine the one-norm $\lambda$, the inner rank $\Xi$, and the outer rank $R$. The results for the active spaces considered here are collected in Table~\ref{tab:u2_qre_factorization}.

\begin{table}[ht!]
\captionsetup{
        font=small,
        justification=raggedright,
        singlelinecheck=false
    }
\centering
\begin{threeparttable}
\caption{\small Batch-dependent resources for the $N_{\rm so}=52$ active space.\normalsize}
\label{tab:u2_n52_batch_resources}
\small
\begin{tabular}{@{}rrr@{}}
\toprule
Number of batches & Logical qubits & Total Toffolis \\
\midrule
 3 & 805 & $6.44\times10^{9}$  \\
 6 & 535 & $1.18\times10^{10}$ \\
 9 & 445 & $1.70\times10^{10}$ \\
12 & 415 & $2.26\times10^{10}$ \\
15 & 385 & $2.78\times10^{10}$ \\
18 & 355 & $3.30\times10^{10}$ \\
\bottomrule
\end{tabular}
\begin{tablenotes}[flushleft]
\footnotesize
\item These estimates use
$\delta_{\rm leaf}=\delta_{\rm rank}=2.50\times10^{-4}$,
$\rho=4.00\times10^{-9}\,\mathrm{Ha}$, and
$\eps_{\rm QROM}
=\eps_{\rm target}-\eps_{\rm QPE}-\eps_{\mathbb{C}-\text{XDF}}
=0.132$ mHa.
For $N_{\rm so}=52$, $\aleph=21$, $\beth=30$,
$\eps_{\mathbb{C}-\text{XDF}}=0.581$ mHa, and
$\eps_{\rm QPE}=0.887$ mHa.
The totals also include one MPS state-preparation operation with bond
dimension $\chi=500$. Its Toffoli cost is
$T_{\rm state~prep}=1.23\times10^{8}$.
\end{tablenotes}
\end{threeparttable}
\end{table}
\subsubsection{Optimal QRO(A)M}
\label{sec:qroam_optimization}
We employ two optimization strategies concerning the QRO(A)M subroutines of the block-encoding circuit in \cref{fig:select_circuit}. The first is to batch the Givens rotations in the circuit, following Ref.~\cite{Caesura_2025}. The point is to cut the qubit count of \select, particularly in the angle-loading step, at the expense of extra Toffolis. Rather than loading every Givens angle in superposition into its own temporary register with a single controlled QROM, the angles are loaded in batches, which uses more QROM calls and therefore more Toffolis. Concretely, loading $\ceil{\frac{n}{2}}-1$ Givens angles with one QROM call, which takes an $n$-qubit register, can instead be done with $\ceil{\frac{n}{n_b}}$ qubits by using $n_b$ QROM calls in $n_b$ batches for $n_b\leq n$. The batch count $n_b$ is then a free parameter that substantially reduces the qubit cost of the $\mathbb{C}$-XDF circuit for the X2C Hamiltonian. Details of the batching construction are in Section~IV of Ref.~\cite{Caesura_2025}.

The second concerns the QROM subroutines used in both \prep and \select within the qubitized walk operator. We use a select-swap variant of QROM, denoted QRO(A)M, which trades auxiliary work qubits and controlled SWAP operations for a lower Toffoli cost. These work wires can often be borrowed from registers that remain idle during the corresponding \prep or \select operation, thereby limiting the increase in the total qubit count. The additional workspace allows data to be loaded in blocks, with the block size controlling the trade-off between QROM lookups and controlled SWAPs. We parameterize this trade-off by a QRO(A)M parameter $k$ for each of the preparation, offset, alias, rotation, coefficient, and keep steps in the block-encoding circuit in \cref{fig:select_circuit}. Further details of these techniques are given in Refs.~\cite{Low2018,Berry2019}.
\subsubsection{Resource estimates}
Using these two optimization tricks we minimize the logical-qubit count. Based on the BLISS--DMRG analysis described in Section \ref{sec:gsee}, we restrict the search to $\delta^{*}\leq 2.50\times 10^{-4}$~a.u., since tolerances in this range give factorization errors well below the desired chemical accuracy of $1.60$~mHa. For each tolerance, we compute the ranks and the number of QPE queries, $\frac{\pi\lambda}{2\eps_{\rm QPE}}$, and then perform an exhaustive lexicographic search over the number of angle batches and the six independent select--swap QRO(A)M parameters introduced in the previous subsection. We choose the finite-precision parameters entering the QROM-based state preparation and rotation synthesis according to the conservative bounds of Ref.~\cite{LeeTHC2021}:
\begin{equation}
    \beth  = \ceil{5.652+\log\left(\frac{N_{\rm so}\lambda}{\eps_{\rm QROM}}\right)}~,\qquad
    \aleph = \ceil{2.5+\log\left(\frac{\lambda}{\eps_{\rm QROM}}\right)}
    \label{eq:qrom_precision_formulas}
\end{equation}
The factor of two appearing in the denominator of the non-relativistic expression for $\beth$ is deliberately absent here. In the spinor basis, each orbital rotation acts on all $N_{\rm so}$ spinors rather than on $N$ orbitals within a single spin sector, thereby doubling the number of rotational degrees of freedom. Following the same prescription, we set $b_r=7$, which is sufficient for the amplitude-amplification rotations, and take $\aleph_1=\aleph_2=\aleph$. Since the qubit count behaves sensitively with respect to the bit-precision parameters, we add the errors linearly while retaining the previous QPE and $\mathbb{C}$-XDF allocations. Thus,
$\eps_{\rm QROM}
=\eps_{\rm target}-\eps_{\rm QPE}-\eps_{\mathbb{C}-\text{XDF}}
=0.132$~mHa.
The optimal tolerance, batch count $n_b$, and QRO(A)M parameters $\boldsymbol{k}$ are selected by minimizing the logical-qubit count first and the total Toffoli count second, subject to a budget of $10^{11}$ Toffoli gates.
\begin{table*}[h!]
\centering
\begin{threeparttable}
\caption{\small Quantum resources for BLISS--$\mathbb{C}$-XDF qubitized
simulation of $\ce{U2}$.\normalsize}
\label{tab:u2_qubitization_resources}
\small
\begin{tabular}{@{}cccrr@{}}
\toprule
$N_{\rm so}$ & Batches & QROM $\boldsymbol{k}$ tuple
& Logical qubits & Total Toffolis\\
\midrule
12 & 4  & $(2,\,2,\,8,\,1,\,32,\,2)$
   & 270 & $2.06\times10^{8}$\\
22 & 8  & $(2,\,2,\,16,\,1,\,32,\,2)$
   & 300 & $2.05\times10^{9}$\\
32 & 11 & $(2,\,2,\,16,\,1,\,32,\,2)$
   & 315 & $4.64\times10^{9}$\\
42 & 14 & $(4,\,4,\,16,\,1,\,32,\,2)$
   & 339 & $1.86\times10^{10}$\\
52 & 18 & $(4,\,4,\,16,\,1,\,32,\,2)$
   & 355 & $3.30\times10^{10}$\\
\bottomrule
\end{tabular}
\begin{tablenotes}[flushleft]
\footnotesize
\item The tuple ordering is
$(k_{\rm prepare},k_{\rm offset},k_{\rm alias},k_{\rm rotation},
k_{\rm coefficient},k_{\rm keep})$.
The calculations use $\eps_{\rm QROM}=0.132$~mHa,
$\eps_{\mathbb{C}-\text{XDF}}=0.581$~mHa, and
$\eps_{\rm QPE}=0.887$~mHa, which add linearly to
$\eps_{\rm target}=1.60$~mHa.
The precisions $\beth$ and $\aleph$ are chosen according to
Eq.~\eqref{eq:qrom_precision_formulas}.
The BLISS shift uses $\rho=4.00\times10^{-9}\,\mathrm{Ha}$ and
$\delta_{\mathrm{leaf}}=\delta_{\mathrm{rank}}=2.50\times10^{-4}$~a.u.
The total additionally includes one MPS state-preparation operation.
\end{tablenotes}
\end{threeparttable}
\end{table*}
For the $\ce{U2}$, we choose $\beth=30$ and $\aleph=21$ and fix the factorization tolerance at $\delta^*=2.50\times10^{-4}$~a.u. Table~\ref{tab:u2_n52_batch_resources} reports the optimized resource counts for several choices of $n_b$, with the QRO(A)M parameters reoptimized at each batch count. Using fewer batches reduces the Toffoli count but requires larger rotation-angle loading registers. Across the full parameter space, the qubit-first objective selects $n_b=18$ and $\boldsymbol{k}=(4,\,4,\,16,\,1,\,32,\,2)$. This configuration achieves the smallest logical-qubit count with a maximum ceiling of $T_{\rm max}=10^{11}$ for the total Toffoli gates; among configurations with the same qubit count, the select--swap search identifies the QRO(A)M parameters with the lowest Toffoli cost. The complete batching and select--swap search is summarized in \Cref{fig:batch-select-swap-search}. The cost of state preparation as per the method described in Appendix \ref{app:qre_state_prep} is $1.23\times 10^8$ Toffolis.

Finally, the resource estimates for the different \ce{U2} active spaces are given in Table~\ref{tab:u2_qubitization_resources}. The computationally demanding $N_{\rm so}=52$ active space can be simulated using 355 logical qubits and $3.30\times10^{10}$ Toffoli gates. Relative to the unoptimized baseline without BLISS, QROM batching, or select--swap, this configuration reduces the logical-qubit count by nearly a factor of five, at the cost of a fifteenfold increase in the total Toffoli count.
\subsection{Randomized Pauli evolution}
\label{sec:u2_pauli_resources}
For the 12-electron, 52-spinor \ce{U2} active space, the Boettger X2C Hamiltonian contained $4{,}602{,}505$ nonidentity Pauli strings after BLISS and orbital optimization.
We ordered the strings by decreasing coefficient magnitude $\lvert h_\ell\rvert$ and used this ordering for the symmetric second-order product formula.

For this ordering, the leading Trotter error in the ground-state energy is $\delta^2\langle\Psi_0|\hat B|\Psi_0\rangle$, where $|\Psi_0\rangle$ is the ground state and
\begin{equation}
    \hat B = \sum_{\ell}\left(\frac{[[\hat H_{>\ell},\hat H_\ell],\hat H_{>\ell}]}{12} + \frac{[[\hat H_{>\ell},\hat H_\ell],\hat H_\ell]}{24}\right)~, \qquad \hat H_\ell = h_\ell\hat P_\ell~, \qquad \hat H_{>\ell} = \sum_{k>\ell}\hat H_k~.
    \label{eq:pauli_trotter_operator}
\end{equation}%
Following G\"unther et al.~\cite{Gunther2026}, we used the coefficient of this fully deterministic formula for the partially randomized circuit.
We write $\langle\Psi_0|\hat B|\Psi_0\rangle = B_1 + B_2$ for the contributions of the first and second commutators.
We evaluated both using a DMRG wavefunction of bond dimension 500 in the full active space, the same maximum bond dimension as in Appendix~\ref{app:qre_state_prep}.
The second contribution depends only on expectation values of single Pauli strings, and summing it over all terms gave $B_2 = -0.0098~\mathrm{Ha}^3$.
The part of the first contribution in which both factors of $\hat H_{>\ell}$ supply the same string has the same form and was also summed over all terms.
Evaluating the rest of it for every term with DMRG would have been prohibitively expensive, so we computed only the 256 terms with the largest $\lvert h_\ell\rvert$ in full and sampled from the terms after them.
The smallest $4{,}087{,}946$ terms contribute at most $8\times10^{-5}~\mathrm{Ha}^3$ in total, well below the sampling error, and were left out.
From the $514{,}303$ terms in between we took 448 random draws (432 distinct terms), organized by coefficient magnitude, with the number of draws set by the available computing time.
Extrapolating the sample to the terms that were not drawn gave $B_1 = +0.0096\pm0.0007~\mathrm{Ha}^3$, where the uncertainty is the sampling standard error.
The two contributions have opposite signs and nearly cancel, and their sum, $-0.0002\pm0.0007~\mathrm{Ha}^3$, is smaller than its sampling error.
We therefore did not use the signed sum, and took $C_\text{gs} = \lvert B_1\rvert + \lvert B_2\rvert = 0.0193~\mathrm{Ha}^3$, rounded up to $0.02~\mathrm{Ha}^3$, as a conservative value in Eq.~\eqref{eq:pauli_ground_state_bias}.
The standard error accounts for sampling only.
It excludes the error of the DMRG wavefunction as an approximation to the ground state and the error from MPS compression when evaluating the DMRG contributions.
We defer a signed estimate of the coefficient and its validation to future work.

The search in Section~\ref{sec:Pauli_error_compilation} gave a Trotter error fraction $x=0.3646$ and a timestep $\delta=0.17078~\mathrm{Ha}^{-1}$.
We selected the $L_D=63{,}096$ terms with the largest coefficient magnitudes for the deterministic arm and rounded their full-step rotation angles to $n_{\max}=16$ bits.
The remaining terms and the rounding residuals gave a randomized one-norm of $\lambda_R=23.775~\mathrm{Ha}$.
Within each bit plane, we grouped at most 12 mutually commuting, independent Pauli strings.
In each deterministic half step, 83,293 rotations across the bit planes formed 6,956 groups, with a mean of 11.97 rotations per group, at a cost of $T_D = 1.82\times10^{5}$ Toffoli gates.
In the randomized arm we used a common angle of $\pi/2^{15}$ for the leading-order rotations.
One timestep of evolution under $\hat H_R$ used $\lambda_R\delta/\tan(\pi/2^{15}) \approx 42{,}351$ rotations.
With a cap of 10 rotations per group, the sampled groups had a mean size of 4.62, at a cost of $T_R = 1.62\times10^{5}$ Toffoli gates per timestep.
The deterministic half steps shared a 17-qubit phase-gradient register across all bit planes, and the randomized arm used two 15-qubit phase-gradient registers.
The deterministic and randomized groups ran one after another, so they shared one workspace, sized for the deterministic groups, of 11 Hamming-weight qubits and 16 carry qubits.
With the 52 system qubits, the control qubit and the three phase-gradient registers, the evolution circuit used $52+1+17+2\times15+11+16=127$ logical qubits, fewer than the 131 needed to prepare the reference state (Appendix~\ref{app:qre_state_prep}).

The evolution Toffoli count follows the finite sum of G\"unther et al.~\cite{Gunther2026}.
With the double-sided construction of Appendix~\ref{app:pauli_circuit_optimizations}, one Hadamard test at $t_m=2^m\delta$ uses $2^m$ deterministic half steps and $2^m$ timesteps of randomized evolution, so
\begin{equation}
    T_{\rm evol} = \sum_{m=0}^{M} 2N_m\,2^m\,(T_D+T_R)~, \qquad N_m = \left\lceil \frac{11+4(M-m)}{A_m^2} \right\rceil~,
    \label{eq:pauli_evolution_cost}
\end{equation}%
where $M=10$, $N_m$ is the number of repetitions per quadrature, given by this rule except where raised below, and $A_m$ is the attenuation of the signal by the randomized arm.
The total adds one state preparation for each of the $N_{\rm tests}=\sum_m 2N_m$ Hadamard tests.
In Ref.~\cite{Gunther2026} the number of sampled rotations at evolution time $t$ is $\kappa\lambda_R^2t^2$, which gives $A\geq e^{-1/\kappa}$, and a single $\kappa$ is chosen to minimize the cost.
We ranked candidate values of $x$, $L_D$ and $n_{\max}$ by evolution cost with that model, and its optimum for the selected setting was $\kappa=4.26$.
For the counts reported here we instead fixed the rotation angle $\phi=\pi/2^{15}$ in every round.
The number of sampled rotations at $t_m$ is then $\lambda_R t_m/\tan\phi$, which corresponds to $\kappa_m=1/(\lambda_R t_m\tan\phi)$, and we computed $A_m$ in each round from these rotations.
For \ce{U2}, $\kappa_m$ falls from $2.6\times10^{3}$ at $t_0$ to $2.5$ at $t_M$.

At the eleven evolution times $t_m=2^m\delta$, Eq.~\eqref{eq:pauli_evolution_cost} gave 25 repetitions per quadrature in the final round.
With this count, the maximum modeled root-mean-square energy error was $1.806~\mathrm{mHa}$, above the $1.6~\mathrm{mHa}$ target.
Increasing the count to 34 gave $1.574~\mathrm{mHa}$ over the 1,022 initial phases tested in $[-\pi/2,\pi/2]$ for the target eigenstate, allowing either sign of the modeled Trotter shift.
The resulting counts per quadrature were $(52,48,44,40,36,32,29,26,24,23,34)$ in order of increasing evolution time.
Measuring both quadratures therefore required the 776 state preparations reported in Table~\ref{tab:u2_method_comparison}.
With these counts the evolution required $4.13\times10^{10}$ Toffoli gates, and the longest controlled evolution $3.51\times10^{8}$.
Each state preparation cost $1.51\times10^{8}$ Toffoli gates (Appendix~\ref{app:qre_state_prep}), for a total of $1.58\times10^{11}$.

For qDRIFT, we sampled from the full Pauli expansion with one-norm $\lambda_P=84.61~\mathrm{Ha}$ at the same eleven evolution times.
We used a common rotation angle of $\pi/2^{16}$, with a final rotation through the remaining angle at each evolution time.
Evolution for a time $\delta$ sampled $301{,}448$ rotations, which formed groups with a mean size of 4.88 under the same cap of 10 and cost $1.17\times10^{6}$ Toffoli gates.
We evaluated the signal for a target eigenstate using the qDRIFT signal of G\"unther et al.~\cite{Gunther2026}, which accounts for both attenuation and phase bias.
In the first ten rounds, we used $65\%$ of the $N_m$ of Eq.~\eqref{eq:pauli_evolution_cost}, with the qDRIFT signal amplitude as $A_m$, rounded up to the next integer.
We used 30 repetitions per quadrature in the final round, giving 524 Hadamard tests in total.
The largest root-mean-square energy error over the 8,450 initial phases tested in $[-\pi/2,\pi/2]$ was $1.576~\mathrm{mHa}$.
The evolution required $1.10\times10^{11}$ Toffoli gates, the longest controlled evolution $1.19\times10^{9}$, and the total including state preparation $1.89\times10^{11}$.
The evolution circuit used a single 16-qubit phase-gradient register and 93 logical qubits in total, fewer than the 131 needed to prepare the reference state.

\subsection{$\mathbb{C}$-PRINT}
\label{sec:u2_sprint_resources}
\paragraph{Optimal error budget allocation:}
For the $\mathbb{C}$-PRINT calculation we use the same reference MPSs and state-preparation model as in Appendix~\ref{app:qre_state_prep}. The BLISS--$\mathbb{C}$-CDF factorization uses $L=6N_{\rm so}$ fragments (see Appendix \ref{app:cdf_optimal_cutoffs} for more details). We run 1000 CDF optimization steps and 500 BLISS steps, both with a learning rate of $10^{-3}$ and a single alternating sweep, taking $\rho=10^{-5}$ and a weighted one-norm penalty with $p=1$.

The residual-cutoff calculation evaluates 20 uniformly spaced values in
$
    2.5\times10^{-4}
    \leq
    \Delta
    \leq
    4.0\times10^{-4}~{\rm Ha}.
$
At every cutoff we record the retained tensor entries, the number of residual Pauli fragments, the deterministic CDF one-norm $\lambda_{\rm \mathbb{C}-CDF}$, the residual one-norm $\lambda_{\rm res}$, and the total one-norm
\begin{equation}
    \lambda_{\rm tot}
    =
    \lambda_{\rm \mathbb{C}-CDF}+\lambda_{\rm res}.
\end{equation}
We then reoptimize the complete QPE resource allocation independently for each cutoff, following the prescription of Section~\ref{sec:sprint_error_compilation}. This retains the largest residual correction for which the qDRIFT channel stays sub-leading in the gate count.
\begin{table*}[h!]
\captionsetup{
        font=small,
        justification=raggedright,
        singlelinecheck=false
    }
\centering
\begin{threeparttable}
\caption{\small Error budget allocation, in mHa, for the $N_{\rm so}=52$,
$L=312$ \ce{U2} Hamiltonian at the rounded jointly optimized operating point.}
\label{tab:u2_sprint_error_budget}
\setlength{\tabcolsep}{4pt}
\small
\begin{tabular*}{\textwidth}{@{\extracolsep{\fill}}cccccc@{}}
\toprule
$\eps_{\rm QPE}$ &
$\eps_{\rm Trot}$ &
$\eps_{\rm QROM}$ &
$\eps_{\rm qD}$ &
$\eps_{\rm syn}$ &
$\eps_{\rm total}$\\
\midrule
1.014 & 0.530 & 0.002 & 0.004 & 0.050 & 1.600\\
\bottomrule
\end{tabular*}
\begin{tablenotes}[flushleft]
\footnotesize
\item This provisional operating point uses the measured
$C_{2,\rm eff}=8.109\times10^{-5}~{\rm Ha}^{3}$ and the corrected
fifth-order contribution $C_{4,\rm eff}=5.112\times10^{-4}~{\rm Ha}^{5}$.
It also uses $\lambda_{\rm res}=0.050~{\rm Ha}$ and 2000 residual catalog
entries.
\end{tablenotes}
\end{threeparttable}
\end{table*}
Following the error budget of Eq.~\eqref{eq:sprint_error_budget}, we fix the rotation-synthesis contribution at $\eps_{\rm syn}=0.050$~mHa and jointly optimize the remaining $1.550$~mHa. The broad search uses 44 QPE allocations between 0.60 and $1.45$~mHa, 40 Trotter allocations between 0.03 and $0.65$~mHa, and 32 logarithmically spaced qDRIFT allocations between $10^{-5}$ and $0.20$~mHa, with QROM receiving the positive remainder. We then refine each variable on a 33-point grid around the lowest-cost solution. The resulting numerical optimum is given in Table~\ref{tab:u2_sprint_error_budget}.
\begin{table}[h!]
\centering
\begin{threeparttable}
\caption{\small Sensitivity of the projected $\mathbb{C}$-PRINT resources to the residual
Pauli one-norm.}
\label{tab:u2_sprint_residual_sensitivity}
\small
\begin{tabular}{@{}rrrrr@{}}
\toprule
$\lambda_{\rm res}$ (Ha)
& qDRIFT samples
& $T_{\rm qDRIFT}$
& qDRIFT fraction
& $T_{\rm evolution}$\\
\midrule
0.010 & $156{,}535$      & $5.64\times10^{6}$ & $0.0037\%$ & $1.53\times10^{11}$\\
0.025 & $971{,}118$      & $3.50\times10^{7}$ & $0.0228\%$ & $1.53\times10^{11}$\\
0.050 & $3{,}878{,}069$ & $1.40\times10^{8}$ & $0.0911\%$ & $1.53\times10^{11}$\\
0.100 & $15{,}505{,}866$ & $5.58\times10^{8}$ & $0.3634\%$ & $1.54\times10^{11}$\\
0.250 & $96{,}890{,}880$& $3.49\times10^{9}$ & $2.2284\%$ & $1.57\times10^{11}$\\
\bottomrule
\end{tabular}
\begin{tablenotes}[flushleft]
\footnotesize
\item The qDRIFT energy allocation is fixed at
$0.00400~{\rm mHa}$, and each sample costs $b=36$ Toffolis.
The sample count is obtained from the exact exponential channel bound with
fresh independent samples over the aggregate adaptive-QPE evolution time.
\end{tablenotes}
\end{threeparttable}
\end{table}
The residual one-norm controls whether the qDRIFT channel stays sub-leading. Table~\ref{tab:u2_sprint_residual_sensitivity} shows the dependence on $\lambda_{\rm res}$ at fixed error allocation. Enlarging the residual catalog at fixed $\lambda_{\rm res}$ and error allowance does not raise the quantum cost. The sample count instead scales approximately as $\lambda_{\rm res}^{2}$, so increasing $\lambda_{\rm res}$ from 0.05 to $0.10$~Ha raises the qDRIFT cost from $1.40\times10^{8}$ to $5.58\times10^{8}$ Toffolis. It is therefore the resulting qDRIFT cost, rather than the residual count alone, that should guide the choice of cutoff.
\paragraph{Trotter error and timestep computation:}
For the fragment grouping defined in Section~\ref{sec:mr_cdf_sprint}, the independently determined near-integrability parameter is $\gamma\simeq0.1031$, which is discussed in more detail in Appendix~\ref{app:trotter_error_optimizations}. The preliminary value
\begin{equation*}
    \overline{\tau}_{\rm BCH}
    =
    \tau_{\rm BCH}E_A=\frac{2\pi E_A}{\lambda_{\rm tot}}
    =
    0.1033
\end{equation*}
serves as a reference timestep for the local BCH diagnostic. The provisional production timestep $\tau_{\rm QRE}$ follows from the mixed model
$
    \eps_{\rm Trot}
    =
    C_{2,\rm eff}\tau_{\rm QRE}^{2}
    +
    C_{4,\rm eff}\tau_{\rm QRE}^{4}
$
 solving this yields the Trotter time step:
\begin{equation}
    \tau_{\rm QRE} = \sqrt{\frac{2\eps_{\rm Trot}}{C_{2,\rm eff}+\sqrt{C_{2, \rm eff}^2+4C_{4,\rm eff}\eps_{\rm Trot}}}}~.\label{eq:tau_qre}
\end{equation}
As introduced in Sections~\ref{sec:mr_cdf_sprint} and Appendix~\ref{app:trotter_sprint_optimizations}, we implement the near-integrable product formulas of Eqs.~\eqref{eq:near_integrable_formula_1} and~\eqref{eq:near_integrable_formula_2}. The $p^{\rm th}$-order Trotter-Suzuki product formula for a fragment group $G$ obeys:
\begin{equation}
    \log \hat S_{G,p} = -i\tau \hat H_{G}+\tau^p\hat E_{p,G}+\tau^{p+2}\hat E_{p+2,G}+\mathcal{O}(\tau^{p+4})
\end{equation}
while the BCH expansion of the composite formula we use reads:
\begin{equation}
    \log \hat{U}_{\rm BCH} :=  -i\tau\hat{H}_{\rm eff} = -i\tau \hat{H}+\tau^3\hat{Z}_3+\tau^5\hat{Z}_5+\mathcal{O}(\tau^7)
\end{equation}
where the leading third- and fifth-order exponents of our near-integrable formulas are:
\begin{align}
    \hat Z_{3} &= -\frac{1}{24}[\hat{H}_{B},[\hat{H}_{A},\hat{H}_{B}]]+\hat{E}_{3,B}\label{eq:algebraic_near_integrable_exponents_1}\\
    \hat Z_{5} &= \hat{Z}_5^{\rm exact}+\frac{1}{16}\hat{E}_{5,A}+\hat{E}_{5,B}+\hat{E}^{\rm coupling}_{5,AB}+\frac{1}{576}[\hat{X}^{\rm processor},\hat{H}_{A+B}]\label{eq:algebraic_near_integrable_exponents_2}
\end{align}
Here $\hat{Z}_5^{\rm exact}$ is the contribution one would obtain if $e^{i\tau A}$ and $e^{i\tau B}$ were known exactly, and $\hat{E}^{\rm coupling}_{5,AB}$ collects the fifth-order nested commutators generated by coupling between group $A$ and group $B$ fragments. The last term is the fifth-order contribution from processing, described in Appendix~\ref{app:trotter_sprint_optimizations}. Evaluating every commutator in these expansions is computationally expensive, so we importance-sample them following Ref.~\cite{Maxwell_2026}. At order $p+1$, the $k^{\rm th}$ nested commutator $C^{(k)}_p$, carrying BCH coefficient $c_k$, is drawn according to the score:
\begin{equation}
    s_k = |c_k|2^{p-1}\prod_{\ell\in \mathcal{L}(C^{(k)}_p)}w^{(k)}_{\ell}
\end{equation}
where $\mathcal{L}(C^{(k)}_p)$ is the corresponding set of labels, and the nested commutator is taken to have the form:
\begin{equation}
    \hat C^{(k)}_p = [\hat X_{k,1},[\hat X_{k,2},\cdots,[\hat X_{k,p-1},\hat X_{k,p}]\cdots]]~,
\end{equation}
where
\begin{equation}
    \hat X_{k,r} = \sum_{\ell}\beta_{kr\ell}\hat{\mathcal{H}}^{(k)}_{\ell}~,\qquad \hat{\mathcal{H}}^{(k)}_{\ell} = \sum_qh^{(k)}_{\ell q}\hat P_{\ell q}
\end{equation}
with $P_{\ell q}$ Pauli operators and one-norm weights:
\begin{equation}
    w^{(k)}_{\ell} := \|\hat{\mathcal{H}}^{(k)}_\ell\|_1 = \sum_{q}|h^{(k)}_{\ell q}|~.
\end{equation}
Commutators with larger $s_k$ are sampled first. This ordering is what forces the exponents to be reduced algebraically beforehand. Applied to the raw near-integrable formulas, the sampler drops long linear combinations of individually small terms, and it is exactly those combinations that cancel part of the larger contributions at higher $k$. Left uncancelled, the Trotter error need not converge. 

In practice, the randomization enters the estimate through the order in which the fragments are applied. An ordering $\pi\in S_{|A|}\times S_{|B|}$ permutes the fragments within groups $A$ and $B$ and thereby relabels every nested commutator, $\hat C^{(k)}_{p}\mapsto\pi\cdot\hat C^{(k)}_{p}$. For a fixed ordering, the sampled terms give the signed order-$p$ coefficient of the effective Hamiltonian,
\begin{equation}
    C^{(\pi)}_{p,\rm eff}(K) = \sum_{k=1}^{K}c_k\langle\Psi_0|\,\pi\cdot\hat{C}^{(k)}_{p}|\Psi_0\rangle~,
\end{equation}
evaluated in the DMRG ground state $|\Psi_0\rangle$ and truncated at the first $K$ terms of the importance ranking for that ordering. Following Ref.~\cite{casaressprint2026}, we fix a pool of $N_\pi$ orderings $\Pi=\{\pi_1,\dots,\pi_{N_\pi}\}$, ideally drawn i.i.d.\ from the uniform distribution on $S_{|A|}\times S_{|B|}$, and at each of the $r$ Trotter steps apply an ordering drawn uniformly at random from $\Pi$. To leading order in $\tau$, the energy error is set by the average of the signed coefficients over its steps, so that at leading order
\begin{equation}
    C_{p,\rm eff}(K) = \left|\sum_{\pi\in\Pi}\frac{n_\pi}{r}\,C^{(\pi)}_{p,\rm eff}(K)\right| \simeq \left|\mathbb{E}_{\boldsymbol{\pi}\sim \text{Unif}(\Pi)^{\otimes r}}\big[C^{(\pi)}_{p,\rm eff}(K)\big]\right|~,
\end{equation}
where $n_\pi$ is the number of steps that use $\pi$ and $\boldsymbol{\pi} := (\pi_1,\cdots,\pi_r)$ drawn at random from $\text{Unif}(\Pi)^{\otimes r}$. Given the number of Trotter steps $r$ is large enough than the above approaches:
\begin{equation}
    C_{p,\rm eff}(K) = \frac{1}{N_{\pi}}\left|\sum_{m=1}^{N_{\pi}}\,C^{(\pi_m)}_{p,\rm eff}(K)\right|~.
\end{equation}
Taking the absolute value after the average lets commutators that change sign under a relabeling cancel, which is the origin of the randomization gain as already described in Appendix~\ref{app:trotter_sprint_optimizations}. \jn{gtau}The resulting contribution to the Trotter error is $\tau_{\rm QRE}^{p}C_{p,\rm eff}$, as given in \ Eq.~\eqref{eq:tau_qre}. Because each ordering requires its own set of CDF-fragment MPO contractions, which can be computationally expensive, we restrict ourselves to $N_\pi=4$: the increasing fragment order, its reverse, and two uniformly random permutations. This is a finite approximation inspired by Ref. \cite{casaressprint2026}, not exactly matching the above mentioned full randomization protocol.

\begin{figure*}[h!]
    \centering
    \captionsetup{
        font=small,
        justification=raggedright,
        singlelinecheck=false
    }

    \begin{subfigure}[t]{0.49\textwidth}
        \centering
        \includegraphics[width=\linewidth]{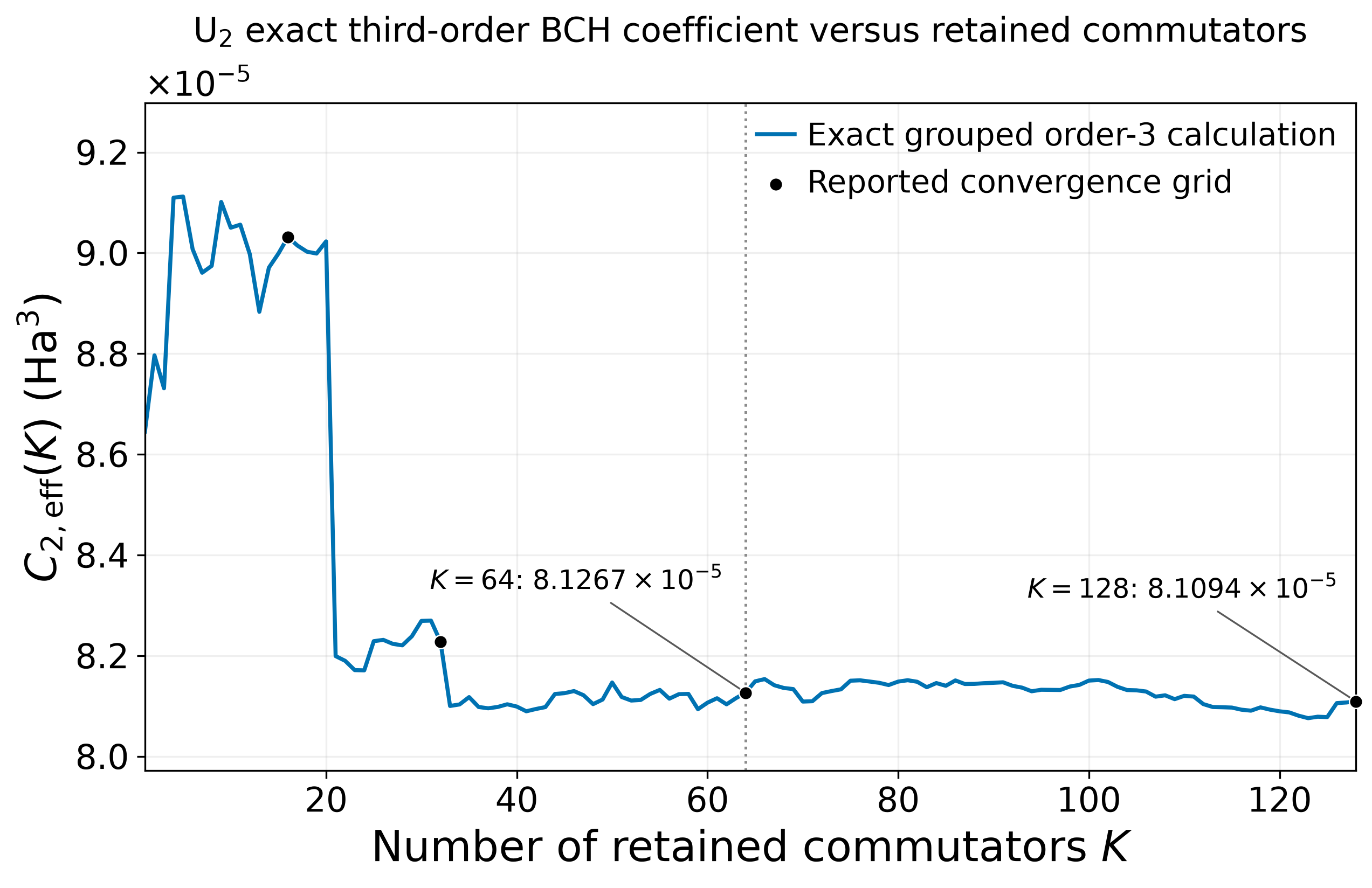}
        \caption{$C_{2,\rm eff}$ versus the number of retained commutators $K$.}
        \label{fig:c2_vs_K_convergence}
    \end{subfigure}
    \hfill
    \begin{subfigure}[t]{0.49\textwidth}
        \centering
        \includegraphics[width=\linewidth]{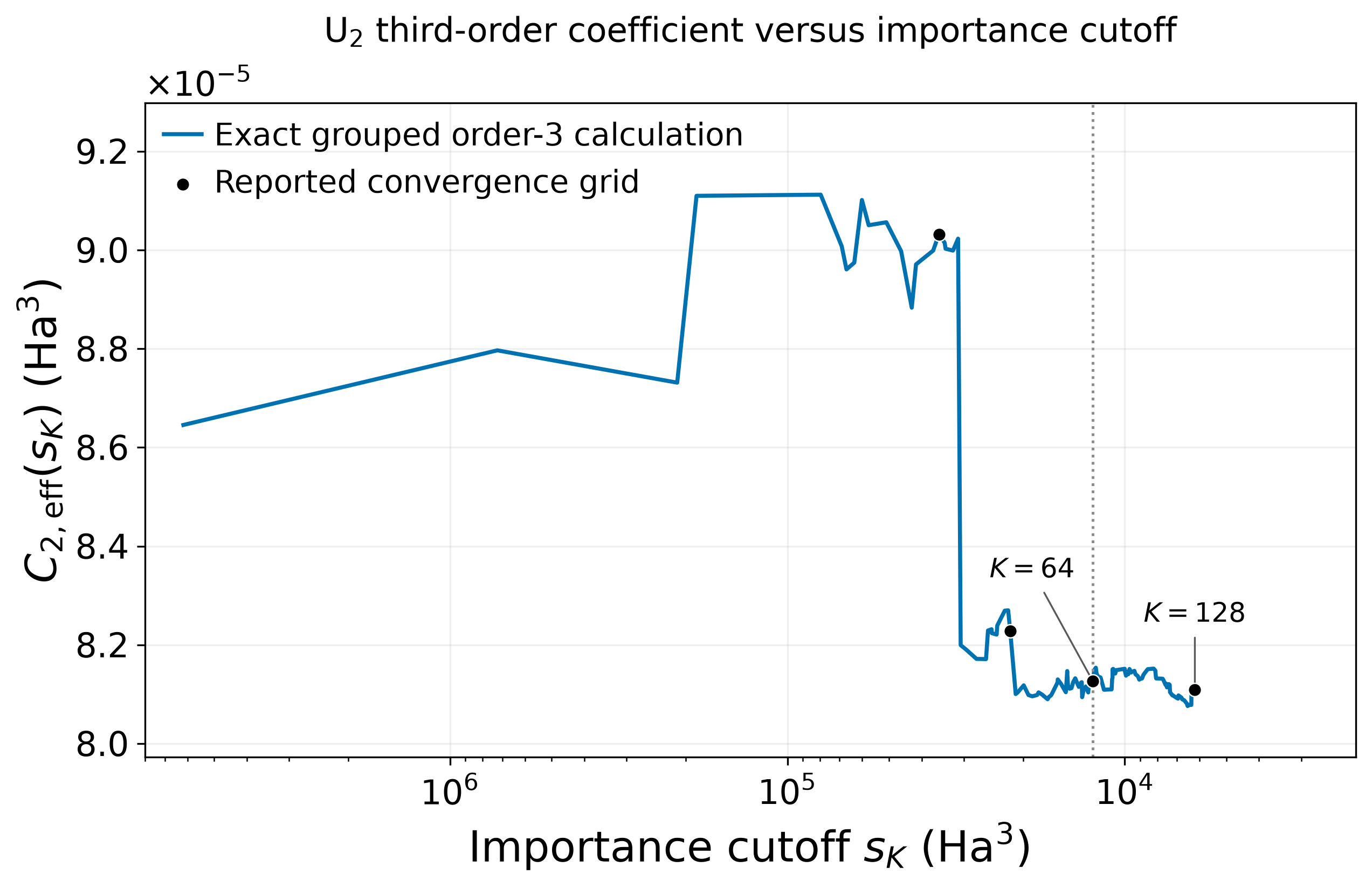}
        \caption{$C_{2,\rm eff}$ versus the coefficient-weighted importance cutoff.}
        \label{fig:c2_vs_weight_convergence}
    \end{subfigure}

    \vspace{0.6em}

    \begin{subfigure}[t]{0.49\textwidth}
        \centering
        \includegraphics[width=\linewidth]{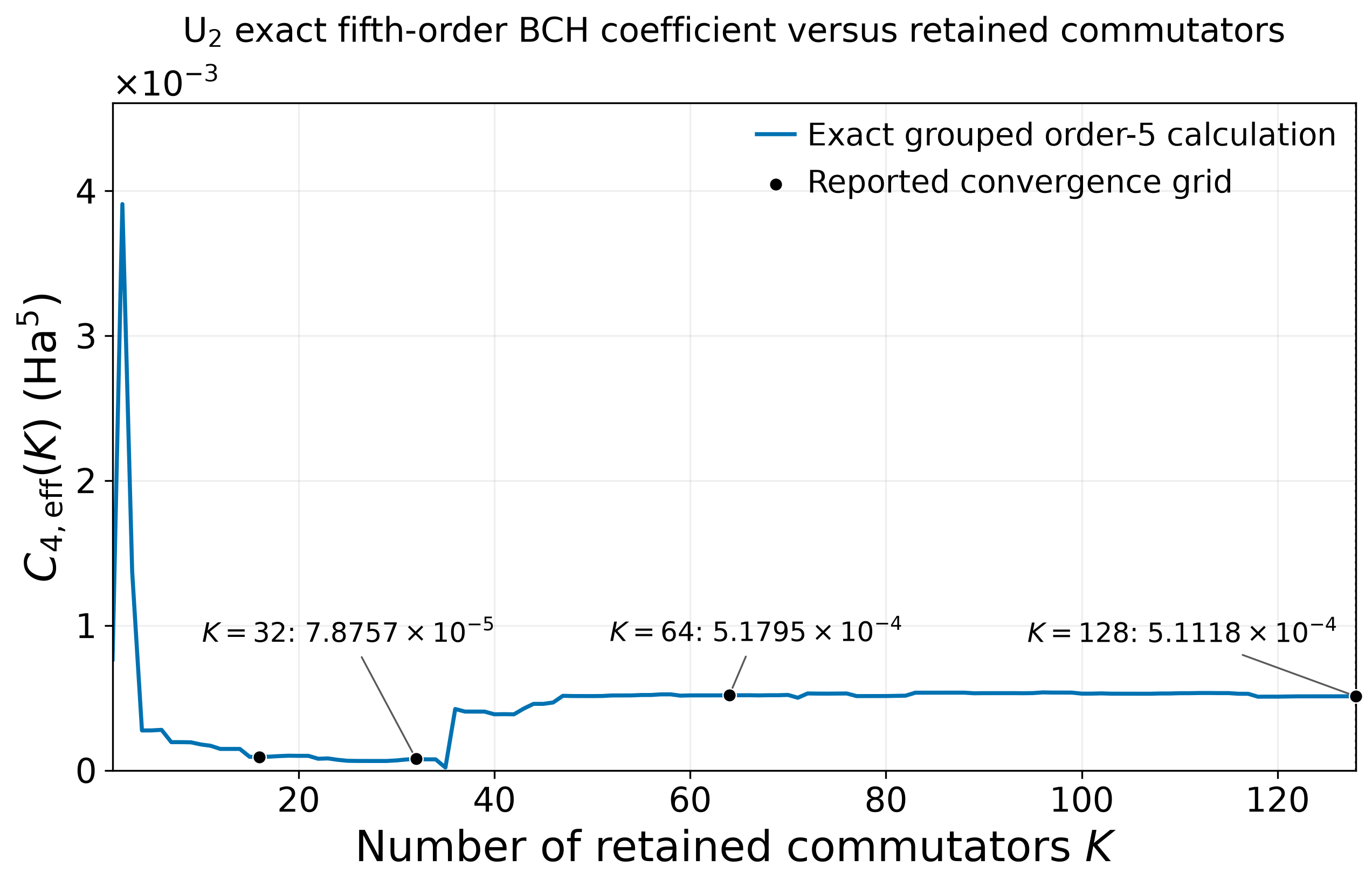}
        \caption{$C_{4,\rm eff}$ versus the number of retained commutators $K$.}
        \label{fig:c4_vs_K_convergence}
    \end{subfigure}
    \hfill
    \begin{subfigure}[t]{0.49\textwidth}
        \centering
        \includegraphics[width=\linewidth]{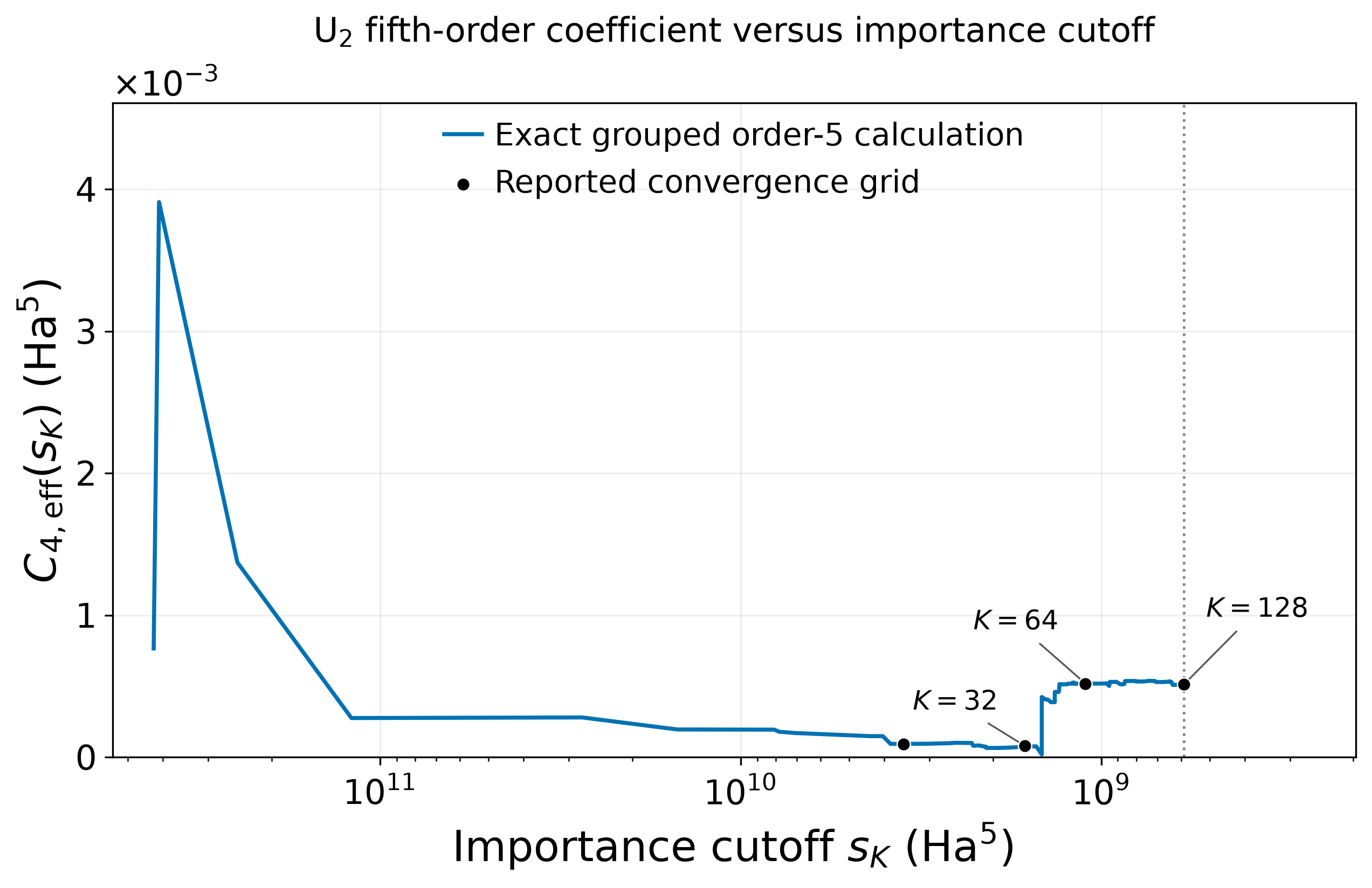}
        \caption{$C_{4,\rm eff}$ versus the coefficient-weighted importance cutoff.}
        \label{fig:c4_vs_weight_convergence}
    \end{subfigure}

    \caption{\small Convergence of the effective third- and fifth-order
    Hamiltonian coefficients under importance sampling of the BCH nested
    commutators. The left panels show convergence with the number of retained
    commutators, while the right panels show the corresponding
    coefficient-weighted importance cutoffs.}
    \label{fig:sprint_bch_coefficient_convergence}
\end{figure*}

The convergence criterion under importance sampling at $K$ for these coefficients then becomes:
\begin{equation}
    |C_{p,\rm eff}(K+\Delta K)-C_{p,\rm eff}(K)|\leq \vartheta
\end{equation}
for a tolerance $\vartheta$ and sampling interval $\Delta K$. Throughout this work we take $\Delta K=32$ and $\vartheta = 0.02$. Convergence is achieved for the first 128 samples themselves, as a result we have $K=128$ as evident from \Cref{fig:sprint_bch_coefficient_convergence}. The converged values of the coefficients and their contribution to the overall Trotter error budget is described in Table \ref{tab:u2_trotter_contributions}. \jn{gsum}In summary, using the formula for the timestep as given in Eq. \eqref{eq:tau_qre} yields a total Trotter timestep of
$\tau_{\rm QRE} = 0.971$~Ha$^{-1}$.
We ran these evaluations on the Perlmutter (NERSC-9) system at NERSC. Each of
the order-3 and order-5 computations took roughly 96 hours on 6 CPU nodes, with
512 GiB of memory per node. Together they consumed about 1200 node hours. That
total excludes the factorization and the DMRG energy calculation, both of which
were also run on Perlmutter.
\begin{table}[h!]
\captionsetup{
        font=small,
        justification=raggedright,
        singlelinecheck=false
    }
\centering
\caption{\small Contributions to the Trotter error at
$\tau_{\rm QRE}=0.97057~{\rm Ha}^{-1}$.}
\label{tab:u2_trotter_contributions}
\small
\begin{tabular}{@{}lrrrr@{}}
\toprule
Coefficient & Value & Largest $K$ & Energy contribution (mHa) & Contribution (\%)\\
\midrule
$C_{2,\rm eff}$ & $8.109\times10^{-5}~{\rm Ha}^{3}$ & 128 & 0.0764 & 14.41\\
$C_{4,\rm eff}$ & $5.112\times10^{-4}~{\rm Ha}^{5}$ & 128 & 0.4536 & 85.59\\
\bottomrule
\end{tabular}
\end{table}
\paragraph{Resource estimates:}
With the Trotter error converged, the timestep can be turned into a resource
count. The following equation fixes the number of physical CDF
segments:
\begin{equation}
    r
    =
    \sum_{j=1}^{m}\nu_j~,\qquad\text{for}~\nu_j=\left\lceil\frac{2^{j-1}\tau_{\rm BCH}}{\pi\tau_{\rm QRE}}\right\rceil~~\text{and}~m= \lceil\log_2\mathcal{I}\rceil
    \label{eq:sprint_qpe_schedule}
\end{equation}
and Eq.~\eqref{eq:total_toffoli_count_sprint} then gives the total
Toffoli count. That leaves the rotation bit-precision $b$, for which we take the
smallest value satisfying both the QROM and rotation-synthesis constraints:
\begin{equation}
    \frac{N_{\rm QROM}}{\tau_{\rm QRE}}2^{-b}\leq \eps_{\rm QROM}~,\qquad\frac{N_{\rm syn}}{\tau_{\rm QRE}}2^{-b}\leq \eps_{\rm syn} \label{eq:bit_precision_criterion}
\end{equation}
where $N_{\rm QROM}$ and $N_{\rm syn}$ are, respectively, the numbers of phase
applications and of individually synthesized rotation angles in one physical
Trotter step. 
\begin{table*}[h!]
\centering
\small
\begin{threeparttable}
\caption{\small Rotation-precision feasibility and per-step Toffoli cost for the
$N_{\rm so}=52$, $L=312$ $\mathbb{C}$-PRINT circuit.}
\label{tab:sprint_bit_precision}
\begin{tabular}{@{}crrrrc@{}}
\toprule
$b$ & $2^{-b}$ &
$\eps_{\rm QROM}$ (mHa) &
$\eps_{\rm syn}$ (mHa) &
$T_{\rm marginal}$ (Toffolis/step) &
Criterion\\
\midrule
35 & $2.91\times10^{-11}$ & 0.00385  & 0.0755  & $9.219\times10^{7}$ & Fail\\
36 & $1.46\times10^{-11}$ & 0.00192  & 0.0378  & $9.483\times10^{7}$ & Pass\\
37 & $7.28\times10^{-12}$ & 0.000962  & 0.0189  & $9.747\times10^{7}$ & Pass\\
38 & $3.64\times10^{-12}$ & 0.000481 & 0.00944  & $1.001\times10^{8}$ & Pass\\
39 & $1.82\times10^{-12}$ & 0.000241 & 0.00472 & $1.028\times10^{8}$ & Pass\\
\bottomrule
\end{tabular}
\begin{tablenotes}[flushleft]
\footnotesize
\item The calculation fixes
$N_{\rm QROM}=128{,}338$,
$N_{\rm syn}=2{,}518{,}854$, and
$\tau_{\rm QRE}=0.971~{\rm Ha}^{-1}$.
A value passes when
$\eps_{\rm QROM}\leq0.002$~mHa and
$\eps_{\rm syn}\leq0.050$~mHa.
The per-step column reports
$T_{\rm marginal}$ which excludes the
fixed boundary cost paid once per IPEA round.
\end{tablenotes}
\end{threeparttable}
\end{table*}
Both follow from the optimized QROM grouping $n=6$.
Table~\ref{tab:sprint_bit_precision} lists the values of $b$ we tried against
the criterion of Eq.~\eqref{eq:bit_precision_criterion}, together with the
per-step Toffoli cost each one implies.

\begin{table*}[h!]
\captionsetup{
        font=small,
        justification=raggedright,
        singlelinecheck=false
    }
\centering
\begin{threeparttable}
\caption{\small Projected $\mathbb{C}$-PRINT circuit resources for the $N_{\rm so}=52$,
$L=312$ \ce{U2} Hamiltonian at the same operating point.}
\label{tab:u2_sprint_resources}
\setlength{\tabcolsep}{4pt}
\small
\begin{tabular*}{\textwidth}{@{\extracolsep{\fill}}cccccc@{}}
\toprule
$\tau_{\rm QRE}$ (${\rm Ha}^{-1}$)  &
$r_{\rm phys}$ &
$b$ &
Qubits &
$T_{\rm qDRIFT}$ &
$T_{\rm total}$\\
\midrule
0.971 & 1611 & 36 & 130 &
$1.40\times10^{8}$ &
$1.53\times10^{11}$\\
\bottomrule
\end{tabular*}
\begin{tablenotes}[flushleft]
\footnotesize
\item The qDRIFT schedule contains $3{,}878{,}069$ samples and contributes
$0.0911\%$ of the evolution Toffolis. The evolution count includes state
preparation, which we found to be sub-leading in
Appendix~\ref{app:qre_state_prep}.
\end{tablenotes}
\end{threeparttable}
\end{table*}
Table~\ref{tab:u2_sprint_resources} collects the resulting operating point and
the total Toffoli count.
\end{document}